\documentclass[aps,prx,reprint,10pt,nofootinbib,superscriptaddress,floatfix]{revtex4-2}
\usepackage[T1]{fontenc}
\usepackage{lmodern}
\usepackage{amsmath,amssymb,bm,mathtools}
\usepackage{graphicx}
\usepackage{booktabs}
\usepackage{orcidlink}
\usepackage[nopatch=footnote]{microtype}
\usepackage{hyperref}
\hypersetup{colorlinks=true,citecolor=blue,linkcolor=blue,urlcolor=blue}
\hypersetup{pdftitle={Relaxation Beyond the State: Selecting Hidden Modes in Heat Fluctuations}}
\newcommand{\tr}{\operatorname{Tr}}
\newcommand{\Diss}{\mathcal D}
\newcommand{\ee}{\mathrm e}

\newcommand{\Ls}{\mathcal L_s}
\newcommand{\Li}{\mathcal L}

\begin{document}
	\title{Relaxation Beyond the State: Selecting Hidden Modes in Heat Fluctuations}
	
	\author{G. D. de Moraes Neto~\orcidlink{0000-0003-4273-8380}}
	\email{gentil.neto@hibiuh.edu.cn }
	\affiliation{Department of Fundamental Sciences, Hainan Bielefeld University of Applied Sciences, Danzhou, Hainan 578101, China}

	\author{Clebson Cruz~\orcidlink{0000-0003-3318-1111}}
	\affiliation{Centro das Ciências Exatas e das Tecnologias, Universidade Federal do Oeste da Bahia, Rua Bertioga 892, Morada Nobre, 47810-059}
	
	\author{Norton G. de Almeida~\orcidlink{0000-0001-8517-6774}}
	\affiliation{Instituto de F\'{i}sica, Universidade Federal de Goi\'{a}s, 74.001-970, Goi\^{a}nia - GO, Brazil}
	
	\author{M. H. Y. Moussa~\orcidlink{ 0000-0002-3026-0845}}
	\affiliation{Instituto de F\'{i}sica de S\~{a}o Carlos, Universidade de S\~{a}o Paulo, Caixa Postal 369, 13560-970, S\~{a}o Carlos - SP, Brazil.}
\begin{abstract}

The relaxation of an open system is conventionally characterized by the evolution of its state toward stationarity. We show that relaxation modes absent from the entire unconditioned state trajectory can remain visible in the fluctuations of heat exchanged with the environment. Correlations between energy exchanges reveal these modes because the dynamics conditioned on an earlier exchange can access spectral components absent from the unconditioned evolution. Starting from initial states that exhibit strong Mpemba relaxation, we establish a general criterion for selecting the first heat cumulant whose difference from stationary initialization retains the slowest relaxation rate. For finite-dimensional classical and quantum Markov dynamics with a unique full-rank stationary state and a simple real slow eigenvalue strictly separated in decay rate from the remaining nonstationary spectrum, successive cancellations are governed by linear constraints on the initial state deviation, despite the nonlinear dependence of cumulants on the preparation. The rank of the corresponding counting responses determines which cumulant orders are accessible. Classical thermal conductors realize selection through fourth order, while coherence within a degenerate energy manifold provides additional control without changing the initial energy probabilities. We further show that temporal integration can conceal slow correlations that survive in time-resolved measurements, and that the choice of monitored reservoir or the tuning of anharmonicity together with the initial occupations can control their contributions to heat cumulants. These findings establish that state relaxation and the decay of preparation-dependent environmental fluctuations need not share the same timescale, opening new possibilities for relaxation spectroscopy, dissipative state preparation, and control of transient heat fluctuations in thermal devices.

\end{abstract}
\maketitle

\section{Introduction}\label{sec:introduction}

The approach of an open system to stationarity is governed by a spectrum of relaxation rates, whose contributions to the evolving state depend on its initial preparation. Eliminating the slowest decaying component can allow a state initially farther from stationarity to overtake one that was initially closer. This is the mechanism of the strong Mpemba effect, in which the slow contribution is absent from the complete evolving probability distribution or density operator rather than only from a particular measured observable \cite{MpembaOsborne1969,LuRaz2017,Klich2019,Carollo2021}. Such control of relaxation has been developed theoretically, including through unitary rotations \cite{Kochsiek2022,TezaEtAl2026Review}, and anomalous relaxation has been investigated in spin glasses, colloids and controlled quantum systems \cite{BaityJesi2019,KumarBechhoefer2020,ShapiraEtAl2024,JoshiEtAl2024,ZhangEtAl2025Strong}. The ordering of relaxation trajectories can depend on the physical quantity used to characterize their distance from stationarity, as studies of equidistant quenches, symmetry restoration and thermodynamic measures illustrate \cite{RylandsEtAl2024,LapollaGodec2020,AresCalabreseMurciano2025,MoroderEtAl2024Thermo}. Thermomajorization and resource-theoretic formulations provide a broader framework for comparing these processes \cite{VuHayakawa2025Thermomajorization,SummerEtAl2026PRX}.

The choice of observable can affect the detection of anomalous relaxation, and operators evolving under the adjoint generator can themselves exhibit Mpemba-like behavior \cite{BaguiEtAl2026Observables,BaguiEtAl2026Operators}. However, removing a mode from the state evolution eliminates its contribution to every instantaneous expectation value, including the mean energy current into a reservoir. Does the missing decay also disappear from the fluctuations of the energy exchanged with the environment? Unlike instantaneous observables, fluctuations of accumulated heat depend on correlations between exchanges occurring at different times. Even a complete reconstruction of the unconditioned state at successive times may therefore fail to reveal the relaxation rates that govern these correlations.

Figure~\ref{fig:minimal} illustrates the mechanism in a thermal conductor. Although the unconditioned state relaxes without the slowest mode, the state conditioned on an exchange can have a nonzero projection onto that mode. Correlations with subsequent exchanges can therefore retain the slow decay. Different initial preparations assign different statistical weights to these correlations, allowing a slow transient to survive in the heat variance even when the population deviation and the mean-heat difference relax faster. We isolate this preparation dependence by comparing heat statistics obtained from the prepared and stationary states under the same generator.

Full counting statistics describes the probability distributions and correlations of such exchanges in stochastic and quantum transport \cite{BagretsNazarov2003,EspositoHarbolaMukamel2009,LandiEtAl2024}. Higher-order correlations can reveal reaction fluxes that are not resolved by mean concentrations or conventional fluorescence autocorrelations \cite{QianElson2004}. Transient counting cumulants probe dynamics beyond the mean current \cite{AgarwallaLiWang2012,FlindtEtAl2010,BenitoNiklasKohler2016}, including internal spin relaxation inferred from charge fluctuations \cite{KurzmannEtAl2019,KleinherbersEtAl2023}. Counting and first-passage statistics also provide information about metastability \cite{MenczelEtAl2026FPT}. Inverse counting statistics uses scaled long-time cumulants to infer properties of an unknown generator, including relaxation rates \cite{BrudererEtAl2014Inverse,StegmannKonig2017Inverse}. We instead consider a known generator and ask how to select the lowest cumulant order at which a particular decay appears in the preparation-dependent difference. The relevant quantity is a transient spectral amplitude, rather than the common asymptotic growth of the cumulants.

Trajectory descriptions of quantum Mpemba relaxation distinguish conditional from ensemble-averaged measures of relaxation, while microscopic models explore the buildup of system--bath correlations \cite{SalibaDrumond2025Unravel}. Counting measurements also reveal coherent dynamics \cite{StegmannKonigWeiss2018Coherent}, and coherence influences heat fluctuations in thermal systems with degenerate or nearly degenerate levels \cite{HolubecNovotny2019,GerrySegal2023,SarmahGoswami2023}. In the broader context of quantum observability, one asks whether the measurement record distinguishes different initial states \cite{VanHandel2009Observability}. Here we distinguish two questions: whether a specified relaxation contribution survives in the measured statistics, and whether the preparation can be distinguished from stationary initialization through the heat record. A decay can be absent from one cumulant even when the complete heat distribution remains sensitive to the preparation.

\emph{Contribution and scope.---} We develop a spectral construction for controlling the statistical order at which a relaxation rate becomes accessible through heat measurements. Classical thermal conductors establish the relation between population preparation, reservoir selection and the hierarchy of heat cumulants, while degenerate quantum systems provide additional control through coherence at unchanged initial energy probabilities. The analysis of correlations between exchanges at distinct times reveals the origin of cancellations in integrated heat statistics and connects them to the control of transition energies in an anharmonic oscillator. The general theory, developed under the spectral assumptions specified in Sec.~\ref{sec:selection-law}, is complemented by analytical results for exceptional relaxation spectra, further realizations involving reservoir coupling, and an assessment of the information retained by finite-time heat records. Together, these results establish the physical conditions under which relaxation contributions can be recovered, suppressed or selected through environmental measurements.


\section{Hidden relaxation rates in heat fluctuations}\label{sec:minimal}

\begin{figure}[t]
 \centering
 \includegraphics[width=0.98\columnwidth]{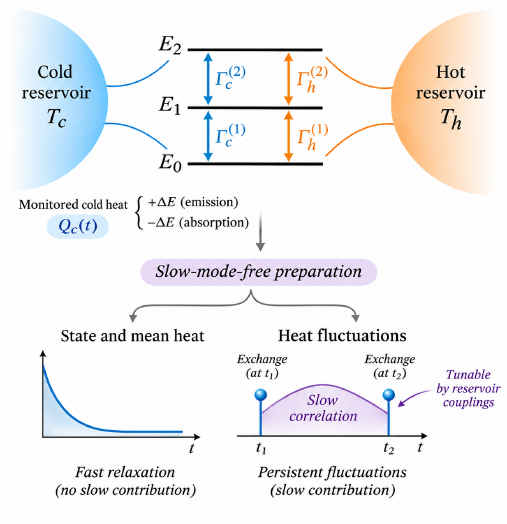}
 \caption{\label{fig:minimal}\textbf{State relaxation and slow correlations in reservoir heat.}
 A three-level conductor exchanges energy with cold (blue) and hot (orange) reservoirs through adjacent-level transitions, with bath-resolved rates denoted by $\Gamma_b^{(i)}$ for the transition $i\leftrightarrow i-1$. The common level spacing is $\Delta E$. Emission into the cold reservoir adds $\Delta E$ to the counted heat $Q_{\mathrm c}(t)$, and absorption subtracts $\Delta E$; hot-reservoir exchanges are not counted. For a preparation with no slow population component, the population deviations decay at the fast rate, as does the transient part of the mean heat difference from stationary initialization (left). Correlations between cold-reservoir exchanges at $t_1<t_2$ can retain the slow decay as a function of $t_2-t_1$ (right). Their amplitude depends on the preparation and reservoir couplings.}
\end{figure}

We begin with the three-level thermal conductor in Fig.~\ref{fig:minimal}. Three levels are the minimum required for a nonstationary preparation in an irreducible classical population model to relax without a contribution from its slowest mode (Appendix~\ref{app:boundaries}). Both reservoirs induce transitions between adjacent levels. We measure energies in units of the common level spacing $\Delta E$, so that $E_0=0$, $E_1=1$ and $E_2=2$. For each reservoir $b\in\{\mathrm c,\mathrm h\}$, local detailed balance fixes the ratio of upward to downward rates to $\ee^{-\beta_b}$, where $\beta_b=\Delta E/(k_{\mathrm B}T_b)$ and $T_b$ is the bath temperature~\cite{Seifert2012Stochastic}.

Time is measured in units of the inverse total downward rate for the transition $1\to0$. In these units, the total downward rates for $1\to0$ and $2\to1$ are $1$ and $g>0$, respectively. The cold reservoir contributes fractions $f_1$ and $f_2$ of these rates; the hot reservoir contributes the remaining fractions. Thus the total upward rates are $u$ and $gv$, with
\begin{align*}
 u&=f_1\ee^{-\beta_{\mathrm c}}+(1-f_1)\ee^{-\beta_{\mathrm h}},\\
 v&=f_2\ee^{-\beta_{\mathrm c}}+(1-f_2)\ee^{-\beta_{\mathrm h}}.
\end{align*}
The population vector $\boldsymbol p=(p_0,p_1,p_2)^{\mathsf T}$ obeys a rate equation with generator $L$ and stationary distribution $\boldsymbol\pi$:
\begin{subequations}\label{eq:sec2_L}
\begin{align}
 \dot{\boldsymbol p}&=L\boldsymbol p,\qquad
 L=\begin{pmatrix}
 -u&1&0\\u&-1-gv&g\\0&gv&-g
 \end{pmatrix},\\
 \boldsymbol\pi&=\frac{(1,u,uv)^{\mathsf T}}{1+u+uv}.
\end{align}
\end{subequations}
Here $L_{ij}$ is the transition rate from $j$ to $i$ for $i\ne j$, and the diagonal entries ensure conservation of probability. The stationary distribution satisfies $L\boldsymbol\pi=0$. At fixed temperatures and fractions $f_i$, changing $g$ modifies the relaxation rates but leaves $\boldsymbol\pi$ unchanged. Although the total probability current across each gap vanishes at stationarity, the currents associated with the individual reservoirs need not vanish. Heat can therefore flow from the hot to the cold reservoir while the populations remain stationary~\cite{EspositoHarbolaMukamel2009}.

The two nonstationary eigenvalues of $L$ are $-\lambda_{\mathrm s}$ and $-\lambda_{\mathrm f}$, with decay rates
\begin{equation}\label{eq:sec2_rates}
 \lambda_{\mathrm{s,f}}=\frac{S\mp\sqrt{S^2-4P}}{2},\quad
 \begin{cases}
 S=1+u+g(1+v),\\
 P=g(1+u+uv).
 \end{cases}
\end{equation}
For positive transition rates, $0<\lambda_{\mathrm s}<\lambda_{\mathrm f}$. The corresponding slow and fast population modes are described by right eigenvectors $\boldsymbol r_{\mathrm s}=\boldsymbol r(\lambda_{\mathrm s})$ and $\boldsymbol r_{\mathrm f}=\boldsymbol r(\lambda_{\mathrm f})$, where
\[
 \boldsymbol r(\lambda)=(1,u-\lambda,\lambda-u-1)^{\mathsf T}.
\]
We denote a strong Mpemba preparation by $\boldsymbol p_{\mathrm s}$. Choosing its initial deviation along the fast mode gives the exact evolution
\begin{equation}\label{eq:sec2_prep}
 \boldsymbol p_{\mathrm s}(0)=\boldsymbol\pi+\varepsilon\boldsymbol r_{\mathrm f},\quad
 \boldsymbol p_{\mathrm s}(t)=\boldsymbol\pi+
 \varepsilon\boldsymbol r_{\mathrm f}\ee^{-\lambda_{\mathrm f}t}.
\end{equation}
Since $\boldsymbol\pi$ has strictly positive entries, a sufficiently small nonzero $\varepsilon$ gives a physical initial distribution. The entire population deviation then decays at the fast rate, which is the basis of the strong Mpemba effect~\cite{Klich2019}.

\begin{figure*}[t]
 \centering
 \includegraphics[width=0.98\textwidth]{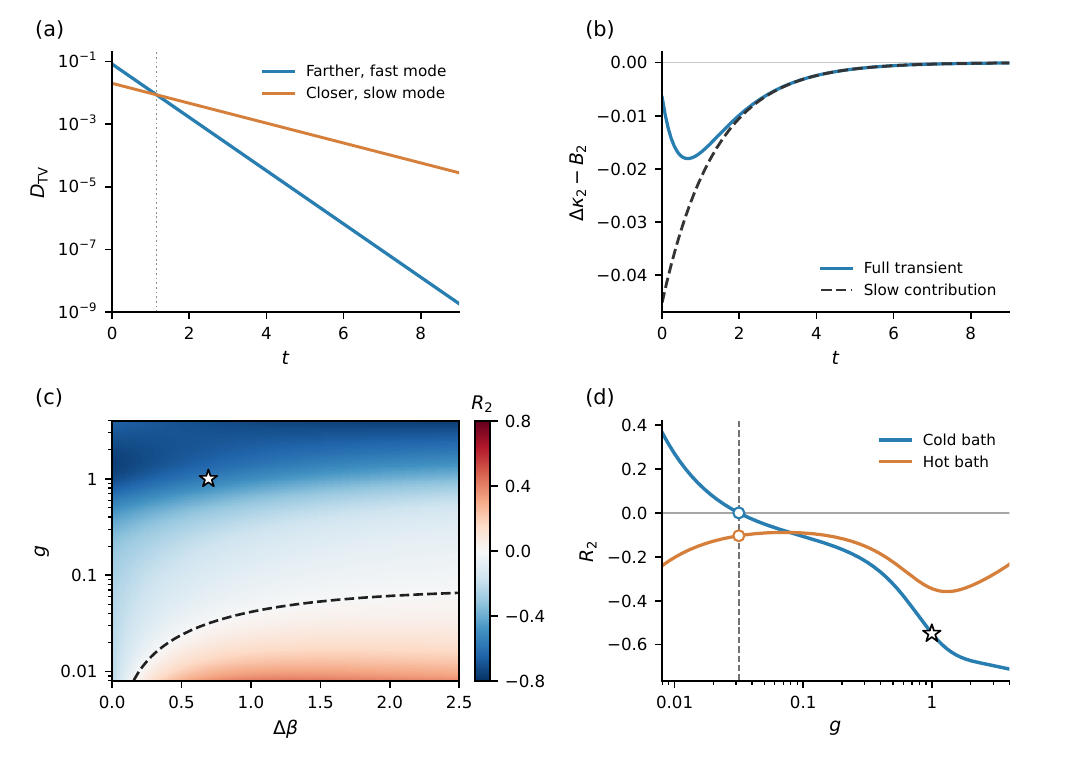}
 \caption{\label{fig:classical}\textbf{Slow relaxation in heat fluctuations and its dependence on the monitored reservoir.}
 (a) Total-variation distance $D_{\rm TV}(\boldsymbol p,\boldsymbol\pi)=\frac12\sum_i|p_i-\pi_i|$ for an initially farther preparation along the fast mode (blue) and an initially closer preparation along the slow mode (orange). The dotted line marks the crossing.
 (b) Cold-heat variance difference $\Delta\kappa_2(t)$ between the blue preparation in (a) and stationary initialization, with its long-time offset $B_2$ subtracted (solid), and the slow contribution $A_2\ee^{-\lambda_{\rm s}t}$ (dashed).
 (c) Normalized slow variance coefficient $R_2=A_2/D_{\rm TV}(\boldsymbol p_{\rm s}(0),\boldsymbol\pi)$ for cold-heat counting, as a function of the inverse-temperature difference $\Delta\beta=\beta_{\rm c}-\beta_{\rm h}$ and downward-rate ratio $g$. The dashed contour marks $R_2=0$.
 (d) $R_2$ for cold (blue) and hot (orange) heat at $\Delta\beta=\ln2$, with heat deposited in the counted reservoir taken as positive. Both curves use the same preparation at each $g$. The dashed line and circles mark the cold cancellation at $g\simeq0.03156$ and the nonzero hot coefficient. Stars in (c,d) indicate the parameters used in (a,b).
 Energy is measured in gap units and time in units of the inverse total downward rate for $1\to0$. Throughout, $\beta_{\rm h}=\ln2$, $f_1=3/4$, and $f_2=1/2$. In (a,b), $\beta_{\rm c}=\ln4$, $g=1$, $\boldsymbol p_{\rm s}(0)=\boldsymbol\pi+\boldsymbol r_{\rm f}/20$, and $\boldsymbol p_{\rm near}(0)=\boldsymbol\pi+\boldsymbol r_{\rm s}/50$. The right eigenvectors have first component one. In (c,d), the fast eigenvector is evaluated for each generator, and $R_2$ is independent of the positive preparation amplitude.}
\end{figure*}

To establish a Mpemba crossing, we compare $\boldsymbol p_{\mathrm s}(t)$ with an initially closer preparation $\boldsymbol p_{\mathrm{near}}(0)=\boldsymbol\pi+\varepsilon_{\mathrm{near}}\boldsymbol r_{\mathrm s}$, chosen to have physical populations. We measure the distance to stationarity by the total-variation distance,
\[
 D_{\rm TV}(\boldsymbol p,\boldsymbol\pi)=\frac12\sum_i|p_i-\pi_i|.
\]
Denote the distances of the two evolving distributions by $D_{\mathrm s}(t)$ and $D_{\mathrm{near}}(t)$, respectively. They obey $D_{\mathrm s}(t)=D_{\mathrm s}(0)\ee^{-\lambda_{\mathrm f}t}$ and $D_{\mathrm{near}}(t)=D_{\mathrm{near}}(0)\ee^{-\lambda_{\mathrm s}t}$. For $D_{\mathrm s}(0)>D_{\mathrm{near}}(0)$, the crossing occurs at
\begin{equation}\label{eq:sec2_crossing}
 t_\times=\frac{\ln[D_{\mathrm s}(0)/D_{\mathrm{near}}(0)]}
 {\lambda_{\mathrm f}-\lambda_{\mathrm s}}.
\end{equation}
Figure~\ref{fig:classical}(a) illustrates this crossing. For the parameters in its caption, the initial distances are $0.0822$ and $0.0200$, and the decay rates are $\lambda_{\mathrm f}\simeq1.957$ and $\lambda_{\mathrm s}\simeq0.731$, giving $t_\times\simeq1.153$. Such a crossing is possible throughout the positive-rate family: the slow-mode reference can always be chosen sufficiently close to stationarity. For the displayed preparations the initially farther state also overtakes the closer state when the distance is measured by relative entropy (Appendix~\ref{app:resolvent}), a quantity relevant to resource-theoretic descriptions of anomalous relaxation~\cite{SummerEtAl2026PRX}.

We now ask whether this accelerated population relaxation also removes the slow decay from the heat statistics. The net heat $Q_{\mathrm c}(t)$ accumulated in the cold reservoir increases by one for each cold-bath emission and decreases by one for each cold-bath absorption, in the energy units defined above. Hot-bath jumps do not change this count. In full counting statistics, an auxiliary counting field $s$ assigns factors $\ee^s$ and $\ee^{-s}$ to the cold emission and absorption transition rates, respectively. The diagonal escape rates are unchanged~\cite{BagretsNazarov2003,EspositoHarbolaMukamel2009,LandiEtAl2024}. The resulting tilted generator $L_s$ satisfies $L_0=L$. Its first derivative, $M_{\mathrm c}=\partial_s L_s|_{s=0}$, is the matrix of signed cold-bath transition rates,
\begin{equation}\label{eq:sec2_M1}
 M_{\mathrm c}=\begin{pmatrix}
 0&f_1&0\\
 -f_1\ee^{-\beta_{\mathrm c}}&0&gf_2\\
 0&-gf_2\ee^{-\beta_{\mathrm c}}&0
 \end{pmatrix}.
\end{equation}
For an initial distribution $\boldsymbol p_0$, the moment-generating function is $Z_{\boldsymbol p_0}(s,t)=\boldsymbol1^{\mathsf T}\ee^{L_st}\boldsymbol p_0$, where $\boldsymbol1=(1,1,1)^{\mathsf T}$. Its logarithm generates the heat cumulants,
\[
 \kappa_n^{(\boldsymbol p_0)}(t)=\left.\partial_s^n\ln Z_{\boldsymbol p_0}(s,t)\right|_{s=0}.
\]
The first three cumulants are the mean, variance and third central moment of the accumulated heat. The instantaneous mean cold-heat current is $\boldsymbol1^{\mathsf T}M_{\mathrm c}\boldsymbol p(t)$. To isolate the effect of preparation, we compare the fast-mode preparation with stationary initialization under the same generator:
\[
 \Delta\kappa_n(t)=\kappa_n^{(\boldsymbol p_{\rm s}(0))}(t)
 -\kappa_n^{(\boldsymbol\pi)}(t).
\]
For the first cumulant (the mean accumulated heat), Eq.~\eqref{eq:sec2_prep} gives
\begin{equation}\label{eq:sec2_mean}
 \frac{d}{dt}\Delta\kappa_1(t)
 =\varepsilon\boldsymbol1^{\mathsf T}M_{\mathrm c}
 \boldsymbol r_{\mathrm f}\ee^{-\lambda_{\mathrm f}t}.
\end{equation}
The common stationary current cancels in this difference even if it is nonzero. Consequently, $\Delta\kappa_1(t)$ approaches a constant at the fast rate (left branch of Fig.~\ref{fig:minimal}). Neither the population deviation nor the mean heat difference contains the slow decay.

The variance depends also on correlations between exchanges at different times. Consider a cold-bath emission $2\to1$ at time $t_1$. Its occurrence rate, $gf_2p_2(t_1)$, depends on the initial preparation. Immediately after that emission, however, the system is in level $1$, independently of its initial distribution. Relaxation from level $1$ generally contains the slow population mode, so the conditional rate of a later exchange at $t_2>t_1$ can retain the slow decay as a function of $t_2-t_1$. The two initial preparations weight such correlations differently, even though the difference between their unconditioned populations has no slow component (right branch of Fig.~\ref{fig:minimal}). The intervening dynamics are governed by the same $L$.

To examine this effect, consider the second cumulant difference,
\[
 \Delta\kappa_2(t)=\operatorname{Var}_{\boldsymbol p_{\rm s}(0)}Q_{\rm c}(t)
 -\operatorname{Var}_{\boldsymbol\pi}Q_{\rm c}(t).
\]
The variances have the same asymptotic growth rate, so their difference approaches a preparation-dependent constant $B_2$. The approach to this limit takes the form
\begin{equation}\label{eq:minimal_A2}
 \Delta\kappa_2(t)=B_2+A_2\ee^{-\lambda_{\mathrm s}t}
 +\text{faster-decaying terms}.
\end{equation}
Here $A_2$ is the amplitude of the slow exponential. Figure~\ref{fig:classical}(b) plots $\Delta\kappa_2(t)-B_2$ for the fast preparation in panel (a), together with its slow contribution. For these parameters, $A_2\simeq-0.0452$ in squared gap units. As the faster terms decay, the curve approaches $A_2\ee^{-\lambda_{\mathrm s}t}$, with the same slow rate as in Eq.~\eqref{eq:sec2_rates}. Thus the variance difference is sensitive to a relaxation rate absent from both the population deviation and the mean heat difference. The negative amplitude means that the variance difference approaches its long-time offset from below.

The origin of the slow contribution follows from the two-time signed current moments~\cite{LandiEtAl2024}. Let $P_{\mathrm s}$ be the spectral projector onto the slow mode of $L$. Although $P_{\mathrm s}\boldsymbol r_{\mathrm f}=0$, applying the signed rate matrix $M_{\mathrm c}$ to $\boldsymbol r_{\mathrm f}$ can generate a component $P_{\mathrm s}M_{\mathrm c}\boldsymbol r_{\mathrm f}$ that decays at the slow rate. The full propagator between two counted exchanges includes all intervening jumps. Integrating the two-time moments yields (Appendix~\ref{app:resolvent})
\begin{equation}\label{eq:sec2_A2_eval}
 A_2=-\frac{2\varepsilon}{\lambda_{\mathrm s}
 (\lambda_{\mathrm f}-\lambda_{\mathrm s})}
 \boldsymbol1^{\mathsf T}M_{\mathrm c}
 P_{\mathrm s}M_{\mathrm c}\boldsymbol r_{\mathrm f}.
\end{equation}
The matrix $M_{\mathrm c}$ weights the contributions of emission and absorption with opposite signs; it is not the conditional state update for a single exchange. The variance also contains a single-exchange contribution from $M_{2,\mathrm c}=\partial_s^2 L_s|_{s=0}$, which weights both directions positively, and a subtraction of the squared mean. Neither produces the slow exponential for this preparation, as shown in Appendix~\ref{app:resolvent}.

For the simple slow eigenvalue, $P_{\mathrm s}=\boldsymbol r_{\mathrm s}\boldsymbol\ell_{\mathrm s}^{\mathsf T}$, where the left eigenvector satisfies $\boldsymbol\ell_{\mathrm s}^{\mathsf T}L=-\lambda_{\mathrm s}\boldsymbol\ell_{\mathrm s}^{\mathsf T}$ and $\boldsymbol\ell_{\mathrm s}^{\mathsf T}\boldsymbol r_{\mathrm s}=1$. Equation~\eqref{eq:sec2_A2_eval} then becomes
\begin{equation}\label{eq:sec2_factor}
 A_2=-\frac{2\varepsilon}{\lambda_{\mathrm s}
 (\lambda_{\mathrm f}-\lambda_{\mathrm s})}
 \big(\boldsymbol1^{\mathsf T}M_{\mathrm c}\boldsymbol r_{\mathrm s}\big)
 \big(\boldsymbol\ell_{\mathrm s}^{\mathsf T}M_{\mathrm c}\boldsymbol r_{\mathrm f}\big).
\end{equation}
The first factor in parentheses gives the change in the signed current per unit displacement along the slow population mode. The second is the amplitude of that mode in $M_{\mathrm c}\boldsymbol r_{\mathrm f}$. Both must be nonzero for the slow exponential to appear in the variance difference.

To compare preparations at different temperatures and transition rates, we normalize the slow amplitude by the initial total-variation distance,
\[
 R_2=\frac{A_2}{D_{\rm TV}(\boldsymbol p_{\rm s}(0),\boldsymbol\pi)}.
\]
For a fixed fast-mode direction, $R_2$ is independent of the positive preparation amplitude. Figure~\ref{fig:classical}(c) shows $R_2$ for cold-heat counting as a function of the inverse-temperature difference $\Delta\beta=\beta_{\rm c}-\beta_{\rm h}$ and the rate ratio $g$. The fast preparation direction is evaluated for each generator. Along the dashed contour, $R_2=0$ because the first factor in Eq.~\eqref{eq:sec2_factor} vanishes, while the second remains nonzero (Appendix~\ref{app:kinetic-map}). A displacement along the slow mode then changes the cold emission and absorption rates by equal amounts, leaving their difference unchanged. Although the first application of $M_{\mathrm c}$ accesses the slow mode, the signed current at the later exchange is insensitive to it.

The cancellation also depends on which reservoir is monitored. Figure~\ref{fig:classical}(d) compares the cold and hot coefficients at $\Delta\beta=\ln2$. At each value of $g$, both measurements use the same initial distribution and the same dynamics. At $g\simeq0.03156$ the cold coefficient vanishes, whereas the hot coefficient is approximately $-0.104$ in squared gap units per unit initial distance. Monitoring the hot reservoir thus reveals the slow decay without changing the preparation or generator. The vanishing cold coefficient concerns only the slow exponential, not the entire variance difference.

Can higher cumulants of the same cold-heat distribution reveal the slow decay when its variance contribution vanishes?

\section{Cumulant-order selection}\label{sec:hierarchy}

\subsection{General selection law}\label{sec:selection-law}

The cancellation of the slow variance contribution in Fig.~\ref{fig:classical}(c,d) raises the possibility that the same decay survives in higher cumulants of the cold heat. Higher-order cumulants are known to exhibit growth and oscillations governed by the analytic structure of their generating function~\cite{FlindtEtAl2009,FlindtEtAl2010}, and sign criteria for generalized factorial cumulants can reveal interactions~\cite{StegmannSothmannHuchtKonig2015}. Here we seek the lowest order at which a particular relaxation rate appears, given that its contribution to the state has been canceled.

We extend the construction of Sec.~\ref{sec:minimal} to classical and quantum Markov dynamics. Let $\mathcal L$ denote the generator, and $\mathcal L_s$ its analytic deformation for signed heat exchanges with a specified reservoir~\cite{LandiEtAl2024}. Thus $\mathcal L_0=\mathcal L$. We use density-operator notation for both classical and quantum systems, representing classical populations by diagonal matrices whose trace gives the sum of their entries. We assume finite-dimensional dynamics for which every initial state converges to a unique full-rank stationary state $\rho_{\rm ss}$. The slowest nonstationary eigenvalue is assumed to be real and algebraically simple, $-\lambda_1$, with $\lambda_1>0$ strictly smaller than the decay rates (minus the real parts) of all other nonstationary eigenvalues. In the three-level conductor, $\lambda_1=\lambda_{\rm s}$. Degenerate and defective slow eigenvalues are considered separately in Appendix~\ref{app:boundaries}.

Let $\rho_0=\rho_{\rm ss}+X$ be the initial state, with $X$ a traceless Hermitian deviation that preserves positivity of $\rho_0$. If $\mathcal P_1$ is the spectral projector onto the slow mode of $\mathcal L$, then $\mathcal P_1X=0$ ensures that the state trajectory contains no contribution at rate $\lambda_1$. As in Sec.~\ref{sec:minimal}, the moment-generating function and heat cumulants are
\begin{equation}\label{eq:quantum_Z}
\begin{aligned}
 Z_{\rho_0}(s,t)&=\tr[\ee^{\mathcal L_s t}\rho_0],\\
 \kappa_n^{(\rho_0)}(t)&=\left.\partial_s^n\ln Z_{\rho_0}(s,t)\right|_{s=0}.
\end{aligned}
\end{equation}
We compare the cumulants for $\rho_0$ and $\rho_{\rm ss}$ under the same generator, defining
\[
 \Delta\kappa_n(t)=\kappa_n^{(\rho_0)}(t)-\kappa_n^{(\rho_{\rm ss})}(t).
\]

In a sufficiently small neighborhood of $s=0$, the isolated stationary and slow eigenvalues have analytic continuations. Let $\vartheta_0(s)$ and $\vartheta_1(s)$ be the corresponding eigenvalue branches of $\mathcal L_s$ that reduce to $0$ and $-\lambda_1$, respectively, at $s=0$. Their spectral projectors are $\mathcal P_0(s)$ and $\mathcal P_1(s)$. The corresponding contributions to the generating function have weights
\begin{align}\label{eq:branch_ab}
 b(s)&=\tr[\mathcal P_0(s)\rho_{\rm ss}],&v(s)&=\tr[\mathcal P_1(s)\rho_{\rm ss}],\notag\\
 a_X(s)&=\tr[\mathcal P_0(s)X],&u_X(s)&=\tr[\mathcal P_1(s)X].
\end{align}
The first row gives the stationary-initialization weights of the two spectral branches, while the second describes their changes due to the initial deviation $X$. Define the separation of the two tilted eigenvalues by $\Delta\vartheta(s)=\vartheta_1(s)-\vartheta_0(s)$. Factoring out the stationary-branch exponential gives
\begin{equation*}
\begin{aligned}
 Z_{\rho_0}(s,t)&=\ee^{\vartheta_0(s)t}\bigl[b(s)+a_X(s)\\
 &\quad+[v(s)+u_X(s)]\ee^{\Delta\vartheta(s)t}\\
 &\quad+\mathcal R_>(s,t)\bigr],
\end{aligned}
\end{equation*}
where $\mathcal R_>$ contains the remaining spectral contributions. At $s=0$ their decay rates are strictly larger than $\lambda_1$. The corresponding expansion for stationary initialization is obtained by setting $X=0$.

The cumulant differences are derivatives of the logarithm of the ratio of the two generating functions. The common exponential $\ee^{\vartheta_0(s)t}$ cancels. At long times, the logarithm of the remaining ratio contains a time-independent term and a contribution proportional to $\ee^{\Delta\vartheta(s)t}$:
\begin{equation*}
\begin{aligned}
 \ln\frac{Z_{\rho_0}(s,t)}{Z_{\rho_{\rm ss}}(s,t)}
 &=\ln\frac{b(s)+a_X(s)}{b(s)}\\
 &\quad+D_X(s)\ee^{\Delta\vartheta(s)t}\\
 &\quad+\text{faster terms}.
\end{aligned}
\end{equation*}
Here the faster terms include both the remaining spectral contributions and products of decaying terms from expanding the logarithm. If the faster sectors contain Jordan blocks, the resulting polynomial time factors do not change their exponential decay rates. The coefficient $D_X(s)$ is the difference of the slow-branch weights divided by the corresponding stationary-branch weights:
\begin{align}\label{eq:FX}
 D_X(s)&=\frac{v(s)+u_X(s)}{b(s)+a_X(s)}-\frac{v(s)}{b(s)}\notag\\
 &=\frac{F_X(s)}{b(s)[b(s)+a_X(s)]},\notag\\
 F_X(s)&=b(s)u_X(s)-v(s)a_X(s).
\end{align}
The first term of the logarithmic expansion gives the long-time offset of the $n$th cumulant difference,
\begin{equation}\label{eq:general-boundary-offset}
 B_n=\left.\partial_s^n\ln\frac{b(s)+a_X(s)}{b(s)}\right|_{s=0}.
\end{equation}
This generalizes the variance offset $B_2$ in Eq.~\eqref{eq:minimal_A2}. Subtracting $B_n$ from $\Delta\kappa_n(t)$ leaves the decaying contributions.

The key to selecting the slow contribution is the numerator $F_X(s)$. It is linear in $X$, although $D_X(s)$ and the cumulants themselves generally are not. Since $b(0)=1$ and $a_X(0)=0$, the denominator of $D_X$ equals one at $s=0$ and is nonzero in a neighborhood of zero. Consequently the first nonzero derivative of $D_X$ at zero has the same order and value as that of $F_X$. By the product rule, multiplying by $\ee^{\Delta\vartheta(s)t}$ preserves the order of this first derivative and multiplies its value by $\ee^{-\lambda_1t}$.

\emph{Cumulant-order selection.} For a preparation satisfying $\mathcal P_1X=0$, the first cumulant difference containing a contribution with exponential rate $\lambda_1$ is $\Delta\kappa_n(t)$ if and only if
\begin{equation}\label{eq:filter}
 \boxed{F_X^{(k)}(0)=0\ (0\le k<n),\qquad F_X^{(n)}(0)\ne0.}
\end{equation}
Here superscripts in parentheses denote counting-field derivatives. The earliest possible order is $n=2$: the mean heat is the integral of the instantaneous mean current, which is linear in the unconditioned state. More explicitly, the projector identities give $F_X(0)=F_X'(0)=0$ under the slow-projection condition (Appendix~\ref{app:general-theorem}). Equation~\eqref{eq:filter} selects the first cumulant difference containing the slow decay. Lower cumulants can nevertheless retain preparation-dependent offsets and faster relaxation contributions.

To obtain the time dependence of the selected contribution at order $r$, denote by $S_r(t)$ the part of $\Delta\kappa_r(t)-B_r$ with exponential rate $\lambda_1$. Differentiation gives
\begin{equation}\label{eq:Sr}
 S_r(t)=\left.\partial_s^r\left[D_X(s)\ee^{\Delta\vartheta(s)t}\right]\right|_{s=0}.
\end{equation}
Since $D_X(0)=D_X'(0)=0$, the first two potentially nonzero contributions are
\begin{align}\label{eq:S23}
 S_2(t)&=D_X''(0)\ee^{-\lambda_1t},\notag\\
 S_3(t)&=\bigl[D_X'''(0)+3\Delta\vartheta'(0)D_X''(0)t\bigr]\ee^{-\lambda_1t}.
\end{align}
Thus the slow coefficient of the variance is $A_2=D_X''(0)$, which reduces to Eq.~\eqref{eq:sec2_A2_eval} for the three-level model. The third cumulant can contain a term proportional to $t\ee^{-\lambda_1t}$ even for a diagonalizable unconditioned generator: this term comes from differentiating the tilted eigenvalues. If $A_2=0$, it disappears and the third-order contribution becomes $F_X'''(0)\ee^{-\lambda_1t}$. At the first surviving order $n$, the same reasoning gives $S_n(t)=F_X^{(n)}(0)\ee^{-\lambda_1t}$. Higher orders generally contain polynomial time factors. Appendix~\ref{app:hierarchy} gives the fourth-order expressions.

\subsection{Construction of physical preparations}\label{sec:preparation-construction}

The linearity of $F_X$ allows us to construct preparations with a prescribed first surviving order. For a fixed generator and counted reservoir, let $V$ be the real linear space of available traceless Hermitian preparation directions (zero-sum vectors for classical populations). Choose a basis $\{B_j\}_{j=1}^{m}$ and write a direction as $Y=\sum_j c_jB_j$ with real coefficients $c_j$. A physical preparation is then $\rho_0=\rho_{\rm ss}+X$, with $X=\varepsilon Y$ and a nonzero amplitude $\varepsilon$ small enough to preserve positivity.

For the simple real slow eigenvalue, the projector acts as $\mathcal P_1Y=R_1\ell(Y)$, where $R_1$ is a fixed right eigenoperator and the real linear functional $\ell$ gives the corresponding projection amplitude. We define the heat responses $f_k(Y)=F_Y^{(k)}(0)$, where $F_Y$ is the linear numerator in Eq.~\eqref{eq:FX} evaluated on the direction $Y$. Both the slow-state projection and the heat responses scale linearly with $\varepsilon$. We can therefore impose the cancellation conditions on $Y$ before choosing its physical amplitude.

Introduce the row vectors of responses to the basis directions,
\begin{align*}
 \boldsymbol\ell&=(\ell(B_1),\ldots,\ell(B_m)),\\
 \boldsymbol f_k&=(f_k(B_1),\ldots,f_k(B_m)),
\end{align*}
and let $\boldsymbol c=(c_1,\ldots,c_m)^{\mathsf T}$. To select order $n$, we require
\begin{equation}\label{eq:selection-construction}
\begin{gathered}
 \mathsf A_{<n}\boldsymbol c=0,\qquad
 \boldsymbol f_n\boldsymbol c\ne0,\\
 \mathsf A_{<n}=\begin{pmatrix}
 \boldsymbol\ell\\ \boldsymbol f_2\\ \vdots\\ \boldsymbol f_{n-1}
 \end{pmatrix}.
\end{gathered}
\end{equation}
For $n=2$, $\mathsf A_{<2}$ contains only the slow-state projection row. The conditions $k=0,1$ in Eq.~\eqref{eq:filter} are then automatic. For larger $n$, each additional row imposes cancellation of a lower-order slow contribution. The desired order is accessible precisely when adding $\boldsymbol f_n$ increases the rank of $\mathsf A_{<n}$, or equivalently when
\begin{equation}\label{eq:coherence-rank}
 f_n\notin\operatorname{span}_{\mathbb R}
 \{\ell,f_2,\ldots,f_{n-1}\}\quad\text{on }V.
\end{equation}
Each independent cancellation reduces the dimension of the available preparation space by one. Selection at order $n$ remains possible if the resulting subspace contains a direction with nonzero response $f_n$. Additional preparation controls can therefore extend the accessible hierarchy, provided that their counting responses supply the required independent constraints.

For example, suppose two directions $Y$ and $Z$ satisfy $\mathcal P_1Y=\mathcal P_1Z=0$. The combination
\begin{equation}
 W=f_2(Z)Y-f_2(Y)Z
\end{equation}
automatically satisfies $f_2(W)=0$. Its third-order response is
\[
 f_3(W)=f_2(Z)f_3(Y)-f_2(Y)f_3(Z).
\]
If the two response rows are linearly independent on the span of $Y$ and $Z$, this determinant is nonzero. The state $\rho_{\rm ss}+\varepsilon W$ then realizes selection at third order for a sufficiently small nonzero $\varepsilon$. Full rank of $\rho_{\rm ss}$ guarantees a finite interval of such amplitudes; the trace-zero condition preserves normalization. This construction establishes existence, but does not guarantee positivity at an arbitrary prescribed distance from stationarity. Appendix~\ref{app:coherence-geometry} gives a sufficient amplitude bound and the general rank proof.

A preparation may cancel the slow contribution at every order. By analyticity, if every derivative of $F_X$ at zero vanishes, then $F_X(s)$ is identically zero near zero. Other decay rates and preparation-dependent offsets can nevertheless distinguish the heat distributions. A stronger condition is that no accumulated-heat measurement distinguishes the prepared state from the stationary one. We call $X$ \emph{counting-dark} for the chosen reservoir if
\begin{equation}\label{eq:countdark}
 \tr\left[\ee^{\mathcal L_s t}X\right]=0
 \quad\text{for all }t\ge0\text{ and }s\text{ near }0.
\end{equation}
Then $Z_{\rho_0}(s,t)=Z_{\rho_{\rm ss}}(s,t)$ and the accumulated-heat distributions agree at every time, even in the presence of nonzero heat fluctuations. Counting darkness implies cancellation of the slow contribution at all orders, but the converse need not hold. Moreover, equality of the accumulated-heat distributions need not imply equality of joint distributions for separate time intervals, which require products of tilted propagators with independent counting fields. Appendix~\ref{app:coherence-geometry} gives finite-dimensional tests for Eq.~\eqref{eq:countdark} at each counting field.

\subsection{Exact classical hierarchy}\label{sec:classical-hierarchy}

For classical conductors, the preparation space consists of population deviations. The three-level conductor of Sec.~\ref{sec:minimal} has two independent population directions, one of which remains after imposing the slow-state constraint. Adding levels permits additional independent conditions. Appendix~\ref{app:hierarchy} constructs four- and five-level conductors in which the first surviving slow contribution occurs at third and fourth order, respectively (Table~\ref{tab:selection}). The preparations have positive populations and can each be compared with an initially closer slow-mode state to obtain a Mpemba crossing.

\begin{table}[t]
\caption{\label{tab:selection}\textbf{Cumulant-order selection in classical thermal conductors.} The preparations in Sec.~\ref{sec:minimal} and Appendix~\ref{app:hierarchy} cancel the slow contribution to the population dynamics at $\beta_{\mathrm c}=\ln4$ and $\beta_{\mathrm h}=\ln2$. The three-level example uses $g=1$ [Fig.~\ref{fig:classical}(a,b)]. The table gives the first cold-heat cumulant containing the slow rate for each preparation.}
\begin{ruledtabular}
\begin{tabular}{cc}
Levels & First cumulant with slow decay\\
$3$ & second (variance)\\
$4$ & third\\
$5$ & fourth
\end{tabular}
\end{ruledtabular}
\end{table}

The finite-time cumulant differences for the four- and five-level preparations are shown in Fig.~\ref{fig:hierarchy-check} after subtracting $B_r$ and multiplying by $\ee^{\lambda_1t}$. For lower orders the rescaled differences tend to zero, while at the first surviving order they approach the nonzero coefficient $F_X^{(n)}(0)$. This sequence illustrates the rank criterion for particular conductors, rather than a universal relation between the number of levels and the accessible cumulant order.

Additional control is possible even at fixed system size. At the cold-variance cancellation in Fig.~\ref{fig:classical}(c,d), the third cold-heat cumulant contains the slow contribution, while the second hot-heat cumulant already reveals it. Both distributions refer to the same preparation and generator (Appendix~\ref{app:readout-order}). Thus the accessible order depends not only on the available population directions but also on the counted reservoir and its transition rates. We next examine how coherence provides further preparation directions without changing the initial energy probabilities.

\section{Quantum coherence and counting selection}\label{sec:davies}

Coherences within a degenerate energy manifold can affect heat statistics without changing the initial energy probabilities. We examine the role of reservoir symmetry in this response and then use independent coherence directions to select the third heat cumulant.

\subsection{Geometry of coherence-only preparations}\label{sec:coh-geometry}

For a Hamiltonian with degenerate eigenvalues, an energy measurement determines the probabilities $\tr(P_E\rho)$ of the distinct energies $E$, where $P_E$ projects onto the corresponding eigenspace. It does not resolve a particular basis within that eigenspace. We choose an orthonormal basis in each degenerate manifold, fixed relative to the preparation operations and reservoir couplings. In this basis, we restrict the available preparation directions $Y$ of Sec.~\ref{sec:preparation-construction} to the real vector space $V_{\rm coh}$ of Hermitian matrices with off-diagonal entries only within degenerate energy blocks. These directions are traceless and satisfy $\tr(P_EY)=0$ for every $E$. The physical deviation is $X=\varepsilon Y$, so $\rho_0=\rho_{\rm ss}+X$ has the same initial energy probabilities as $\rho_{\rm ss}$. This restriction is stronger than equality of energy probabilities alone: it also leaves the diagonal entries unchanged in the chosen basis. The accessible cumulant orders follow by evaluating the rank criterion of Eq.~\eqref{eq:coherence-rank} on $V_{\rm coh}$.

Why restrict the coherence to degenerate energy levels? For fully secular heat counting with a generator covariant under Hamiltonian time evolution, the tilted generator preserves the operator sectors of fixed Bohr frequency (energy difference, in units with $\hbar=1$). Operators connecting distinct energies lie in nonzero-frequency sectors, whose elements have zero trace. Such initial deviations remain traceless under tilted propagation and satisfy the counting-darkness condition in Eq.~\eqref{eq:countdark}. By contrast, the zero-frequency sector contains both populations and coherences within degenerate manifolds. The reservoirs can couple these two types of matrix elements, making the heat statistics sensitive to the initial coherence. This sensitivity depends on the state relative to the reservoir coupling operators, not on a basis-dependent designation of its entries as off-diagonal. For example, in a symmetric Dicke ladder with $H=f(J_z)$, the collective raising and lowering operators $J_\pm$ preserve the difference of the magnetic quantum numbers of the two indices of a density-matrix element. The off-diagonal sectors consequently remain traceless under heat counting; collective enhancement alone does not make them observable in the heat distribution.

\subsection{Coherence-phase control and a counting-dark quadrature}\label{sec:coh-qutrit}

Consider a qutrit with Hamiltonian $H=\operatorname{diag}(0,1,1)$ in units of the excitation gap. We label the two reservoirs $\mathrm c$ and $\mathrm h$ to maintain the counting convention of Sec.~\ref{sec:minimal}, but here they have equal temperatures. They couple the ground state to different superpositions of the excited doublet through the normalized lowering operators
\begin{align}\label{eq:bright}
 A_{\mathrm c}&=|0\rangle(\cos\vartheta\langle1|+\sin\vartheta\langle2|),\notag\\
 A_{\mathrm h}&=|0\rangle(\cos\vartheta\langle1|-\sin\vartheta\langle2|).
\end{align}
The mixing angle $\vartheta$ fixes the reservoir coupling amplitudes. Both baths have the same ratio $r=\ee^{-\beta}$ of excitation to emission rates, with dimensionless inverse temperature $\beta$ as in Sec.~\ref{sec:minimal}. The common downward coefficient $\gamma_0$ sets the rate unit. With time in units of $1/\gamma_0$ and energies in units of the gap $\Delta E$, the dimensionless dissipative generator is
\begin{equation*}
\begin{aligned}
 \mathcal L_{\rm diss}\rho
 &=\sum_{b=\mathrm c,\mathrm h}
 \bigl(\Diss[A_b]+r\Diss[A_b^\dagger]\bigr)\rho\\
 &\quad+\Diss[|0\rangle\langle0|]\rho,
\end{aligned}
\end{equation*}
where $\Diss[A]\rho=A\rho A^\dagger-\{A^\dagger A,\rho\}/2$. The Hamiltonian commutator vanishes on the block-diagonal states considered below. Within dimensionless equations for the degenerate models, $t$ denotes time in units of $1/\gamma_0$ and the decay rates are in units of $\gamma_0$; when quoting physical times and rates we write $\gamma_0t$ and $\lambda_j/\gamma_0$, respectively. The ground-state projector gives pure dephasing without energy exchange. For the chosen parameters, the slowest population rate is then the smallest nonzero decay rate of the full generator (Appendix~\ref{app:davies}). The stationary state is
\begin{equation}\label{eq:qutritGibbs}
 \rho_\beta=\frac{|0\rangle\langle0|+r(|1\rangle\langle1|+|2\rangle\langle2|)}{1+2r}.
\end{equation}

We vary the phase $\phi$ of the initial coherence at fixed real amplitude $\varepsilon$:
\begin{equation}\label{eq:rhophi}
 \rho_\phi=\rho_\beta+\varepsilon
 (\ee^{i\phi}|1\rangle\langle2|+\ee^{-i\phi}|2\rangle\langle1|).
\end{equation}
The two eigenvalues in the excited block are $r/(1+2r)\pm|\varepsilon|$, so these states are physical for $|\varepsilon|\le r/(1+2r)$. All phases have the same initial energy probabilities. The trace distance, defined by $D(\rho,\sigma)=\frac12\|\rho-\sigma\|_1$, is initially $|\varepsilon|$. In the absence of additional dephasing in the excited doublet, the deviations evolve exactly as
\[
 \rho_\phi(t)-\rho_\beta=\ee^{-t}(\rho_\phi-\rho_\beta).
\]
Thus $D(\rho_\phi(t),\rho_\beta)=|\varepsilon|\ee^{-t}$ for every phase, and the slower population decay is absent from the complete state.

The two reservoirs nevertheless respond differently to the real part of the coherence. For an arbitrary state $\rho$, their downward jump rates in the chosen units are
\begin{equation*}
\begin{aligned}
 \tr(A_b^\dagger A_b\rho)
 &=\cos^2\vartheta\,\rho_{11}+\sin^2\vartheta\,\rho_{22}\\
 &\quad\pm2\sin\vartheta\cos\vartheta\,\operatorname{Re}\rho_{12},
\end{aligned}
\end{equation*}
with the plus sign for bath $\mathrm c$ and the minus sign for bath $\mathrm h$. Since $\operatorname{Re}(\rho_\phi)_{12}=\varepsilon\cos\phi$, changing the phase redistributes the emission rates between the reservoirs without changing the state relaxation time. Counting cold heat as positive for emission and negative for absorption, we compare its cumulants with those for Gibbs initialization, as in Eq.~\eqref{eq:quantum_Z}. Write $A_2(\phi,\eta)$ for the coefficient of $\ee^{-\lambda_1t}$ in the variance difference, with $\eta$ the strength of additional excited-doublet dephasing (zero for now).

At $\phi=\pi/2$, all cold-heat cumulant differences vanish, not just the slow variance coefficient. To see why, the deviation is proportional to $Y_y=i(|1\rangle\langle2|-|2\rangle\langle1|)$. The real coupling amplitudes in Eq.~\eqref{eq:bright} imply that both emission and absorption jump gains vanish on $Y_y$. The other terms in the generator preserve this direction, so $\mathcal L_sY_y=-Y_y$ for every counting field $s$. Since $\tr Y_y=0$, Eq.~\eqref{eq:countdark} holds: the entire accumulated cold-heat distribution is independent of this imaginary coherence. The same argument holds for independent cold and hot counting fields and products of the corresponding tilted propagators (Appendix~\ref{app:davies}).

Figure~\ref{fig:davies}(b) shows the complete variance differences $\Delta\kappa_2(\phi,t)$ relative to Gibbs initialization. To understand their phase dependence, let $\Delta m_j(\phi,t)$ denote the corresponding difference of the raw heat moments $\langle Q_{\rm c}^j(t)\rangle$. Because the imaginary part gives no counting response, linearity in the initial state gives $\Delta m_j(\phi,t)=\cos\phi\,\Delta m_j(0,t)$. At equal bath temperatures the Gibbs-initialized mean heat is zero. Hence the variance difference is
\begin{align*}
 \Delta\kappa_2(\phi,t)={}&\cos\phi\,\Delta m_2(0,t)\\
 &-\cos^2\phi\,[\Delta m_1(0,t)]^2.
\end{align*}
The second term explains why reversing the real coherence ($\phi=0$ and $\pi$) does not simply reverse the entire variance difference. It contains the coherence decay and its square, but not the slow population exponential. The slow exponential therefore comes solely from the second raw moment, and its coefficient is proportional to $\cos\phi$ (Appendix~\ref{app:davies}). At long times the variance differences tend to phase-dependent offsets.
Thus the slow variance coefficient at zero additional dephasing is
\begin{equation}\label{eq:A2phi}
 A_2(\phi,0)=A_2(0,0)\cos\phi.
\end{equation}
For the parameters of Fig.~\ref{fig:davies}, $\cos\vartheta=3/5$, $\sin\vartheta=4/5$, $r=2/5$ and $\varepsilon=1/40$. The slow rate is $\lambda_1\simeq0.85126$ in downward-rate units and $A_2(0,0)\simeq9.7192\times10^{-3}$ in squared-gap units. The zero-dephasing curve in Fig.~\ref{fig:davies}(a) shows the reversal of the slow variance coefficient as the phase changes from $0$ to $\pi$.

The real coherence is visible in separate reservoir measurements but not in their sum. The unitary $U=\operatorname{diag}(1,1,-1)$ interchanges the two bath operators and reverses the real coherence direction $Y_x=|1\rangle\langle2|+|2\rangle\langle1|$. Let $X=\varepsilon Y_x$ and define the difference of the joint moment-generating functions for the prepared and Gibbs states by
\[
 Z_X(s_{\rm c},s_{\rm h},t)=\tr[\ee^{\mathcal L_{s_{\rm c},s_{\rm h}}t}X],
\]
where $\mathcal L_{s_{\rm c},s_{\rm h}}$ counts each reservoir heat with its own field. Conjugating the tilted generator by $U$ interchanges the fields. Trace invariance then gives
\[
 Z_X(s_{\rm c},s_{\rm h},t)=-Z_X(s_{\rm h},s_{\rm c},t).
\]
Counting the total heat amounts to setting $s_{\rm c}=s_{\rm h}$, for which this difference vanishes. Counting either reservoir separately, in contrast, retains the real coherence response for the chosen parameters.

Finally, adding the dephasing term $\eta\Diss[|1\rangle\langle1|-|2\rangle\langle2|]\rho$ changes the decay rate of the coherence from $1$ to $1+2\eta$, while leaving the slow population rate unchanged. The corresponding slow variance coefficient is
\begin{equation}\label{eq:eta}
 A_2(\phi,\eta)=A_2(0,0)\cos\phi\,
 \frac{1-\lambda_1}{1+2\eta-\lambda_1}.
\end{equation}
The curves for $\eta=0,0.05,0.25$ in Fig.~\ref{fig:davies}(a) show that a faster decay of the initial coherence reduces the magnitude of the slow variance response without shifting its zeros. For nonzero real coherence the coefficient remains nonzero at any finite $\eta$. This continuous reduction is distinct from the exact invisibility of the imaginary coherence. The qutrit therefore illustrates how coherence, reservoir choice and dephasing affect the heat record in different ways. Related coherence-dependent transport occurs in other thermal models~\cite{HolubecNovotny2019,GerrySegal2023}. We now use the additional preparation directions of a larger degenerate manifold to cancel the slow contribution to the variance without eliminating the counting response.

\subsection{Third-cumulant selection in a four-level model}\label{sec:quantum-flagship}

A threefold-degenerate excited manifold supplies six real coherence directions, compared with two in the qutrit. The rank criterion in Eq.~\eqref{eq:coherence-rank} determines whether this enlarged preparation space contains a direction for which the slow-state projection and the slow variance contribution vanish while the third-order response remains nonzero.

\begin{figure*}[t]
 \centering
 \includegraphics[width=0.98\textwidth]{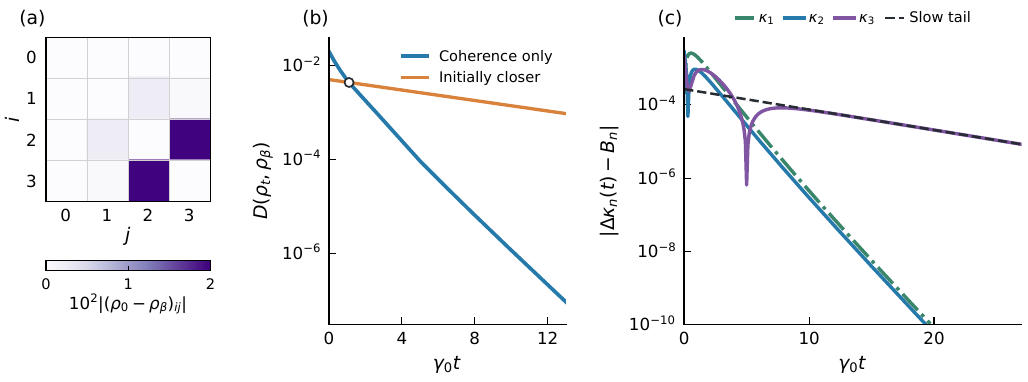}
 \caption{\label{fig:coherence}\textbf{Selection of the third heat cumulant through coherence.} Two equal-temperature reservoirs couple to a threefold-degenerate excited manifold [Eq.~\eqref{eq:q4H}] with excitation-to-emission rate ratio $r=2/5$. Appendix~\ref{app:fourlevel} specifies the coupling vectors, dephasing rates and preparation ($\varepsilon=1/50$). (a) Magnitudes of the initial density-matrix deviation from Gibbs equilibrium, multiplied by $10^2$, in the fixed preparation basis. (b) Trace distances to Gibbs equilibrium for the coherence preparation and a slow-mode reference with one quarter of its initial trace distance. The circle marks the crossing. (c) Absolute values $|\Delta\kappa_n(t)-B_n|$ for the first three cold-heat cumulants, with $\Delta\kappa_n(t)$ defined relative to Gibbs initialization, not the slow-mode reference in (b). The offsets $B_n$ are given by Eq.~\eqref{eq:general-boundary-offset}. Colored curves show the finite-time cumulant differences after offset subtraction; the black dashed curve shows the slow contribution $|A_3|\ee^{-\lambda_1t}$. Magnitudes below $10^{-10}$ are omitted. Heat entering the cold reservoir is positive and measured in excitation-gap units; time is in units of $1/\gamma_0$.}
\end{figure*}

Consider one ground level and three degenerate excited levels, with Hamiltonian in excitation-gap units and lowering operators
\begin{equation}\label{eq:q4H}
 H=\operatorname{diag}(0,1,1,1),\qquad
 J_b=|0\rangle\langle v_b|,\quad b\in\{\mathrm c,\mathrm h\},
\end{equation}
where $|v_{\mathrm c}\rangle$ and $|v_{\mathrm h}\rangle$ are normalized, nonparallel complex vectors in the excited manifold. As in the qutrit, each reservoir couples the ground state to a different superposition. The downward and upward dissipators for each normalized reservoir operator have coefficients $\gamma_0$ and $r\gamma_0$, respectively. Pure dephasing is included through projectors onto the ground and individual excited basis states. In this model the unique stationary state is
\begin{equation}\label{eq:q4rho}
 \rho_\beta=\frac{|0\rangle\langle0|+r P_{\mathrm e}}{1+3r},
 \qquad P_{\mathrm e}=\sum_{a=1}^{3}|a\rangle\langle a|.
\end{equation}
The complete generator, coupling amplitudes and dephasing strengths are given in Appendix~\ref{app:fourlevel}. In determining the slowest decay rate $\lambda_1$, we use the full 16-dimensional operator space, including coherences connecting different energies.

As in Sec.~\ref{sec:preparation-construction}, write the physical preparation as $\rho_0=\rho_\beta+X$, with $X=\varepsilon Y$ and $Y\in V_{\rm coh}$. Since only the off-diagonal elements of the excited block change, $\tr(P_E\rho_0)=\tr(P_E\rho_\beta)$ for every energy. Moreover, $[H,\rho_0]=0$. Energy covariance preserves this commutation relation throughout the evolution; the state remains invariant under the unitary evolution generated by $H$ (no time-translation asymmetry)~\cite{SummerEtAl2026PRX}. It can nevertheless affect the heat statistics through the reservoir emission rates $\gamma_0\tr(J_b^\dagger J_b\rho)$, which depend on coherence within the excited manifold~\cite{GerrySegal2023}.

For the chosen couplings and dephasing, the matrix of responses $\ell,f_2^{(\mathrm c)},f_3^{(\mathrm c)}$ in Eq.~\eqref{eq:selection-construction} for cold-heat counting has numerical rank two for the first two rows and rank three when the third is included (Appendices~\ref{app:fourlevel} and \ref{app:info}). The normalized direction $Y$ specified in Appendix~\ref{app:fourlevel} lies in the common kernel of the first two rows and has a nonzero third response. In terms of the physical deviation $X=\varepsilon Y$, the conditions are
\begin{equation}\label{eq:q4central}
 \boxed{\mathcal P_1X=0,\qquad F_X''(0)=0,
 \qquad F_X'''(0)\ne0.}
\end{equation}
The direction is normalized in the six real coherence coordinates, so $\|Y\|_{\rm op}\le\sqrt{2}$. At $r=2/5$ and $\varepsilon=1/50$, the bound $|\varepsilon|\sqrt{2}<r/(1+3r)$ ensures positivity of $\rho_0$ (Appendix~\ref{app:fourlevel}). Applying the selection law of Eq.~\eqref{eq:filter}, the first slow contribution occurs in the third cumulant difference:
\begin{equation}\label{eq:q4third}
 S_3(t)=A_3\ee^{-\lambda_1t},\qquad A_3=F_X'''(0)\ne0.
\end{equation}
Here $S_3(t)$ denotes the slow part of $\Delta\kappa_3(t)-B_3$, as defined in Eq.~\eqref{eq:Sr}. The coefficient includes the products of lower raw moments needed to form the third cumulant (Appendix~\ref{app:fourlevel}).

Figure~\ref{fig:coherence}(a) shows the absolute values of the matrix elements of $X$ for this preparation. The absence of diagonal entries makes the unchanged initial energy probabilities explicit. Panel (b) tests for a strong Mpemba crossing by comparing the trace distance to Gibbs equilibrium with that of a physical state displaced along the slow eigenoperator. Their initial distances are $0.02004$ and $0.00501$, respectively. The initially farther coherence preparation becomes closer to Gibbs equilibrium at $\gamma_0t\simeq1.107$. The smallest nonzero decay rate is $\lambda_1/\gamma_0\simeq0.12843$ and the next is $0.83171$ in the same units. Removing the former from the entire density-operator trajectory therefore separates the timescales of the two preparations. A crossing also occurs in the quantum relative entropy $\tr[\rho(t)(\ln\rho(t)-\ln\rho_\beta)]$, which measures the excess nonequilibrium free energy in units of $k_{\rm B}T$ for this Gibbs reference (Appendix~\ref{app:fourlevel})~\cite{MoroderEtAl2024Thermo,SummerEtAl2026PRX}.

Panel (c) tests the cumulant selection itself. The comparison here is between the coherence preparation and Gibbs initialization, not the initially closer state in panel (b). Subtracting the long-time offsets $B_n$ from $\Delta\kappa_n(t)$ leaves the decaying contributions. The mean and variance differences approach their offsets faster than $\ee^{-\lambda_1t}$, whereas the third-cumulant transient approaches $A_3\ee^{-\lambda_1t}$, with $A_3\simeq2.6864\times10^{-4}$ in cubed excitation-gap units. The rate and amplitude are obtained from the tilted spectral projectors and agree with direct moment propagation. The dip in the third-cumulant magnitude occurs when $\Delta\kappa_3(t)-B_3$ changes sign. Although the first two cumulants lack the slow exponential, they retain preparation-dependent finite-time contributions.

The construction uses exactly degenerate excited energies. A splitting changes the transition frequencies; when those frequencies are resolved on the dissipative scale, the corresponding secular jump operators no longer have the common form in Eq.~\eqref{eq:q4H}. Small splittings in a grouped-transition description are considered separately in Appendix~\ref{app:selection-robustness}.

Heat measurements also distinguish the preparations $\rho_\pm=\rho_\beta\pm X$ through their finite-time cold-heat distributions, even though their initial energy probabilities coincide. Appendix~\ref{app:info} quantifies the resulting discrimination errors and compares them with the optimal unrestricted initial-state measurement. The same six-dimensional preparation space admits fourth-order selection: another direction can retain the slow decay first in the fourth cold-heat cumulant and in the third hot-heat cumulant. Thus the first surviving order depends on the measured reservoir as well as the initial coherence.

The cancellation of the slow variance contribution does not yet tell us whether the underlying two-time current correlations have lost that rate. The next section resolves the exchanges in time to address this question.

\section{Temporal resolution and Hamiltonian control}\label{sec:control}
The four-level preparation of Sec.~\ref{sec:quantum-flagship} removes the slow contribution from the heat variance but retains it in the third cumulant. We now relate this cancellation to the correlations between exchanges at distinct times, and use the resulting expression to identify a different means of control: varying the energy spectrum of the system.

\subsection{What temporal integration hides}\label{sec:temporal}

\begin{figure}[!t]
 \centering
 \includegraphics[width=\columnwidth]{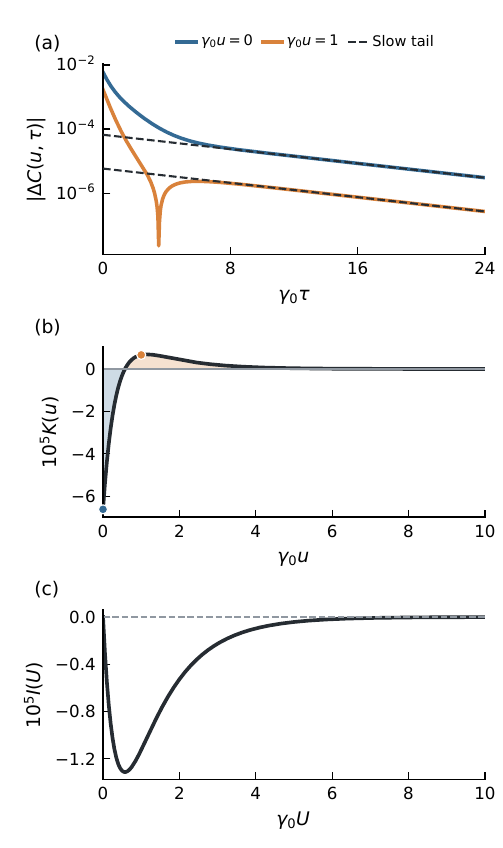}
 \caption{\label{fig:temporal}\textbf{Slow heat-current correlations and their cancellation upon integration.} The coherence preparation and Gibbs reference are those of Fig.~\ref{fig:coherence}(c), with cold-heat counting. (a) Absolute value $|\Delta C(u,\tau)|$ of the difference of signed two-time current moments (solid) for earlier exchange times $\gamma_0u=0$ and $1$, compared with the slow contribution in magnitude, $\ee^{-\lambda_1\tau}|g_X(u)|$ (dashed). The dip is a zero of the signed difference. At $\tau=0$ the right-hand limit is plotted, excluding the equal-time contribution of a single jump. (b) Weighted amplitude $K(u)=\ee^{\lambda_1u}g_X(u)$; the markers identify the two times in (a). (c) Integral $I(U)=\int_0^U K(u)\,du$ of the signed amplitude, approaching zero as $U$ increases. The full moments use the complete generator; the slow contributions and integral use its spectral decomposition. Time is measured in units of $1/\gamma_0$. With $\Delta E$ the excitation gap, $\Delta C$ and $K(u)$ are expressed in units of $(\Delta E)^2\gamma_0^2$ and $I(U)$ in units of $(\Delta E)^2\gamma_0$; the ordinates in (b,c) are multiplied by $10^5$.}
\end{figure}

Accumulated heat retains the sum of the signed exchange energies, but not the individual exchanges or their times. Temporal correlations of measured currents provide a complementary probe of quantum dynamics~\cite{SifftHagele2023,BenitoNiklasKohler2016,LandiEtAl2024}, and the resolution of observed trajectories also matters for dissipation inference~\cite{BlomEtAl2024}. Here we ask whether the absence of the slow decay in $\Delta\kappa_2(t)$ implies its absence from the two-time current moments that enter the variance.

Consider exchanges at times $u$ and $u+\tau$, where $u$ is measured from preparation and $\tau>0$. The signed heat current along a jump record is $j(t)=\sum_k q_k\delta(t-t_k)$, where $q_k$ is the signed heat increment of a monitored exchange at time $t_k$. Its two-time moment is $C_{\rho_0}(u,\tau)=\langle j(u+\tau)j(u)\rangle_{\rho_0}$. The difference $\Delta C=C_{\rho_0}-C_{\rho_{\rm ss}}$ compares the prepared and stationary ensembles under the same dynamics. Using the physical deviation $X=\rho_0-\rho_{\rm ss}$ of Sec.~\ref{sec:selection-law}, and the first counting derivative $\mathcal M_1=\partial_s\mathcal L_s|_{s=0}$ (the operator-space counterpart of $M_{\rm c}$ in Sec.~\ref{sec:minimal} for cold heat), we obtain
\begin{equation}\label{eq:temporal-full}
 \Delta C(u,\tau)=\tr\left[\mathcal M_1\ee^{\mathcal L\tau}
 \mathcal M_1\ee^{\mathcal Lu}X\right].
\end{equation}
The first counting operation weights emission and absorption at time $u$ with opposite signs. The intervening propagator includes all possible jumps before the second exchange, so the two exchanges need not be consecutive. The result is a difference of raw current moments, rather than a joint probability or a covariance with the product of mean currents subtracted.

Although $\mathcal P_1X=0$, the signed operator produced by the first counting operation, $\mathcal M_1\ee^{\mathcal Lu}X$, can have a nonzero slow projection. Inserting the slow part $\ee^{-\lambda_1\tau}\mathcal P_1$ of the intervening propagator into Eq.~\eqref{eq:temporal-full} gives
\begin{align}\label{eq:temporal-kernel}
 \Delta C(u,\tau)\big|_{\lambda_1}
 &=\ee^{-\lambda_1\tau}g_X(u),\notag\\
 g_X(u)&=\tr\left[\mathcal M_1\mathcal P_1
 \mathcal M_1\ee^{\mathcal Lu}X\right].
\end{align}
At a given $u$, a nonzero $g_X(u)$ produces a slow exponential in the delay $\tau$. The dependence on $u$ is instead governed by the faster modes of the initial deviation.

To see how this exponential enters the accumulated-heat variance, integrate the slow part of the current moment over the two distinct exchange times within the observation interval $[0,t]$. The result is
\begin{align*}
 &2\int_0^t du\int_0^{t-u}d\tau\,
 \ee^{-\lambda_1\tau}g_X(u)\\
 &\quad=\frac{2}{\lambda_1}\int_0^t g_X(u)\,du
 -\frac{2\ee^{-\lambda_1t}}{\lambda_1}
 \int_0^t\ee^{\lambda_1u}g_X(u)\,du.
\end{align*}
The factor of two accounts for the two time orderings in the second raw moment of heat. The coincident-time contribution and the subtraction of the squared mean in forming the variance contain no exponential at $\lambda_1$ for $\mathcal P_1X=0$ (Appendix~\ref{app:resolvent}). The stationary and faster components of the intervening propagator likewise cannot generate the selected slow exponential (Appendix~\ref{app:temporal}). The first integral on the right approaches a constant with faster decays. The second converges as $t\to\infty$ because $X$ has neither a stationary nor a slow component and the remaining decay rates exceed $\lambda_1$. Consequently the coefficient of $\ee^{-\lambda_1t}$ in $\Delta\kappa_2(t)$ is
\begin{equation}\label{eq:temporal-integral}
 \boxed{A_2=-\frac{2}{\lambda_1}
 \int_0^\infty\!\ee^{\lambda_1u}g_X(u)\,du.}
\end{equation}
This is the time-integral form of the regular-resolvent result in Eq.~\eqref{eq:A2_thm} (Appendix~\ref{app:temporal}). A vanishing $A_2$ requires the weighted integral to vanish, but does not require $g_X(u)$ to vanish at each time.

Figure~\ref{fig:temporal}(a) shows the current-moment differences for the four-level preparation in Fig.~\ref{fig:coherence}(c). At both $\gamma_0u=0$ and $1$, their magnitudes approach the slow contribution $\ee^{-\lambda_1\tau}|g_X(u)|$ as the delay increases, with $\lambda_1/\gamma_0\simeq0.12843$. The full moment difference crosses zero at an intermediate delay for $\gamma_0u=1$, owing to the contributions of faster modes. Thus the slow exponential that is absent from the variance difference is still present in the resolved moments.

Define the weighted amplitude $K(u)=\ee^{\lambda_1u}g_X(u)$ and its integral $I(U)=\int_0^U K(u)\,du$. Figure~\ref{fig:temporal}(b) shows that $K(u)$ changes sign at $\gamma_0u\simeq0.575$. The two times in panel (a) lie on opposite sides of this zero. Although the negative contribution accumulates first, the positive contribution at later times cancels it, as seen in $I(U)$ in panel (c). The integral over all $u$ vanishes, as obtained from the resolvent and direct quadrature in Appendix~\ref{app:temporal}. Equation~\eqref{eq:temporal-integral} then gives $A_2=0$. Resolving the exchange times thus gives access to the same slow rate as the third integrated cumulant, even at the second order in the current.

Temporal resolution also affects how well a preparation can be distinguished from equilibrium. Divide an observation interval of duration $t$ into two equal parts, with cold heats $Q_1$ and $Q_2$. Retaining their pair $Z=(Q_1,Q_2)$ gives more detail than retaining only their sum $Q=Q_1+Q_2$. For the four-level preparation of Sec.~\ref{sec:quantum-flagship}, consider the family
\[
 \rho_\theta=\rho_\beta+\theta X,\qquad X=\varepsilon Y,
 \quad -1\le\theta\le1,
\]
with the same direction $Y$ and $\varepsilon=0.02$. The dimensionless parameter $\theta$ sets the signed preparation amplitude relative to this deviation; $\theta=0$ corresponds to Gibbs initialization. For a record $R$ with outcomes $z$ of probability $p_\theta(z)$, the classical Fisher information about $\theta$ at zero is
\[
 I_R=\sum_z\frac{[\partial_\theta p_\theta(z)|_{\theta=0}]^2}
 {p_0(z)},
\]
where the sum is over outcomes with nonzero probability at $\theta=0$. Since $Q$ is a function of $Z$, $I_Z\ge I_Q$: the logarithmic derivative of the total-heat probability (its score) is the conditional mean of the score of the pair at fixed total heat (Appendix~\ref{app:info}). At $\gamma_0t=3$ the calculated values per ideal record are
\begin{equation}\label{eq:two-window-fi}
 I_Z\simeq5.1940\times10^{-5}>
 I_Q\simeq1.2582\times10^{-5}.
\end{equation}
Keeping the two counts separately gives about $4.13$ times the Fisher information of the total count. This comparison concerns the complete finite-time distributions, including faster transients and long-time offsets. It measures sensitivity to the preparation parameter at fixed generator, rather than precision in estimating the slow eigenvalue. Appendix~\ref{app:info} gives the probability calculation and the information inequality; Appendix~\ref{app:stats} considers finite-shot estimation of the variance coefficient for a calibrated generator.

\subsection{Hamiltonian control of cumulant selection}\label{sec:kerr}

The cancellation in Eq.~\eqref{eq:temporal-integral} was realized by selecting a coherence direction at fixed dynamics. Can a change in the energy spectrum produce the same cancellation using populations alone? To make the connection explicit, consider a diagonalizable population generator with real eigenvalues $-\lambda_j$ and biorthogonal right and left eigenvectors $r_j$ and $\ell_j$, normalized by $\ell_i^{\mathsf T}r_j=\delta_{ij}$. A population deviation $\delta\boldsymbol p$, representing the physical deviation $X$ without stationary or slow components, can be expanded as $\delta\boldsymbol p=\sum_{j\ge2}a_jr_j$. If $M_1$ denotes the first derivative of its tilted generator, the temporal integral gives the mode sum of Eq.~\eqref{eq:A2_modes},
\[
 A_2=-\frac{2J_1}{\lambda_1}
 \sum_{j\ge2}\frac{a_j\ell_1^{\mathsf T}M_1r_j}
 {\lambda_j-\lambda_1},\qquad
 J_1=\boldsymbol{1}^{\mathsf T}M_1r_1.
\]
The factor $J_1$ measures the change in the signed current per unit displacement along the slow mode. The terms in the sum measure how the faster modes contribute to the slow projection after counting, weighted by their initial amplitudes and rate separations. When $J_1$ is nonzero, cancellation requires these terms to sum to zero.

Consider an oscillator with Kerr Hamiltonian, in units with $\hbar=1$,
\[
 H_K=\omega a^\dagger a+\frac{K}{2}a^{\dagger2}a^2,
\]
where $a$ is the annihilation operator, $\omega$ the harmonic frequency and $K$ the anharmonicity. The energy released in a transition $n\to n-1$ is $\Omega_n=\omega+K(n-1)$. Varying $K$ changes the transition energies but not the number-state eigenvectors. For a thermal reservoir $b$, the frequency-resolved transition rates are
\begin{align*}
 W^{(b)}_{n-1\leftarrow n}
 &=n g_b(\Omega_n)[1+n_B(\beta_b\Omega_n)],\\
 W^{(b)}_{n\leftarrow n-1}
 &=\ee^{-\beta_b\Omega_n}W^{(b)}_{n-1\leftarrow n},
\end{align*}
where $g_b$ is the bath spectral factor, $n_B(x)=(\ee^x-1)^{-1}$, and here $\beta_b=1/(k_{\rm B}T_b)$ has units of inverse energy. Thus even for constant $g_b$, changing $K$ modifies both the rates and the signed energies $\pm\Omega_n$ entering the heat count. We first consider positive $K$ with distinct adjacent transition frequencies resolved on the dissipative scale; the conditions for this description are discussed below.

\begin{figure}[!t]
\centering
\includegraphics[width=\columnwidth]{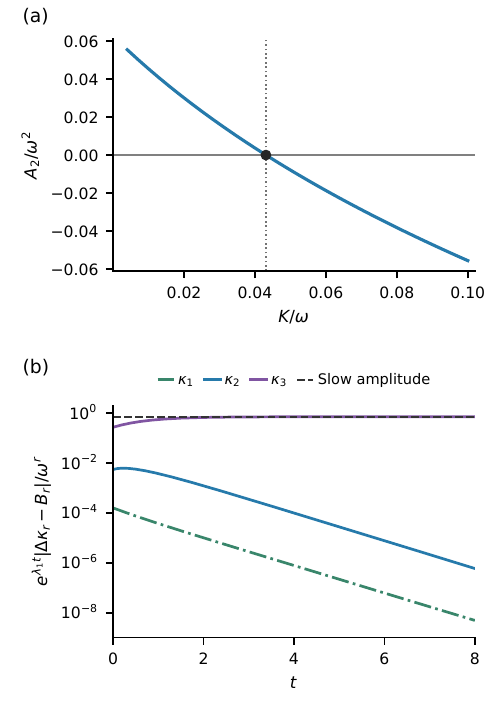}
\caption{\label{fig:kerr}\textbf{Selection of heat cumulants by Kerr anharmonicity.} The oscillator is coupled to reservoirs at $\beta_{\mathrm c}\omega=\ln4$ and $\beta_{\mathrm h}\omega=\ln2$, with flat spectral factors $g_{\mathrm c}=0.75$ and $g_{\mathrm h}=0.4$ in the rate units of Appendix~\ref{app:kerr}. (a) Coefficient $A_2/\omega^2$ of the slow cold-heat variance contribution as a function of $K/\omega$. The initial mixture [Eq.~\eqref{eq:kerrprep}] is adjusted at each $K$ to cancel the slow population projection. The marker identifies the variance zero $K_\star/\omega\simeq0.04310$, at which $q(K_\star)\simeq0.26444$. (b) Absolute values of the first three cumulant differences after offset subtraction, multiplied by $\ee^{\lambda_1t}/\omega^r$ (where $r$ is the cumulant order), at $K_\star$. The stationary reference is evaluated at the same $K_\star$. The first two curves tend to zero; the third approaches the spectral prediction $|A_3|/\omega^3\simeq0.72460$ (dashed). The calculation retains 30 Fock levels and uses $\omega=1$; time and rates are given before the common weak-coupling rescaling described in Appendix~\ref{app:kerr}.}
\end{figure}

At fixed bath temperatures and spectra, take the number-state mixture
\begin{equation}\label{eq:kerrprep}
 \rho_0(K)=[1-q(K)]|0\rangle\langle0|+q(K)|2\rangle\langle2|.
\end{equation}
Both the stationary populations $\pi(K)$ and the left eigenvector $\ell_1(K)$ of the slow population mode depend on $K$. Writing $e_n$ for the unit population vector of number state $n$, the condition $\ell_1(K)^{\mathsf T}[(1-q)e_0+qe_2-\pi(K)]=0$ fixes the weight,
\[
 q(K)=\frac{\ell_1(K)^{\mathsf T}[\pi(K)-e_0]}
 {\ell_1(K)^{\mathsf T}(e_2-e_0)}.
\]
The denominator is nonzero and $0<q(K)<1$ over the interval in Fig.~\ref{fig:kerr}(a) (Appendix~\ref{app:kerr}). The physical deviation $X(K)=\rho_0(K)-\rho_{\rm ss}(K)$ has no coherence. In the sampled resolved positive-$K$ regime, the slow population decay is also the smallest nonzero decay rate of the full truncated quantum generator. The retuning therefore imposes $\mathcal P_1X(K)=0$. To select the third cumulant, the remaining conditions from Eq.~\eqref{eq:filter} are
\begin{equation}\label{eq:kerrstar}
 A_2(K_\star)=0,\qquad
 \left.F_{X(K)}'''(0)\right|_{K=K_\star}\ne0,
\end{equation}
where the counting responses are evaluated with the generator at each $K$. The second condition gives the third-order amplitude at the variance zero, according to Eq.~\eqref{eq:Sr}.

Figure~\ref{fig:kerr}(a) shows the sign change in $A_2$ at $K_\star/\omega\simeq0.04310$ for the flat spectra and temperatures in the caption. The corresponding occupation weight is $q(K_\star)\simeq0.26444$. The mode sum identifies the mechanism: $J_1$ remains nonzero, but the weighted terms in the sum cancel. This is the same type of cancellation as in the time integral of Fig.~\ref{fig:temporal}, rather than the vanishing signed-current response responsible for the zero in Fig.~\ref{fig:classical}(c). Here changing the Hamiltonian modifies the rates and counting weights, while adjusting the preparation preserves the cancellation from the state. No coherence is needed.

At $K_\star$, Fig.~\ref{fig:kerr}(b) shows the magnitudes $|\Delta\kappa_r(t)-B_r|$ multiplied by $\ee^{\lambda_1t}/\omega^r$. This scaling compensates for the decay at the global gap and expresses the result in units of $\omega^r$. A faster decay tends to zero after rescaling, whereas a surviving slow exponential approaches a nonzero constant. The first two curves tend to zero and the third approaches $|A_3|/\omega^3\simeq0.72460$, in agreement with the independently calculated tilted-projector coefficient. Away from the variance zero, the third cumulant can also contain the time-dependent term proportional to $t\ee^{-\lambda_1t}$ in Eq.~\eqref{eq:S23}; a constant rescaled limit is not generally expected.

At the cancellation point, both the stationary cold-heat current and the stationary variance growth rate are positive (Appendix~\ref{app:kerr}). The slow variance contribution vanishes without suppressing steady heat transport. The location of its zero depends on the bath spectra and the preparation family; for the present parameters the cancellation point converges as the Fock cutoff increases (Appendix~\ref{app:kerr}). The result concerns the finite-dimensional, cutoff-converged realization, rather than a statement about the entire infinite-dimensional spectrum.

The frequency-resolved treatment requires dissipative linewidths smaller than the separations of distinct transition frequencies. At fixed positive $K$, multiplying all dissipative rates by a common small factor reduces these linewidths, rescales the relaxation times, and leaves the stationary populations, population eigenvectors and variance zero unchanged. At $K=0$ the transition frequencies coincide, so the jump operators must be grouped and the full quantum spectrum changes. The harmonic population-sector identity in Appendix~\ref{app:kerr} separately shows that stationary mean occupation does not require stationary heat fluctuations. The selection in Fig.~\ref{fig:kerr}, by contrast, refers to the global slow rate of the resolved anharmonic oscillator.

\section{Discussion and outlook}\label{sec:operational}

The interpretation of heat measurements in accelerated relaxation~\cite{Chatterjee2023,NavaEgger2024,MoroderEtAl2024Thermo,BaguiEtAl2026Observables} requires distinguishing the two physical comparisons in Figs.~\ref{fig:classical} and \ref{fig:coherence}. The Mpemba crossing compares the convergence of two nonstationary preparations, whereas the comparison with stationary initialization isolates the preparation-dependent contributions to the heat statistics. Although the latter removes the common asymptotic growth of the cumulants, their differences generally retain constant offsets and decaying contributions. State tomography at successive times and counting exchanges over a finite interval therefore provide complementary descriptions of relaxation.

The choice of measurement is important when interpreting a missing decay. For example, a variance with no slow contribution may still depend on the preparation through faster transients and its long-time offset. It is also possible for the same decay to be present in another reservoir or in correlations at resolved exchange times. These alternatives involve different statistics of the exchanges generated by the same dynamics~\cite{EspositoHarbolaMukamel2009,LandiEtAl2024,MenczelEtAl2026FPT}. The distinction is related to thermodynamic inference from partially observed trajectories, where statistics of successive transitions and resolved trajectory segments can constrain dissipation~\cite{SkinnerDunkel2021,DeguntherEtAl2024,Seifert2026CoarseGraining}. Here the dynamics and initial preparation are specified, and the question is which contributions to the relaxation can be retained by a given measurement. For quantum preparations this depends on the orientation of the state relative to the reservoir coupling operators~\cite{GerrySegal2023,SarmahGoswami2023}. A reservoir may be sensitive to only certain combinations of coherences; adding controllable coherence directions need not increase the number of independent counting responses. For reconstruction from the complete heat distribution, independent responses need not imply comparable sensitivity to all directions, as illustrated by the singular values in Appendix~\ref{app:info}.

Experimental studies of accelerated initialization and reset~\cite{BaoHou2025TemporaryReset,LejeuneEtAl2026QubitReset} could combine measurements of the system state with measurements of the energy exchanged with a selected reservoir. To test the predicted cancellation, the relaxation generator and initial preparation must be calibrated, and the signs and energies of the relevant exchanges must be resolved. Two sources of error have different physical consequences. An error in the preparation can introduce a slow component into the state itself, whereas unequal detection efficiencies for emissions and absorptions can produce a slow variance contribution without changing the state dynamics (Appendix~\ref{app:selection-robustness}). If each emission and absorption is detected independently with the same probability $\eta$, the slow variance coefficient scales as $\eta^2$ for a preparation with zero slow projection. The cancellation is then preserved, although nonzero slow signals are attenuated. Comparing the state and heat statistics can help distinguish preparation errors from errors in the recorded exchanges.

Selecting the cumulant in which a decay appears does not determine how precisely its amplitude or decay rate can be inferred from a finite sample. The examples in Appendices~\ref{app:stats} and \ref{app:info} address inference with calibrated dynamics: the former estimates a slow variance coefficient from raw moments, and the latter compares the information about an initial coherence amplitude retained by different heat records. In practice, higher cumulants and temporally resolved correlations have different sampling requirements. The selection criterion identifies candidate measurements, but choosing among them requires accounting for the sizes of their responses, sampling fluctuations and detector resolution. Determining which measurement gives the most precise estimate of an unknown relaxation rate is an open problem in this setting.

The general selection law relies on the spectral separation specified in Sec.~\ref{sec:selection-law}. Appendix~\ref{app:boundaries} shows how the variance calculation extends to a semisimple degenerate slow eigenvalue, for which the entire slow eigenspace must be removed from the initial deviation, and gives a defective example in which a polynomial time factor survives in the variance of counted jump activity. Both examples in that appendix count transitions rather than signed heat. Extending the cumulant-order criterion to a complex-conjugate slow pair would require treating both oscillatory contributions together. For the quantum models, the frequency resolution of the dissipative dynamics is also essential: resolving a splitting within an excited manifold can remove the coherence sensitivity found at exact degeneracy. The harmonic limit in Appendix~\ref{app:kerr} and the dressed quantum Rabi realization in Appendix~\ref{app:qrm} illustrate the importance of the full quantum spectrum and of the reservoir transition operators. Beyond the Markovian regime, a corresponding selection principle would need to account for memory in the propagation between exchanges and in the counting statistics~\cite{FlindtEtAl2008,Strachan2025}.

\section{Conclusion}\label{sec:conclusion}

When heat cumulants are compared with those for stationary initialization, their differences can approach their long-time offsets more slowly than the state approaches stationarity. Accelerating state relaxation is therefore distinct from eliminating slow transients in the statistics of exchanges with the environment. The selection law shows that this distinction can be controlled: at fixed dynamics, the preparation and the choice of counted reservoir can determine the first statistical order in which a relaxation rate appears. The spectrum of the generator specifies the available decay rates, but not their visibility in a particular measurement.

For relaxation spectroscopy, this means that a preparation designed to suppress a slow decay in the state can still be used to probe that rate through environmental measurements. When the selection criterion admits a nonzero response, one can choose a cumulant that retains the decay. As the four-level example demonstrates, correlations between exchanges at distinct times can offer a second-order alternative when the slow contribution to the integrated variance vanishes. Heat counting also provides a means of distinguishing initial quantum states with identical energy probabilities, by exploiting the sensitivity of reservoir couplings to coherence within degenerate manifolds. These possibilities suggest measurement protocols complementary to instantaneous measurements of system observables.

For dissipative state preparation and reset, the time required to reach a target state and the transient fluctuations of the associated energy exchange are separate considerations. In thermal devices operated over finite intervals, the same distinction is relevant whenever fluctuations of the transferred heat matter in addition to its mean. Our results identify preparation, reservoir coupling and Hamiltonian parameters as means of tailoring particular decaying contributions to those fluctuations. This opens the possibility of designing relaxation protocols with two distinct objectives: rapid convergence of the state and control of the energy-exchange statistics generated during that convergence.

\begin{acknowledgments}
OpenAI ChatGPT (including GPT-6)  was used for language editing, bibliographic organization, and code-assisted analytical and numerical cross-checks. The authors specified the physical model and validation criteria, checked the resulting calculations against analytic identities and numerical convergence tests, and assume full responsibility for the manuscript.
\end{acknowledgments}

\section*{Data availability}
The numerical data supporting the figures and the numerical results in the appendices can be regenerated using the accompanying Jupyter notebooks. The notebooks and numerical data are available from the corresponding author upon reasonable request.

\appendix

\section{Resolvent derivation and minimal thermal conductor}\label{app:resolvent}

\subsection{The slow residue in an integrated-current variance}

We derive the coefficient $A_2$ of the slow exponential in the variance difference, introduced in Sec.~\ref{sec:minimal}. Consider a finite irreducible classical jump process with column generator $L$ and stationary distribution $\boldsymbol\pi$. Its slowest nonstationary eigenvalue is real and algebraically simple, $-\lambda_1$, with $\lambda_1>0$ strictly smaller than the decay rates of all other nonstationary modes, as in Sec.~\ref{sec:selection-law}. We compare an initial distribution $\boldsymbol p_0$ with stationary initialization, using the same generator and counted reservoir. The actual population deviation is $\delta\boldsymbol p=\boldsymbol p_0-\boldsymbol\pi$, the population-vector representation of $X$ in Sec.~\ref{sec:selection-law}.

To count heat deposited in the cold reservoir, the tilted generator $L_s$ multiplies the cold jump gain from level $j$ to level $i$ by $\ee^{s(E_j-E_i)}$. The escape rates and hot-bath gains are unchanged, so $L_0=L$~\cite{BagretsNazarov2003,EspositoHarbolaMukamel2009,AgarwallaLiWang2012,LandiEtAl2024}. Define $M_k=\partial_s^k L_s|_{s=0}$. The vector $\ee^{L_st}\boldsymbol p_0$ generates the joint statistics of the heat and final system level. Its $r$th counting derivative
\[
 \boldsymbol q_r(t)=\left.\partial_s^r[\ee^{L_st}\boldsymbol p_0]\right|_{s=0}
\]
contains the contribution to the $r$th raw heat moment from trajectories ending in each level. In particular, $\boldsymbol q_0(t)$ is the ordinary population distribution, and $m_r(t)=\boldsymbol1^{\mathsf T}\boldsymbol q_r(t)$ is the raw moment of the accumulated heat. Differentiating the tilted rate equation with respect to $s$ gives
\begin{subequations}\label{eq:moment_ode}
\begin{align}
 \dot{\boldsymbol q}_0&=L\boldsymbol q_0,\\
 \dot{\boldsymbol q}_1&=L\boldsymbol q_1+M_1\boldsymbol q_0,\\
 \dot{\boldsymbol q}_2&=L\boldsymbol q_2+2M_1\boldsymbol q_1+M_2\boldsymbol q_0.
\end{align}
\end{subequations}
Initially no heat has been counted, so $\boldsymbol q_0(0)=\boldsymbol p_0$ and $\boldsymbol q_r(0)=0$ for $r\ge1$. The $M_2$ term weights individual jumps by their squared heat increments. The term with two applications of $M_1$ accounts for exchanges at distinct times.

For the unit-gap conductor of Sec.~\ref{sec:minimal}, let $D_{\mathrm c}$ and $U_{\mathrm c}$ be the cold downward and upward gain matrices, respectively. Then $L_s=L+(\ee^s-1)D_{\mathrm c}+(\ee^{-s}-1)U_{\mathrm c}$, so $M_1=D_{\mathrm c}-U_{\mathrm c}$ and $M_2=D_{\mathrm c}+U_{\mathrm c}$. At distinct times $u$ and $u+\tau$ ($\tau>0$), the signed current moment is
\[
 C_{\boldsymbol p_0}(u,\tau)=\boldsymbol1^{\mathsf T}M_1
 \ee^{L\tau}M_1\ee^{Lu}\boldsymbol p_0.
\]
Its connected counterpart subtracts the product of the two mean currents. The propagator includes all intervening jumps. Restricting it to paths with no intervening monitored jump would instead give the propagation used in waiting-time statistics between observed events~\cite{VanderMeerErtelSeifert2022}. The coincident-time term, absent from this expression for $\tau>0$, is supplied by $M_2$ in Eq.~\eqref{eq:moment_ode}.

Let $\Delta\boldsymbol q_r$ and $\Delta m_r$ denote the differences of the moment vectors and raw moments from their stationary-initialization values. Define the Laplace transform $\widehat h(z)=\int_0^\infty\ee^{-zt}h(t)\,dt$ for sufficiently large $\operatorname{Re}z$ and the resolvent $G(z)=(zI-L)^{-1}$. Applying this transform to Eq.~\eqref{eq:moment_ode}, with the initial difference $\delta\boldsymbol p$ and zero differences of the higher moment vectors at $t=0$, yields successively
\begin{align*}
 \widehat{\Delta\boldsymbol q}_0&=G(z)\delta\boldsymbol p,\\
 \widehat{\Delta\boldsymbol q}_1&=G(z)M_1\widehat{\Delta\boldsymbol q}_0,\\
 \widehat{\Delta\boldsymbol q}_2&=G(z)\bigl(2M_1\widehat{\Delta\boldsymbol q}_1
 +M_2\widehat{\Delta\boldsymbol q}_0\bigr).
\end{align*}
Probability conservation gives $\boldsymbol1^{\mathsf T}G(z)=\boldsymbol1^{\mathsf T}/z$. Substituting the moment vectors and summing their entries therefore gives
\begin{subequations}\label{eq:laplace_mom}
\begin{align}
 \widehat{\Delta m}_1(z)&=\frac{1}{z}\boldsymbol1^{\mathsf T}M_1G(z)\delta\boldsymbol p,\\
 \widehat{\Delta m}_2(z)&=\frac{1}{z}\boldsymbol1^{\mathsf T}
 \big[M_2G(z)+2M_1G(z)M_1G(z)\big]\delta\boldsymbol p.
\end{align}
\end{subequations}
These expressions show which propagators can produce the slow decay. A term proportional to $(z+\lambda_1)^{-1}$ in the Laplace transform corresponds to an exponential $\ee^{-\lambda_1t}$ in time, with amplitude given by the residue of the transform at $z=-\lambda_1$.

Let $P_0$ and $P_1$ denote the stationary and slow spectral projectors. The resolvent decomposes as
\begin{equation}\label{eq:res_decomp}
 G(z)=\frac{P_0}{z}+\frac{P_1}{z+\lambda_1}+G_>(z),
 \quad P_0=\boldsymbol\pi\boldsymbol1^{\mathsf T}.
\end{equation}
The contribution $G_>(z)$ from the faster modes is regular at $z=-\lambda_1$, even if some of those modes belong to Jordan blocks. The part of $G$ regular at this pole has value $G_{\rm reg}(-\lambda_1)=-P_0/\lambda_1+G_>(-\lambda_1)$. Normalization implies $P_0\delta\boldsymbol p=0$, and the preparation is chosen so that $P_1\delta\boldsymbol p=0$. Hence $G(z)\delta\boldsymbol p$ has no slow pole. Neither the mean heat nor the single-jump term with $M_2$ can produce the slow exponential. In the term with two counting derivatives $M_1$ in Eq.~\eqref{eq:laplace_mom}, however, $M_1G(z)\delta\boldsymbol p$ can have a nonzero projection onto the slow mode. The only slow pole then comes from the intervening resolvent, giving
\begin{equation}\label{eq:A2_thm}
\begin{aligned}
 \underset{z=-\lambda_1}{\operatorname{Res}}\widehat{\Delta m}_2(z)
 ={}&-\frac{2}{\lambda_1}\boldsymbol1^{\mathsf T}M_1P_1M_1\\
 &\times G_{\rm reg}(-\lambda_1)\delta\boldsymbol p.
\end{aligned}
\end{equation}
The factor $-1/\lambda_1$ is the value of $1/z$ at the slow pole. The residue is thus determined by the first counting operation, propagation in the slow eigenspace, and the signed current measured by the second operation.

For a diagonalizable population generator with real eigenvalues $-\lambda_n$, choose right and left population eigenvectors $r_n$ and $\ell_n$ with $\ell_m^{\mathsf T}r_n=\delta_{mn}$. Expanding $\delta\boldsymbol p=\sum_{n\ge2}a_nr_n$ gives $G_{\rm reg}(-\lambda_1)\delta\boldsymbol p=\sum_{n\ge2}a_nr_n/(\lambda_n-\lambda_1)$. With $P_1=r_1\ell_1^{\mathsf T}$, the residue takes the following form, which also gives the variance coefficient $A_2$ as shown below:
\begin{equation}\label{eq:A2_modes}
\begin{aligned}
 A_2&=-\frac{2J_1}{\lambda_1}
 \sum_{n\ge2}\frac{a_n\ell_1^{\mathsf T}M_1r_n}{\lambda_n-\lambda_1},\\
 J_1&=\boldsymbol1^{\mathsf T}M_1r_1.
\end{aligned}
\end{equation}
Here $J_1$ is the signed-current response to the slow population mode. The sum describes the projection onto that mode after counting from each faster component of the initial deviation. The rate separations weight those contributions differently, as in the time integral of Sec.~\ref{sec:temporal}.

To pass from the second raw moment to the variance, write the stationary-initialization mean as $m_1^{(\pi)}(t)=j_\pi t$, with $j_\pi=\boldsymbol1^{\mathsf T}M_1\boldsymbol\pi$. Since $\kappa_2=m_2-m_1^2$, the variance difference is
\begin{equation}\label{eq:vardiff}
 \Delta\kappa_2(t)=\Delta m_2(t)
 -2j_\pi t\,\Delta m_1(t)-[\Delta m_1(t)]^2.
\end{equation}
The mean difference approaches a constant $B_1$ with only faster decays. Multiplication by $t$ or squaring it does not introduce the slow exponential; products of faster decays remain faster. Thus the residue in Eq.~\eqref{eq:A2_thm} equals $A_2$, the coefficient in the variance difference. The linear growth of the second raw-moment difference cancels against the mean-product term in Eq.~\eqref{eq:vardiff}: $\Delta\boldsymbol q_1(t)$ approaches $\boldsymbol\pi B_1$, because its source $M_1\ee^{Lt}\delta\boldsymbol p$ decays and only the stationary component of its integral survives. Equation~\eqref{eq:moment_ode} then gives $d\Delta m_2/dt\to 2j_\pi B_1$. The variance difference has no linear growth and approaches the offset $B_2$ of Eq.~\eqref{eq:general-boundary-offset}.

The same derivation applies to the quantum jump dynamics of Sec.~\ref{sec:selection-law}. The moment vectors become operators $\partial_s^r[\ee^{\mathcal L_st}\rho_0]|_{s=0}$, $\boldsymbol1^{\mathsf T}$ becomes the trace, and $M_k$ becomes $\mathcal M_k=\partial_s^k\mathcal L_s|_{s=0}$. Trace preservation gives $\tr[\mathcal G(z)O]=\tr(O)/z$ for $\mathcal G(z)=(z\mathcal I-\mathcal L)^{-1}$, where $\mathcal I$ is the identity superoperator and $O$ is an arbitrary operator. With the actual physical deviation $X$ satisfying $\mathcal P_1X=0$, the same pole calculation gives
\[
 A_2=-\frac{2}{\lambda_1}\tr\left[\mathcal M_1\mathcal P_1
 \mathcal M_1\mathcal G_{\rm reg}(-\lambda_1)X\right].
\]
This is the operator-space coefficient used in Sec.~\ref{sec:temporal}; Appendix~\ref{app:temporal} connects it to the weighted integral of the resolved current moment.

\subsection{Three-level cold-heat rates and preparations}

For the three-level conductor, the generator is given by Eq.~\eqref{eq:sec2_L}. The first counting derivative for the cold bath is $M_{1,\mathrm c}=M_{\mathrm c}$ in Eq.~\eqref{eq:sec2_M1}. Since each exchange carries one unit of energy, the first and second derivatives are
\begin{equation}\label{eq:3rate}
 M_{1,\mathrm c}=D_{\mathrm c}-U_{\mathrm c},\qquad
 M_{2,\mathrm c}=D_{\mathrm c}+U_{\mathrm c}.
\end{equation}

Let $\boldsymbol r_{\mathrm s}$ and $\boldsymbol r_{\mathrm f}$ denote the slow and fast right eigenvectors, each normalized to have first component one as in Sec.~\ref{sec:minimal}. The two preparations compared in Fig.~\ref{fig:classical}(a) take the form
\begin{equation}\label{eq:strong_initial}
 \boldsymbol p_{\mathrm s}(0)=\boldsymbol\pi+\varepsilon\boldsymbol r_{\mathrm f},
 \quad\boldsymbol p_{\mathrm{near}}(0)=\boldsymbol\pi+\varepsilon_{\mathrm{near}}\boldsymbol r_{\mathrm s}.
\end{equation}
The amplitudes are chosen to give positive distributions, with the fast-mode preparation initially farther from stationarity. Its actual deviation is $\delta\boldsymbol p=\varepsilon\boldsymbol r_{\mathrm f}$. Substituting this single mode into Eq.~\eqref{eq:A2_modes}, with $\lambda_1=\lambda_{\mathrm s}$, gives Eq.~\eqref{eq:sec2_factor}.

The crossing of the distances in Fig.~\ref{fig:classical}(a) is not restricted to total variation. For the same two preparations we evaluate the classical relative entropy
\[
 D_{\rm rel}(\boldsymbol p\Vert\boldsymbol\pi)=\sum_i p_i\ln(p_i/\pi_i)
\]
using their exact exponential trajectories. At the parameters of Fig.~\ref{fig:classical}(a), with $\varepsilon=1/20$ and $\varepsilon_{\rm near}=1/50$, the two relative entropies cross at $t\simeq1.187$ in the time units of Sec.~\ref{sec:minimal}, with the initially farther preparation becoming closer to stationarity.

For the nonequilibrium benchmark, the stationary cold-heat current is positive. The slow coefficient concerns the transient difference from stationary initialization, not this steady current.

These bath-labelled transitions define a classical continuous-time Markov jump process with exponential residence times. A microscopic quantum Davies realization at the common Bohr frequency additionally specifies the reservoir coupling operators and the secular jump block. The full population and coherence spectrum of that realization determines its global slow rate.

\subsection{Cancellation as a function of temperature and rates}\label{app:kinetic-map}

Figure~\ref{fig:classical}(c) uses the three-level rate family of Eq.~\eqref{eq:sec2_L} with $\beta_{\mathrm h}=\ln2$, $f_1=3/4$, $f_2=1/2$, varying $\Delta\beta=\beta_{\mathrm c}-\beta_{\mathrm h}$ and the positive upper-to-lower downward-rate ratio $g$. At fixed fractions $f_i$, the stationary distribution depends on the bath temperatures but not on $g$, as follows from Eq.~\eqref{eq:sec2_L}. The slow and fast eigenvectors are $\boldsymbol r_{\mathrm{s,f}}=\boldsymbol r(\lambda_{\mathrm{s,f}})$, with $\boldsymbol r(\lambda)=(1,u-\lambda,\lambda-u-1)^{\mathsf T}$. The summed population process obeys detailed balance with respect to $\boldsymbol\pi$, even when the separate reservoirs carry nonzero stationary heat currents. In particular, $L\operatorname{diag}(\boldsymbol\pi)=\operatorname{diag}(\boldsymbol\pi)L^{\mathsf T}$. Thus multiplying the right eigenvector by $\operatorname{diag}(\boldsymbol\pi)^{-1}$ gives a left eigenvector after transposition. With the normalization of Sec.~\ref{sec:minimal},
\begin{equation}
 \boldsymbol\ell_{\mathrm s}^{\mathsf T}=
 \frac{\boldsymbol r_{\mathrm s}^{\mathsf T}
 \operatorname{diag}(\boldsymbol\pi)^{-1}}
 {\boldsymbol r_{\mathrm s}^{\mathsf T}
 \operatorname{diag}(\boldsymbol\pi)^{-1}\boldsymbol r_{\mathrm s}}.
\end{equation}
It obeys $\boldsymbol\ell_{\mathrm s}^{\mathsf T}\boldsymbol r_{\mathrm s}=1$, $\boldsymbol\ell_{\mathrm s}^{\mathsf T}\boldsymbol r_{\mathrm f}=0$, and $P_{\mathrm s}=\boldsymbol r_{\mathrm s}\boldsymbol\ell_{\mathrm s}^{\mathsf T}$. Because the initial total-variation distance of $\boldsymbol\pi+\varepsilon\boldsymbol r_{\mathrm f}$ is $\varepsilon\|\boldsymbol r_{\mathrm f}\|_1/2$ for $\varepsilon>0$, the map displays the amplitude-independent signed response
\begin{equation}
 R_2(\Delta\beta,g)=-\frac{4\,
 (\boldsymbol1^{\mathsf T}M_{\mathrm c}\boldsymbol r_{\mathrm s})
 (\boldsymbol\ell_{\mathrm s}^{\mathsf T}M_{\mathrm c}\boldsymbol r_{\mathrm f})}
 {\lambda_{\mathrm s}(\lambda_{\mathrm f}-\lambda_{\mathrm s})
 \|\boldsymbol r_{\mathrm f}\|_1}.
\end{equation}
Reversing the preparation direction reverses the sign of $R_2$, because the slow coefficient is linear in the deviation and the distance is unchanged. Within the displayed domain, the zero contour satisfies $\boldsymbol1^{\mathsf T}M_{\mathrm c}\boldsymbol r_{\mathrm s}=0$, while $\boldsymbol\ell_{\mathrm s}^{\mathsf T}M_{\mathrm c}\boldsymbol r_{\mathrm f}$ remains nonzero. The signed current of the hot reservoir need not satisfy the same cancellation condition. The hot curve in Fig.~\ref{fig:classical}(d) follows from the same expression with $M_{\mathrm c}$ replaced by $M_{\mathrm h}$, obtained by replacing $f_i$ with $1-f_i$ and $\beta_{\mathrm c}$ with $\beta_{\mathrm h}$ in Eq.~\eqref{eq:sec2_M1}. The eigenvectors, rates and initial-distance normalization are unchanged for the two monitored reservoirs at each point of the cut. 

\subsection{Third-cumulant selection by the monitored reservoir}\label{app:readout-order}

At the cold-current cancellation in Fig.~\ref{fig:classical}(c), we ask which heat cumulant first retains the slow rate. For a physical fast-mode preparation $\boldsymbol p_{\mathrm s}(0)=\boldsymbol\pi+\varepsilon\boldsymbol r_{\mathrm f}$, the two factors of Eq.~\eqref{eq:sec2_factor} satisfy
\begin{equation}\label{eq:dark_readout_condition}
 \boldsymbol1^{\mathsf T}M_{1,\mathrm c}\boldsymbol r_{\mathrm s}=0,
 \qquad \boldsymbol\ell_{\mathrm s}^{\mathsf T}M_{1,\mathrm c}\boldsymbol r_{\mathrm f}\ne0.
\end{equation}
For the fixed-temperature cut in Fig.~\ref{fig:classical}(d), this condition occurs at $g\simeq0.03156$, distinct from the $g=1$ benchmark in panels (a,b). 

The tilted cold-jump generator counts $+1$ for downward transitions
and $-1$ for upward transitions. Besides the first insertion
$M_{1,\mathrm c}=M_{\mathrm c}$ in Eq.~\eqref{eq:sec2_M1}, its second
counting derivative is
\begin{equation}\label{eq:dark_M2}
\begin{aligned}
 M_{2,\mathrm c}&=\begin{pmatrix}
 0&f_1&0\\
 f_1e^{-\beta_{\mathrm c}}&0&gf_2\\
 0&gf_2e^{-\beta_{\mathrm c}}&0
 \end{pmatrix},\\
 M_{3,\mathrm c}&=M_{1,\mathrm c}.
\end{aligned}
\end{equation}
Only the bath-resolved jump gains carry counting weights; the escape
rates do not. The corresponding hot insertions are obtained by
replacing $f_i$ by $1-f_i$ and $\beta_{\mathrm c}$ by
$\beta_{\mathrm h}$ in the bath-resolved terms, with the same sign
convention for energy deposited into that reservoir.

Although the signed cold current is insensitive to the slow population pattern at this point, the second counting derivative is not:
\begin{equation}\label{eq:dark_factors}
 \boldsymbol1^{\mathsf T}M_{2,\mathrm c}\boldsymbol r_{\mathrm s}\ne0.
\end{equation}
The squared-energy weight measures the sum, rather than the difference, of emission and absorption rates. The vanishing signed-current response therefore does not imply that the total exchange rate is insensitive to the slow population mode. To determine the third cumulant, we must include all third-order moment terms and the nonlinear conversion to cumulants.

The third unnormalized heat-moment vector obeys
\begin{equation}\label{eq:dark_moment3}
 \dot{\boldsymbol q}_3=L\boldsymbol q_3+3M_1\boldsymbol q_2+3M_2\boldsymbol q_1+M_3\boldsymbol q_0,
\end{equation}
where $\boldsymbol q_r(0)=0$ for $r\ge1$, as in
Eq.~\eqref{eq:moment_ode}. With $m_r=\boldsymbol1^{\mathsf T}\boldsymbol q_r$,
we calculate the third cumulant as
$\kappa_3=m_3-3m_2m_1+2m_1^3$, separately for the fast-only and
stationary initializations. At this point $A_{2,\mathrm c}=0$ and the initial slow projection vanishes, so the derivatives $F_X^{(k)}(0)$ vanish for $k=0,1,2$ for cold counting. By Eq.~\eqref{eq:filter}, the third-order amplitude is $A_{3,\mathrm c}=F_X^{(3)}(0)$ evaluated with the cold tilted generator, or equivalently $D_X^{(3)}(0)$ under these cancellations. We evaluate this derivative with the analytic spectral projectors and compare it with the cumulant calculated from the moment equations. Both calculations give
\begin{equation}\label{eq:dark_coefficients}
 A_{2,\mathrm c}=0,\qquad A_{3,\mathrm c}\ne0,
 \qquad A_{2,\mathrm h}\ne0.
\end{equation}

For the physical preparation at the cold-current zero, with
$\Delta\kappa_{3,\mathrm c}$ denoting the difference between the
prepared and stationary-initialization third cumulants,
\begin{equation}\label{eq:dark_kappa3}
 \Delta\kappa_{3,\mathrm c}(t)=B_{3,\mathrm c}
 +A_{3,\mathrm c}e^{-\lambda_{\mathrm s}t}
 +\text{faster terms}.
\end{equation}
For the cut in Fig.~\ref{fig:classical}(d), $\beta_{\rm c}=\ln4$, $\beta_{\rm h}=\ln2$, $f_1=3/4$ and $f_2=1/2$. At $g\simeq0.03156102$, using $\varepsilon=1/20$ and right eigenvectors normalized to have first component one, the tilted spectral derivatives give $A_{3,\rm c}\simeq0.016449$, and Eq.~\eqref{eq:A2_modes} gives $A_{2,\rm h}\simeq-0.0052454$ in cubed and squared gap units, respectively. The slow rate is $\lambda_{\rm s}\simeq0.034138$ in the rate units of Sec.~\ref{sec:minimal}. The cold third-order coefficient obtained from the tilted spectral weights agrees with the late-time coefficient extracted from the third-cumulant difference propagated with Eq.~\eqref{eq:dark_moment3}. By the linear selection law, $A_{3,\rm c}$ scales linearly with $\varepsilon$ while the preparation stays physical.

The cold variance still contains its offset and faster transients. Its vanishing slow coefficient therefore neither removes the preparation dependence of the heat distribution nor prevents the same decay from appearing in the third cold-heat cumulant. The hot variance reveals this rate without requiring higher-order statistics.

\section{Higher-order slow contributions and classical preparations}\label{app:hierarchy}

\subsection{Fourth-order slow contribution}

We extend the expressions for $S_2(t)$ and $S_3(t)$ in Eq.~\eqref{eq:S23} to fourth order and construct the population preparations used in Fig.~\ref{fig:hierarchy-check}. We retain the notation of Sec.~\ref{sec:selection-law}, with $X$ and $Y$ represented here by zero-sum population vectors rather than diagonal matrices. Thus $X=\boldsymbol p_0-\boldsymbol\pi=\varepsilon Y$ is the physical deviation. For the population generators considered below, let $\vartheta_j(s)$ and $P_j(s)$ be the tilted eigenvalues and spectral projectors. Where the tilted generator is diagonalizable, its moment-generating function for an initial distribution $\boldsymbol p$ is
\begin{equation}
 Z_{\boldsymbol p}(s,t)=\sum_j\ee^{\vartheta_j(s)t}
 \boldsymbol1^{\mathsf T}P_j(s)\boldsymbol p.
\end{equation}
The weights $b(s)$ and $v(s)$ in Eq.~\eqref{eq:branch_ab} are obtained by applying $\boldsymbol1^{\mathsf T}P_0(s)$ and $\boldsymbol1^{\mathsf T}P_1(s)$ to $\boldsymbol\pi$, respectively; $a_X(s)$ and $u_X(s)$ are obtained by applying the same rows to $X$. The stationary and simple slow branches are separated from the faster modes as assumed in Sec.~\ref{sec:selection-law}. Their contribution to the logarithm of the ratio of the generating functions is specified by
\begin{align}\label{eq:Ddef}
 D_X(s)&=\frac{v(s)+u_X(s)}{b(s)+a_X(s)}-\frac{v(s)}{b(s)},\notag\\
 \Delta\vartheta(s)&=\vartheta_1(s)-\vartheta_0(s).
\end{align}
The long-time offset $B_r$ is given by Eq.~\eqref{eq:general-boundary-offset}. For a preparation satisfying $P_1(0)X=0$, $D_X(0)=D_X'(0)=0$, as follows from the projector identities proved in Appendix~\ref{app:general-theorem}. The remaining contribution with exponential rate $\lambda_1$ is $S_r(t)$ in Eq.~\eqref{eq:Sr}.

To obtain the fourth-order term explicitly, expand the amplitude and the eigenvalue separation around zero counting field. With all derivatives on the right evaluated at $s=0$, we have
\begin{align*}
 D_X(s)&=\frac{D_X''}{2}s^2+\frac{D_X'''}{6}s^3
 +\frac{D_X^{(4)}}{24}s^4+O(s^5),\\
 \Delta\vartheta(s)&=-\lambda_1+\Delta\vartheta' s
 +\frac{\Delta\vartheta''}{2}s^2+O(s^3).
\end{align*}
Since $D_X(s)=O(s^2)$, only terms through second order in $s$ are required from the exponential to obtain the fourth derivative:
\begin{equation*}
\begin{aligned}
 \ee^{[\Delta\vartheta(s)+\lambda_1]t}
 &=1+\Delta\vartheta' ts\\
 &\quad+\frac{\Delta\vartheta'' t+(\Delta\vartheta')^2t^2}{2}s^2
 +O(s^3).
\end{aligned}
\end{equation*}
Multiplying the expansions and taking the fourth derivative at $s=0$ gives
\begin{equation}
\begin{aligned}
 \ee^{\lambda_1t}S_4(t)&=D_X^{(4)}\\
 &\quad+\big[4\Delta\vartheta'D_X'''+6\Delta\vartheta''D_X''\big]t\\
 &\quad+6(\Delta\vartheta')^2D_X''t^2.
\end{aligned}
\end{equation}
When $D_X''=0$, the quadratic term and the term proportional to $\Delta\vartheta''$ vanish. If $D_X'''$ also vanishes, the only remaining term is the constant $D_X^{(4)}=F_X^{(4)}(0)$, so $S_4(t)=F_X^{(4)}(0)\ee^{-\lambda_1t}$. More generally, if the first nonzero derivative of $D_X$ has order $m$, a cumulant of order $r\ge m$ can receive a slow contribution proportional to a polynomial of degree at most $r-m$ times $\ee^{-\lambda_1t}$. Vanishing derivatives of $\Delta\vartheta$ can reduce this degree. Such time factors originate from the counting-field dependence of the eigenvalue separation, even when the generator at zero counting field is diagonalizable.

For constructing the population preparations, it is useful to express the numerator of Eq.~\eqref{eq:FX} explicitly as a row acting on $X$:
\begin{align}\label{eq:N}
 F_X(s)&=\big[b(s)\boldsymbol1^{\mathsf T}P_1(s)\notag\\
 &\hspace{1.2em}-v(s)\boldsymbol1^{\mathsf T}P_0(s)\big]X,\notag\\
 D_X(s)&=\frac{F_X(s)}{b(s)[b(s)+a_X(s)]}.
\end{align}
The row depends on the generator and counted reservoir, not on the preparation. Its counting-field derivatives give the linear functionals $f_k(Y)=F_Y^{(k)}(0)$ introduced in Sec.~\ref{sec:preparation-construction}. Since the denominator of $D_X$ equals one at $s=0$, imposing the successive linear conditions on $F_X$ selects the first surviving slow contribution without imposing nonlinear constraints on the cumulants themselves.

\subsection{Population preparations selecting third and fourth order}

\begin{figure}[t]
\centering
\includegraphics[width=0.98\columnwidth]{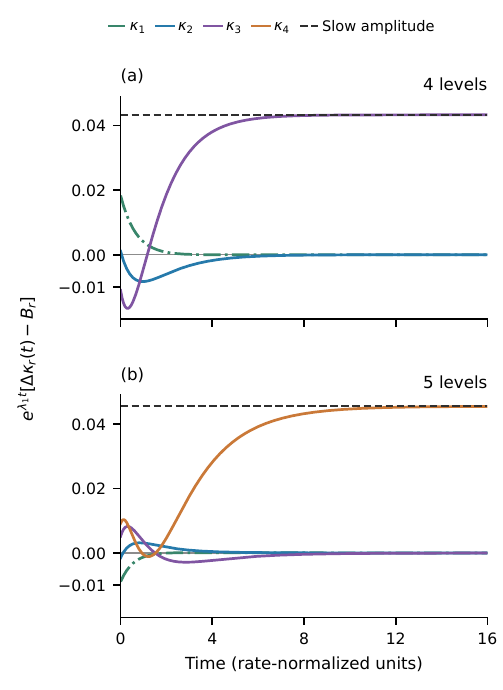}
\caption{\label{fig:hierarchy-check}\textbf{Selection of the slow relaxation contribution in classical thermal conductors.} Four-level (a) and five-level (b) birth--death conductors at $\beta_{\mathrm c}=\ln4$ and $\beta_{\mathrm h}=\ln2$, with energies, rates and preparations specified in Eqs.~\eqref{eq:hierarchy_models}--\eqref{eq:hierarchy_preparation}. Heat deposited in the cold reservoir is positive. The curves show $\ee^{\lambda_1t}[\Delta\kappa_r(t)-B_r]$ for the indicated cumulant orders, where the reference is stationary initialization under the same generator. The dashed lines mark the amplitudes $A_3$ in (a) and $A_4$ in (b) calculated from the tilted spectral projectors. In each panel the first surviving order approaches its nonzero amplitude and the lower orders approach zero. Energies are in units of the lowest transition energy, cumulants in the corresponding powers of that energy, and time in units of the inverse total downward rate on the lowest transition.}
\end{figure}

Consider birth--death conductors with $N=4$ and $5$ levels, indexed by $i=0,\ldots,N-1$. Each reservoir induces transitions between neighboring levels. The energy vectors $E^{(N)}$ and the downward-rate vectors $d_b^{(N)}$, for $b\in\{\mathrm c,\mathrm h\}$, are
\begin{equation}\label{eq:hierarchy_models}
\begin{aligned}
 E^{(4)}&=(0,1,11/5,18/5),\\
 d_{\mathrm c}^{(4)}&=(3/4,1/2,13/20),\\
 d_{\mathrm h}^{(4)}&=(1/4,1/2,3/10),\\
 E^{(5)}&=(0,1,21/10,17/5,49/10),\\
 d_{\mathrm c}^{(5)}&=(3/4,1/2,13/20,2/5),\\
 d_{\mathrm h}^{(5)}&=(1/4,1/2,3/10,3/5).
\end{aligned}
\end{equation}
As in Sec.~\ref{sec:minimal}, energies are measured in units of the lowest gap and time in units of the inverse total downward rate on that transition. The inverse temperatures in these energy units are $\beta_{\mathrm c}=\ln4$ and $\beta_{\mathrm h}=\ln2$. The component $d_{b,i}^{(N)}$ is the rate for emission into bath $b$ on transition $i\to i-1$; local detailed balance fixes the reverse rate:
\begin{align}\label{eq:hierarchy_rates}
 W^{(b)}_{i\to i-1}&=d_{b,i}^{(N)},\notag\\
 W^{(b)}_{i-1\to i}&=d_{b,i}^{(N)}\ee^{-\beta_b(E_i-E_{i-1})}.
\end{align}
The off-diagonal entries of $L$ are the sums of the two bath rates, and its diagonal entries ensure zero column sums. To count cold heat, the cold-bath gains for the two directions of transition $i\leftrightarrow i-1$ acquire factors $\ee^{s(E_i-E_{i-1})}$ for emission and $\ee^{-s(E_i-E_{i-1})}$ for absorption. The other entries are unchanged. The unequal gaps therefore enter both the thermal excitation rates and the counted heat increments.

The generator of each conductor is reversible with respect to its stationary distribution after summing the two bath contributions to each edge, and has real, distinct eigenvalues. We order the nonstationary decay rates by $\lambda_1<\lambda_2<\cdots<\lambda_{N-1}$. Let $R$ be the matrix of Euclidean-normalized right eigenvectors $r_j$ for $j\ge2$, with columns spanning the faster population modes. Every vector $Y=R\boldsymbol z$ has zero sum and zero slow projection. Evaluate the response row on these columns,
\[
 \boldsymbol f_k=(f_k(r_2),\ldots,f_k(r_{N-1})),
 \qquad f_k(Y)=\boldsymbol f_k\boldsymbol z.
\]
For four levels the faster subspace is two-dimensional. Choose a unit vector $\boldsymbol z$ in $\ker\boldsymbol f_2$ with $\boldsymbol f_3\boldsymbol z\ne0$. For five levels the faster subspace is three-dimensional; choose $\boldsymbol z$ in $\ker\boldsymbol f_2\cap\ker\boldsymbol f_3$ with $\boldsymbol f_4\boldsymbol z\ne0$. For the specified rates, the corresponding constraint matrices have full row rank numerically and both kernels are one-dimensional. The final response is nonzero in each case. We choose the sign of $Y=R\boldsymbol z$ to make the first surviving response positive, and set its physical amplitude by
\begin{equation}\label{eq:hierarchy_preparation}
 \begin{gathered}
 \boldsymbol p_0=\boldsymbol\pi+X,\qquad X=\varepsilon Y,\\
 \varepsilon=\frac12\min_{i:Y_i\ne0}\frac{\pi_i}{|Y_i|}.
 \end{gathered}
\end{equation}
This choice ensures $|X_i|\le\pi_i/2$ and hence $p_{0,i}\ge\pi_i/2>0$ for all $i$. The entries of $X$ sum to zero, so the preparation is normalized; its expansion in faster modes excludes the slow population decay. Scaling the direction to this physical amplitude leaves its homogeneous constraints unchanged. The first surviving coefficients of the physical preparations are $A_3=F_X'''(0)$ for $N=4$ and $A_4=F_X^{(4)}(0)$ for $N=5$.

For the four-level conductor, the slow rate is $\lambda_1\simeq0.555536$ and the third-order amplitude is $A_3\simeq0.0433507$ in cubed energy units. The five-level conductor gives $\lambda_1\simeq0.435059$ and $A_4\simeq0.0454712$ in fourth-power energy units. The smallest populations in the physical preparations are approximately $0.0077083$ and $0.0024649$, respectively. The lower-order slow coefficients vanish to numerical precision in the tilted-projector calculation. To calculate the finite-time cumulants, we propagate the raw-moment equations through fourth order and convert the raw moments to cumulants separately for the prepared and stationary distributions. As an independent check, we differentiate the logarithm of the tilted propagator by numerical contour integration. At eight observation times ($t=0.25,0.6,1,1.5,2.5,4,6,8$), the two calculations of the first four cumulants agree within $5\times10^{-11}$ in the normalized units for both conductors.

Figure~\ref{fig:hierarchy-check} displays the signed rescaled differences $\ee^{\lambda_1t}[\Delta\kappa_r(t)-B_r]$. For the lower cumulants, all remaining exponential rates exceed $\lambda_1$, so the rescaled differences tend to zero. At the first surviving order the contribution is a pure exponential, and the rescaled difference approaches its amplitude. The dashed lines show the spectral values given above, not fits to the time-dependent curves. The early changes of sign arise from contributions at faster rates and do not contradict the cancellation of the slow term. Thus the lower cumulants can still depend on preparation at finite times. Both preparations can also be compared with physical, initially closer states displaced along the slow mode to obtain a Mpemba crossing.

For an $N$-level population model, normalization leaves $N-1$ independent directions. The slow-state condition removes one direction for a simple slow eigenvalue, leaving $N-2$; if the next $r-2$ cancellation conditions are independent on this space, they leave $N-r$ directions. At least one direction with a nonzero $f_r$ response is still required for selection at order $r$. The four- and five-level conductors realize this construction at $r=N-1$. This is a consequence of the independent responses in these models, not a universal upper bound at fixed system size when the constraints are dependent or the dynamical rates can be adjusted.

\section{Exceptional relaxation spectra and state-space restrictions}\label{app:boundaries}

The selection law of Sec.~\ref{sec:selection-law} concerns an isolated, algebraically simple real slow eigenvalue. The variance derivation in Appendix~\ref{app:resolvent} also identifies what happens when several modes share a decay rate or when the generator has a Jordan block. We illustrate these two cases with classical jump processes. In both examples the observable counts selected transitions with unit positive increments, rather than signed reservoir heat. The moment equations remain valid with $M_k=M_1$ for every $k\geq1$, since each counted jump contributes one unit.

\subsection{A degenerate slow eigenspace}

Several independent eigenvectors may share the same slow eigenvalue $-\lambda_1$. If the eigenvalue is semisimple (its algebraic and geometric multiplicities coincide), propagation on its entire eigenspace is proportional to $\ee^{-\lambda_1t}$. The slow term of the resolvent therefore remains a simple pole, with the projector onto the entire eigenspace as its residue. To remove this decay from the state, every component within that eigenspace must vanish. Under the same separation in decay rate from the other nonstationary modes, Eq.~\eqref{eq:A2_thm} applies with $P_1$ replaced by the projector onto the full slow eigenspace. Its derivation does not require this projector to have rank one.

Consider a reversible four-state star, with hub $0$ connected to each of three leaves by a rate $a>0$ in either direction. In the order hub, leaves, its generator and stationary distribution are
\[
 L=a\begin{pmatrix}-3&1&1&1\\1&-1&0&0\\1&0&-1&0\\1&0&0&-1\end{pmatrix},
 \qquad \boldsymbol\pi=\tfrac14(1,1,1,1)^{\mathsf T}.
\]
The displacement $v=(3,-1,-1,-1)^{\mathsf T}$ between the hub and the leaves satisfies $Lv=-4av$. A displacement with zero hub component and leaf components summing to zero instead satisfies $Lw=-aw$. These latter displacements form the two-dimensional slow eigenspace. Since $L$ is symmetric, the stationary and fast projectors are orthogonal, and the slow projector is their complement:
\begin{equation}
 \begin{aligned}
 P_{\mathrm s}&=I-P_0-P_{\mathrm f},\\
 P_0&=\boldsymbol\pi\boldsymbol1^{\mathsf T},\qquad
 P_{\mathrm f}=\frac{vv^{\mathsf T}}{v^{\mathsf T}v}.
 \end{aligned}
\end{equation}
The preparation $\boldsymbol p_0=\boldsymbol\pi+X$, with $X=\varepsilon v$ and $0<\varepsilon<1/4$, has strictly positive populations and evolves with the fast exponential alone.

Count both directions of the edge joining the hub and leaf $1$, so that the counting derivative $M_{\leftrightarrow}$ has only two nonzero entries, $(M_{\leftrightarrow})_{01}=(M_{\leftrightarrow})_{10}=a$. Acting on the fast direction gives $M_{\leftrightarrow}v=a(-1,3,0,0)^{\mathsf T}$. Its slow projection is $a(0,2,-1,-1)^{\mathsf T}$: counting has produced a difference between leaf populations even though none was present in the unconditioned deviation. The second counting operation yields $\boldsymbol1^{\mathsf T}M_{\leftrightarrow}P_{\mathrm s}M_{\leftrightarrow}v=2a^2$. Since $G_{\rm reg}(-a)X=X/(4a-a)$, the variance coefficient at rate $a$ follows from Eq.~\eqref{eq:A2_thm}:
\begin{equation}\label{eq:star_selection}
 \begin{aligned}
 A_2&=-\frac{2\varepsilon}{a(4a-a)}
 \boldsymbol1^{\mathsf T}M_{\leftrightarrow}P_{\mathrm s}M_{\leftrightarrow}v\\
 &=-\frac{4\varepsilon}{3}\ne0.
 \end{aligned}
\end{equation}
If only the outward jump $0\to1$ is counted, its matrix $M_{\rightarrow}$ instead reads the hub component of a population vector. Every slow displacement has zero hub component, so $M_{\rightarrow}P_{\mathrm s}=0$. The coefficient of $\ee^{-at}$ in the variance difference then vanishes. The two counting observables thus give different slow contributions without altering the state trajectory. The result concerns the variance; it does not establish a general higher-order selection law for degenerate eigenvalues.

\subsection{A defective slow eigenvalue}

For a defective eigenvalue there are fewer independent eigenvectors than its algebraic multiplicity. On the corresponding generalized eigenspace, the generator contains a nilpotent part in addition to the eigenvalue, and propagation can contain powers of time multiplying an exponential. Removing the whole contribution from the state requires a vanishing projection onto the generalized eigenspace, not just onto the ordinary eigenvectors~\cite{Chatterjee2024}.

Consider a directed three-state cycle with rates $0\to1$ and $1\to2$ equal to $a$, and $2\to0$ equal to $4a$. Independently, a two-state switch takes values $\mathrm A,\mathrm B$ and changes state at rate $\sigma>3a/2$ in either direction. The column generators of the cycle and switch are
\[
 C=a\begin{pmatrix}-1&0&4\\1&-1&0\\0&1&-4\end{pmatrix},\qquad
 S=\sigma\begin{pmatrix}-1&1\\1&-1\end{pmatrix}.
\]
The combined six-state generator is
\begin{equation}\label{eq:jordan_product}
 L=C\otimes I_2+I_3\otimes S.
\end{equation}
The characteristic polynomial of $C$ is $z(z+3a)^2$, and the eigenspace at $-3a$ is one-dimensional. Thus $-3a$ has a Jordan block of size two. The switch has eigenvalues $0$ and $-2\sigma$, so the combined spectrum has the isolated defective slow eigenvalue $-3a$; all other nonstationary eigenvalues have faster decay rates. The stationary distributions of the factors are $\boldsymbol\pi_C=(4,4,1)^{\mathsf T}/9$ and $\boldsymbol\pi_S=(1,1)^{\mathsf T}/2$.

Prepare the cycle in its stationary distribution and displace only the switch:
\begin{equation}
 \begin{aligned}
 \boldsymbol p_0&=\boldsymbol\pi_C\otimes
 [\boldsymbol\pi_S+\varepsilon(1,-1)^{\mathsf T}],\\
 &\hspace{2em}0<\varepsilon<\tfrac12.
 \end{aligned}
\end{equation}
The stationary distribution of the product is $\boldsymbol\pi=\boldsymbol\pi_C\otimes\boldsymbol\pi_S$. The deviation $X=\boldsymbol p_0-\boldsymbol\pi=\varepsilon\boldsymbol\pi_C\otimes(1,-1)^{\mathsf T}$ satisfies $LX=-2\sigma X$. Its entire evolution is $\ee^{-2\sigma t}X$, so it contains neither the exponential at $3a$ nor its polynomial time factor.

We count the transition $(0,\mathrm A)\to(1,\mathrm A)$, with counting matrix $M$ whose only nonzero entry is $M_{(1,\mathrm A),(0,\mathrm A)}=a$. Although the cycle and switch evolve independently, this count is conditioned on both coordinates. Let $P_J$ project onto the generalized slow eigenspace and let $N=(L+3aI_6)P_J$. Explicitly,
\[
 P_J=(I_3-\boldsymbol\pi_C\boldsymbol1_3^{\mathsf T})
 \otimes(\boldsymbol\pi_S\boldsymbol1_2^{\mathsf T}),
\]
where $\boldsymbol1_n$ is the $n$-component vector of ones. We have $P_JX=0$, $N^2=0$ and $N\ne0$. Propagation on this subspace is $\ee^{Lt}P_J=\ee^{-3at}(P_J+tN)$. Equivalently, the resolvent near $z=-3a$ is
\begin{equation}\label{eq:jordan_resolvent}
 G(z)=\frac{P_J}{z+3a}+\frac{N}{(z+3a)^2}
 +\text{regular terms}.
\end{equation}
In Eq.~\eqref{eq:laplace_mom}, the rightmost resolvent gives $G(z)X=X/(z+2\sigma)$, which is regular at the slow pole. The intervening resolvent, however, can propagate the nilpotent component accessed by the first counted jump. The double-pole coefficient in the second raw-moment difference is the value of $2\boldsymbol1^{\mathsf T}MNM X/[z(z+2\sigma)]$ at $z=-3a$. Since $(z+3a)^{-2}$ is the Laplace transform of $t\ee^{-3at}$, this coefficient multiplies that time dependence. Direct substitution of the matrices gives $\boldsymbol1^{\mathsf T}MNM X=-8\varepsilon a^3/27$, and hence
\begin{equation}\label{eq:jordan_slow_coefficient}
 \begin{aligned}
 C_J&=-\frac{2\boldsymbol1^{\mathsf T}MNM X}{3a(2\sigma-3a)}\\
 &=\frac{16\varepsilon a^2}{81(2\sigma-3a)}>0.
 \end{aligned}
\end{equation}
The first-moment difference contains only a constant and decay at $2\sigma$. The conversion to the variance in Eq.~\eqref{eq:vardiff} therefore leaves the double-pole contribution intact. In particular, the variance difference contains $C_Jt\ee^{-3at}$, in addition to a possible pure exponential at $3a$, its offset and faster terms. Here the polynomial time dependence is a property of the unconditioned generator; it is distinct from the counting-field derivatives of tilted eigenvalues that generate the polynomial factors in Eq.~\eqref{eq:S23} even for diagonalizable generators.

\subsection{Stationary and preparation-space restrictions}

The comparison with stationary initialization presupposes a common stationary limit. If a finite classical generator has several stationary distributions, the conserved weights of its closed communicating classes determine that limit. Preparations with different weights can have different long-time populations and heat statistics. Matching these weights is necessary for isolating differences in relaxation towards the same stationary distribution. Even with matched weights, one must examine the asymptotic growth of the cumulants separately; the unique-stationary-state argument of Sec.~\ref{sec:selection-law} does not automatically extend to this case.

An irreducible classical two-state process illustrates a different restriction: there is only one independent direction away from stationarity. Let $u,d>0$ be the upward and downward rates, respectively. The generator and stationary distribution are
\begin{equation}
 L^{(2)}=\begin{pmatrix}-u&d\\u&-d\end{pmatrix},\qquad
 \boldsymbol\pi^{(2)}=\frac{1}{u+d}\begin{pmatrix}d\\u\end{pmatrix}.
\end{equation}
Normalization implies $\boldsymbol p(0)=\boldsymbol\pi^{(2)}+c(1,-1)^{\mathsf T}$, where $c$ is restricted by positivity. The vector $(1,-1)^{\mathsf T}$ is an eigenvector with eigenvalue $-(u+d)$, giving
\begin{equation}\label{eq:two_state_boundary}
 \boldsymbol p(t)-\boldsymbol\pi^{(2)}
 =c\,\ee^{-(u+d)t}\begin{pmatrix}1\\-1\end{pmatrix}.
\end{equation}
The slow contribution can vanish only at $c=0$, which is stationary initialization. Moreover, the distance $D_{\mathrm{TV}}(\boldsymbol p(t),\boldsymbol\pi^{(2)})=|c|\ee^{-(u+d)t}$ has the same time dependence for every preparation. The ordering of two initial distances is therefore preserved. Three states are the minimum for a nonstationary classical population preparation that removes the slow contribution while retaining a faster one. This does not rule out anomalous relaxation in a two-level quantum system, where coherences supply additional directions. The separate restriction imposed by fully secular heat counting in a nondegenerate thermal qubit is explained in Appendix~\ref{app:davies}.

Finally, for the spectrally separated slow rate considered in Sec.~\ref{sec:selection-law}, removing its projection from the initial deviation also removes that decay from every expectation value of a fixed system observable. The variance of a fixed observable has the form $\tr(O^2\rho(t))-[\tr(O\rho(t))]^2$; the square introduces products of faster exponentials but cannot reproduce the missing slow rate. This restriction concerns instantaneous system observables. Accumulated counts instead involve propagation between distinct exchanges, and this propagation can contain the slow mode even when the unconditioned state trajectory does not.

\section{Harmonic benchmark and convergence of the Kerr model}\label{app:kerr}

\subsection{Harmonic oscillator: exact variance difference}

The number-state energies of the oscillator and the emission rates for a resolved transition are, in units with $\hbar=1$,
\begin{subequations}
\begin{align}
 H_K&=\omega a^\dagger a+\frac K2a^{\dagger2}a^2,
 \quad E_n=\omega n+\frac K2n(n-1),\label{eq:kerrH}\\
 W_{n-1\leftarrow n}^{(b)}&=n\,g_b(\Omega_n)
 [1+n_B(\beta_b\Omega_n)],\label{eq:kerrrates}
\end{align}
\end{subequations}
where $\Omega_n=E_n-E_{n-1}$, $g_b$ is the bath spectral factor, and $n_B(x)=(\ee^x-1)^{-1}$. The absorption rate is $W_{n\leftarrow n-1}^{(b)}=W_{n-1\leftarrow n}^{(b)}\ee^{-\beta_b\Omega_n}$. The counted cold-bath increments are $+\Omega_n$ for emission and $-\Omega_n$ for absorption.

At $K=0$ all adjacent transitions have the same energy $\omega$. They must therefore be grouped into the oscillator jump operators $a$ and $a^\dagger$, rather than treated as separate frequency-resolved jumps. Define the per-quantum coefficients
\[
 d_b=g_b(\omega)[1+n_B(\beta_b\omega)],
 \qquad u_b=g_b(\omega)n_B(\beta_b\omega),
\]
so that the population rates out of level $n$ are $nd_b$ for emission and $(n+1)u_b$ for absorption. Write $d=\sum_b d_b$, $u=\sum_b u_b$, and $\gamma=d-u>0$. On the infinite harmonic ladder the stationary distribution is geometric,
\[
 \pi_n=\frac{1}{1+\bar n}\left(\frac{\bar n}{1+\bar n}\right)^n,
 \qquad \bar n=\frac{u}{\gamma}.
\]
The population gap is $\gamma$ (distinct from the global quantum decay rate discussed below). The first occupation moment and the second factorial moment $F_2=\langle n(n-1)\rangle$ obey
\begin{align*}
 \frac{d}{dt}\langle n\rangle&=-\gamma\langle n\rangle+u,\\
 \dot F_2&=-2\gamma F_2+4u\langle n\rangle.
\end{align*}
These equations follow by weighting each birth or death rate by the change in the corresponding occupation moment. For instance, $n(n-1)$ changes by $-2(n-1)$ under emission and by $2n$ under absorption. We consider number-diagonal preparations with finite second occupation moment and $\langle n\rangle_0=\bar n$. Their mean occupation agrees with that for stationary initialization at all times, while
\[
 \Delta F_2(t)=\Delta F_2(0)\ee^{-2\gamma t}.
\]
The instantaneous mean cold current is $\omega[(d_{\mathrm c}-u_{\mathrm c})\langle n\rangle-u_{\mathrm c}]$. Hence $\Delta m_1(t)=0$ for these preparations, and $\Delta\kappa_2(t)=\Delta m_2(t)$.

To calculate the second heat moment, use the moment vectors of Appendix~\ref{app:resolvent}. Let $T_1(t)=\sum_n n\,\Delta q_{1,n}(t)$, where $\Delta q_{1,n}$ is the difference of the first raw heat moments weighted by the probability of ending in level $n$. From Eq.~\eqref{eq:moment_ode}, its evolution contains the ordinary occupation drift and the heat-weighted changes due to cold jumps. Specifically, the first counting matrix has the column sum weighted by the \emph{final} occupation,
\[
 \sum_i i(M_1)_{in}
 =\omega[d_{\mathrm c}n(n-1)-u_{\mathrm c}(n+1)^2].
\]
When summed against the population deviation, the constant and linear terms vanish because both preparations have the same normalization and mean occupation. Using $(n+1)^2=n(n-1)+3n+1$, we obtain
\begin{align*}
 \dot T_1&=-\gamma T_1+
 \omega(d_{\mathrm c}-u_{\mathrm c})\Delta F_2(t),\\
 T_1(t)&=\frac{\omega(d_{\mathrm c}-u_{\mathrm c})}{\gamma}
 \Delta F_2(0)\big[\ee^{-\gamma t}-\ee^{-2\gamma t}\big],
\end{align*}
with $T_1(0)=0$. In the second raw heat moment equation, the contribution from $M_2$ depends only on normalization and mean occupation, so its difference vanishes. The remaining term is
\[
 \frac{d}{dt}\Delta m_2(t)=2\omega(d_{\mathrm c}-u_{\mathrm c})T_1(t).
\]
Integrating from zero heat at $t=0$ yields the exact infinite-ladder population-sector identity
\begin{equation}\label{eq:harmonic_exact}
 \Delta\kappa_2(t)=
 \frac{\omega^2(d_{\mathrm c}-u_{\mathrm c})^2}{\gamma^2}
 \Delta F_2(0)[1-\ee^{-\gamma t}]^2.
\end{equation}
The prefactor is the long-time offset $B_2$, and the coefficient of the exponential at the population gap is $A_2=-2B_2$. Thus a difference in the initial occupation fluctuations, which decays at $2\gamma$, generates a heat-variance contribution at $\gamma$.

For the mixture in Eq.~\eqref{eq:kerrprep} at $K=0$, $q=\bar n/2$ removes the slow population component, provided $q\in[0,1]$. The initial factorial moment is $2q=\bar n$, whereas the geometric stationary distribution has $F_2^{\rm ss}=2\bar n^2$. For the bath parameters of Fig.~\ref{fig:kerr}, $\gamma=1.15$ in the rate units of that figure, $\bar n\simeq0.565217$, and $q\simeq0.282609$. Equation~\eqref{eq:harmonic_exact} gives $A_2/\omega^2\simeq0.0627142$. Direct propagation with 36 Fock levels at $t=0.5,1,2,4$ in the same rate-normalized units agrees with the infinite-ladder variance difference to within $10^{-12}\omega^2$ at those times. The exact identity itself is not a finite-cutoff formula.

The rate $\gamma$ here characterizes population relaxation. In the grouped harmonic quantum dissipator, the field expectation obeys $d\langle a\rangle/dt=-(\gamma/2+i\omega)\langle a\rangle$. Coherences can therefore decay more slowly than populations. The harmonic result illustrates the recovery of the slow population decay, rather than selection of the global quantum gap in the resolved anharmonic model.

\subsection{Resolved Kerr transitions and convergence}

For positive $K$, the adjacent frequencies are distinct. The stationary populations $\boldsymbol\pi(K)$ and the left slow population eigenvector $\ell_1(K)$ change with $K$. In the population representation of the physical deviation $X(K)=\rho_0(K)-\rho_{\rm ss}(K)$, the condition $\ell_1^{\mathsf T}[(1-q)e_0+qe_2-\boldsymbol\pi]=0$ gives the preparation weight used in Sec.~\ref{sec:kerr},
\begin{equation}\label{eq:kerr_q_rule}
 q(K)=\frac{\ell_1(K)^{\mathsf T}[\boldsymbol\pi(K)-e_0]}
 {\ell_1(K)^{\mathsf T}(e_2-e_0)},
\end{equation}
where $e_n$ denotes the unit population vector for number state $n$. The denominator is nonzero and the weight is between zero and one throughout the interval considered in Fig.~\ref{fig:kerr}(a). With the population constraint satisfied, the variance cancellation is found by solving $A_2(K)=0$.

For the flat spectra and temperatures in Fig.~\ref{fig:kerr}, retaining 12, 18, and 24 Fock levels gives $K_\star/\omega\simeq0.04295975$, $0.04309792$, and $0.04309795$, respectively. The 30- and 36-level results agree with the 24-level value to the displayed precision. At 30 levels, $q(K_\star)\simeq0.264441$ and the stationary population of the highest retained level is about $3.9\times10^{-21}$. The convergence of the root is numerical evidence for this realization, not an infinite-dimensional proof.

The global slow rate must also be checked against the off-diagonal sectors of the resolved quantum generator. With individual number-state transition jumps and no additional dephasing, the gain terms vanish on $|n\rangle\langle m|$ for $n\ne m$. If $\Gamma_n$ is the total rate of transitions out of level $n$, the decay rate of that coherence is $(\Gamma_n+\Gamma_m)/2$. At the 30-level root, the population gap is $1.224278$, whereas the minimum of these coherence decay rates is $1.833162$ (for $n,m=0,1$), in the rate units of Fig.~\ref{fig:kerr}. The selected population rate is therefore the global gap of this truncated, frequency-resolved generator.

The offsets $B_r$ used in Fig.~\ref{fig:kerr}(b) follow from Eq.~\eqref{eq:general-boundary-offset}, while the finite-time cumulants follow from the moment equations of Appendix~\ref{app:resolvent} extended through third order. At the variance zero, $A_3=F_{X(K_\star)}^{(3)}(0)$, with $A_3/\omega^3\simeq0.72460$. Away from the root, the third-order contribution $S_3(t)$ generally also contains the polynomial time factor in Eq.~\eqref{eq:S23}.

The stationary cold-heat current and variance growth rate at the 30-level root are $0.172633$ and $0.570165$, respectively, in units of $\omega$ and $\omega^2$ times the common rate unit, before weak-coupling rescaling. Thus neither the mean stationary heat transport nor the stationary variance growth vanishes at the transient cancellation.

\subsection{Frequency resolution and preparation dependence}

The separation of adjacent Kerr transition frequencies is $K$ in units with $\hbar=1$. Frequency-resolved Davies dynamics requires the relevant dissipative linewidths to be small compared with that separation. Multiplying every bath rate by the same positive factor $\xi$ multiplies the generator and its counting derivatives by $\xi$ and rescales every decay rate by $\xi$. The stationary populations and eigenvectors are unchanged. In the variance coefficient of Eq.~\eqref{eq:A2_modes}, the rate factors from the two counting matrices cancel those in the denominator. Consequently, $A_2(K)$, the preparation weight and $K_\star$ are invariant, whereas the physical relaxation times increase by $1/\xi$ and stationary current and variance growth rates decrease by $\xi$. This allows the positive-$K$ frequency resolution to be improved without changing the cancellation condition. The grouped harmonic dissipator remains a separate limit.

Changing the shapes of the bath spectral factors, rather than applying a common rate rescaling, changes the relative transition rates and can shift $K_\star$. The preparation family matters as well: even when their slow population projection is removed, Gibbs and Poisson occupations need not have the same variance response as the retuned number-state mixture. At the flat-spectrum 30-level root, the slow-projection-free Gibbs preparation with $\beta\omega\simeq1.01770$ and the truncated Poisson preparation with parameter $0.529853$ give $A_2/\omega^2\simeq9.32\times10^{-4}$ and $0.22138$, respectively, instead of the zero for the number-state mixture. For a non-Gibbsian stationary distribution $\boldsymbol\pi$, choosing an initial Gibbs distribution $\boldsymbol p_\beta$ by solving $\ell_1^{\mathsf T}(\boldsymbol p_\beta-\boldsymbol\pi)=0$, when a solution exists, imposes the state constraint but not the independent variance constraint.

\section{Coherence-sensitive Davies counting and the qubit boundary}\label{app:davies}

\subsection{Generator and relaxation spectrum}

We use the qutrit and reservoir lowering operators of Sec.~\ref{sec:coh-qutrit}. Energies and counted heat are measured in units of the excitation gap $\Delta E$, and time in units of the inverse common downward rate $\gamma_0$. Writing $H=\operatorname{diag}(0,1,1)$ for the dimensionless Hamiltonian, the full generator in these units is
\begin{equation}\label{eq:qutritLi}
\begin{aligned}
 \Li\rho&=-i\nu[H,\rho]\\
 &\quad+\sum_{b=\mathrm c,\mathrm h}
 \bigl(\Diss[A_b]\rho+r\Diss[A_b^\dagger]\rho\bigr)\\
 &\quad+\Diss[|0\rangle\langle0|]\rho,\\
 \nu&=\frac{\Delta E}{\hbar\gamma_0}.
\end{aligned}
\end{equation}
The Hamiltonian term vanishes on the zero-frequency sector containing populations and coherences within the excited doublet. For cold-heat counting, the gain terms $A_{\mathrm c}\rho A_{\mathrm c}^\dagger$ and $rA_{\mathrm c}^\dagger\rho A_{\mathrm c}$ are multiplied by $\ee^s$ and $\ee^{-s}$, respectively; the loss terms and the hot-bath dissipator are unchanged. Each bath leaves $\rho_\beta$ in Eq.~\eqref{eq:qutritGibbs} stationary.

To see why the unconditioned coherence and populations decouple, let $|b_b\rangle=A_b^\dagger|0\rangle$ be the excited-state superposition coupled to bath $b$. With $c=\cos\vartheta$ and $d=\sin\vartheta$, the sum of the two projectors is
\[
 \sum_b |b_b\rangle\langle b_b|=2c^2|1\rangle\langle1|+2d^2|2\rangle\langle2|.
\]
The terms proportional to $|1\rangle\langle2|$ and its adjoint cancel in the unconditioned generator. This cancellation does not hold in the individual bath contributions. In particular, the two projectors do not commute for the parameters of Fig.~\ref{fig:davies}, so the two reservoir couplings cannot both be reduced to transitions between populations in one fixed basis.

For $c=3/5$, $d=4/5$ and $r=2/5$, the real zero-frequency sector can be represented by the column $\boldsymbol x=(\rho_{00},\rho_{11},\rho_{22},\operatorname{Re}\rho_{12})^{\mathsf T}$, on which the unconditioned generator acts as
\[
 L_{\rm R}=\begin{pmatrix}
 -4/5&18/25&32/25&0\\
 36/125&-18/25&0&0\\
 64/125&0&-32/25&0\\
 0&0&0&-1
 \end{pmatrix}.
\]
The first three rows give the population dynamics. The characteristic polynomial of the population block is $z(z^2+14z/5+5184/3125)$. Its nonzero eigenvalues are $-\lambda_1$ and $-\lambda_2$, with
\[
 \lambda_1=\frac75-\frac{\sqrt{4705}}{125},\qquad
 \lambda_2=\frac75+\frac{\sqrt{4705}}{125}.
\]
Both coherence directions $Y_x=|1\rangle\langle2|+|2\rangle\langle1|$ and $Y_y=i(|1\rangle\langle2|-|2\rangle\langle1|)$ decay at rate $1$. The remaining eigenoperators connect the ground state to the doublet and have decay rates $r+c^2+1/2=1.26$ and $r+d^2+1/2=1.54$, with imaginary parts of the eigenvalues $\pm\nu$. Thus $\lambda_1\simeq0.851256$ is the global gap, independent of $\nu$. The initial deviation $X=\varepsilon(\cos\phi\,Y_x+\sin\phi\,Y_y)$ has no projection onto this mode. For $\varepsilon=1/40$, its minimum prepared-state eigenvalue is $2/9-1/40=71/360>0$.

For the real coherence preparation, $D(\rho_0,\rho_\beta)=1/40$. An initially closer population preparation is obtained by adding $0.019$ times the slow population eigenvector, normalized to unit total-variation distance and with positive ground-state component, to the Gibbs populations. Its initial populations are approximately $(0.564215,0.203222,0.232563)$. The two distances decay as $(1/40)\ee^{-t}$ and $0.019\ee^{-\lambda_1t}$, respectively. Their crossing occurs at $t=\ln[(1/40)/0.019]/(1-\lambda_1)\simeq1.84503$. This establishes a strong Mpemba crossing in the complete qutrit state.

\subsection{Exact heat moments and phase dependence}

The real zero-frequency sector remains invariant for cold-heat counting. In the representation of $L_{\rm R}$, the first counting derivative $M_1$ is
\[
 M_1=\begin{pmatrix}
 0&9/25&16/25&24/25\\
 -18/125&0&0&0\\
 -32/125&0&0&0\\
 -24/125&0&0&0
 \end{pmatrix}.
\]
The trace row is $T=(1,1,1,0)$. The second derivative $M_2$ has the same entries except that its three negative absorption entries are positive. In contrast to $L_{\rm R}$, the counting matrices mix populations and real coherence. For $\phi=0$, the column representing the physical deviation $X=Y_x/40$ is $\boldsymbol x_X=(0,0,0,1/40)^{\mathsf T}$. In particular, $M_1\boldsymbol x_X=(3/125,0,0,0)^{\mathsf T}$. The initial coherence therefore contributes to the ground-state component of the first heat-moment vector, which subsequently evolves under the population generator.

Writing $G_{\rm R}(z)=(zI_4-L_{\rm R})^{-1}$, the moment equations of Appendix~\ref{app:resolvent} give
\begin{align*}
 \widehat{\Delta m}_1(z)&=\frac1z T M_1G_{\rm R}(z)\boldsymbol x_X
 =\frac{3}{125z(z+1)},\\
 \widehat{\Delta m}_2(z)&=\frac1z T\bigl[M_2G_{\rm R}(z)\\
 &\quad+2M_1G_{\rm R}(z)M_1G_{\rm R}(z)\bigr]\boldsymbol x_X\\
 &=\frac{3(25z+18)(25z+32)}{25z(z+1)\,[3125z^2+8750z+5184]}.
\end{align*}
Resolving the simple poles at $0,-1,-\lambda_1,-\lambda_2$ and inverting the Laplace transforms yields
\begin{subequations}\label{eq:qutr_moments}
\begin{align}
 \Delta m_1(0,t)&=\frac{3}{125}(1-\ee^{-t}),\\
 \Delta m_2(0,t)&=\frac1{75}(1-\ee^{-t})\notag\\
 &\quad+A_2(0,0)(\ee^{-\lambda_1t}-\ee^{-\lambda_2t}),
\end{align}
\end{subequations}
where the first argument of $\Delta m_j$ denotes the preparation phase, and
\[
 A_2(0,0)=\frac{2\sqrt{4705}}{14115}\simeq9.719164\times10^{-3}.
\]
At equal bath temperatures the mean heat for Gibbs initialization is zero. Consequently, the squared-mean subtraction contains only a constant and the coherence decays at $1$ and $2$. It cannot modify the residue at $-\lambda_1$, which is therefore the slow variance coefficient.

The imaginary coherence direction gives no jump gain for either reservoir, because the bath coupling vectors are real. The remaining terms of the generator leave $Y_y$ invariant up to the decay factor, so $\mathcal L_{s_{\rm c},s_{\rm h}}Y_y=-Y_y$ for arbitrary independent counting fields. Its trace is zero. The generating-function response to this direction vanishes even for a record divided into successive intervals, since each tilted propagator maps $Y_y$ to a scalar multiple of itself. For general phase the physical deviation is a sum of real and imaginary components, and linearity of the raw moments gives
\begin{equation}
 \Delta m_j(\phi,t)=\cos\phi\,\Delta m_j(0,t).
\end{equation}
The exact variance difference thus reads
\begin{align}
 \Delta\kappa_2(\phi,t)={}&\cos\phi\,\Delta m_2(0,t)\notag\\
 &-\cos^2\phi\,[\Delta m_1(0,t)]^2.
\end{align}
This derives the phase response in Eq.~\eqref{eq:A2phi} and the complete curves in Fig.~\ref{fig:davies}(b). Their long-time offsets are $B_2(\phi)=\cos\phi/75-(3\cos\phi/125)^2$. Reversing the real coherence reverses the slow coefficient, but the squared-mean term has the same sign for both preparations.

\subsection{Reservoir symmetry, dephasing and the qubit restriction}

\begin{figure}[!t]
 \centering\includegraphics[width=0.98\columnwidth]{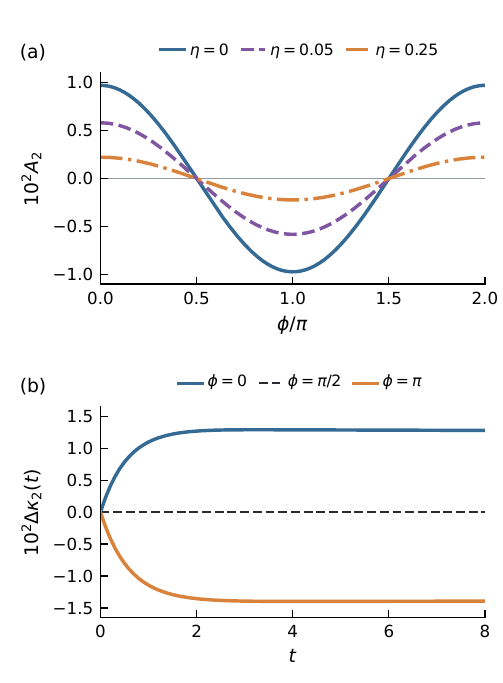}
 \caption{\label{fig:davies}\textbf{Coherence phase and dephasing control the cold-heat response.} The equal-temperature qutrit has $H=\operatorname{diag}(0,1,1)$, cold and hot coupling vectors $(3/5,\pm4/5)$, excitation-to-emission ratio $r=2/5$, and $\varepsilon=1/40$ in Eq.~\eqref{eq:rhophi}. The excitation gap sets the heat unit and the common downward coefficient $\gamma_0$ sets the rate unit. (a) Slow variance coefficient $A_2(\phi,\eta)$ for additional doublet dephasing strengths $\eta=0,0.05,0.25$ [Eq.~\eqref{eq:eta}]. (b) Complete signed variance difference $\Delta\kappa_2(\phi,t)=\kappa_2^{(\rho_\phi)}(t)-\kappa_2^{(\rho_\beta)}(t)$ at $\eta=0$. All three preparations have identical initial energy probabilities and trace-distance decay $D(\rho_\phi(t),\rho_\beta)=\varepsilon\ee^{-t}$. At $\phi=\pi/2$ the entire accumulated cold-heat distribution equals that for Gibbs initialization. Both vertical axes show squared-gap units multiplied by $10^2$.}
\end{figure}

For the real coherence, counting darkness of the total heat follows instead from bath-exchange symmetry. Let $\mathcal U(\rho)=U\rho U^\dagger$, with $U=\operatorname{diag}(1,1,-1)$. The unitary interchanges the two bath operators and changes the sign of $Y_x$. Therefore
\[
 \mathcal U\mathcal L_{s_{\rm c},s_{\rm h}}\mathcal U^{-1}
 =\mathcal L_{s_{\rm h},s_{\rm c}}.
\]
For $X=\varepsilon Y_x$, trace invariance gives $Z_X(s_{\rm c},s_{\rm h},t)=-Z_X(s_{\rm h},s_{\rm c},t)$, with $Z_X$ as defined in Sec.~\ref{sec:coh-qutrit}. The response vanishes at equal fields, corresponding to the sum of the two heats, but not in general when either bath is counted separately. In particular, Eq.~\eqref{eq:qutr_moments} gives opposite transient means for the two baths. This differs from the imaginary coherence, whose response vanishes even with separately resolved bath counts.

Adding $\eta\Diss[|1\rangle\langle1|-|2\rangle\langle2|]$ leaves the population block unchanged and changes the doublet coherence rate to $1+2\eta$. The counting derivatives are unchanged because this term carries no heat. For $\eta\ge0$ the slow population eigenvalue remains the global gap: the ground-doublet coherence rates also increase (by $\eta/2$). On the real coherence deviation, the regular resolvent appearing in Appendix~\ref{app:resolvent} therefore acts as
\[
 \mathcal G_{\rm reg}(-\lambda_1)Y_x
 =\frac{Y_x}{1+2\eta-\lambda_1}.
\]
The slow projector and counting operations in the variance residue are independent of $\eta$. Together with the phase dependence, this gives precisely Eq.~\eqref{eq:eta}. The imaginary coherence remains traceless under all tilted propagators, now decaying at $1+2\eta$. At $\phi=0$, the values of $A_2(0,\eta)$ for $\eta=0,0.05,0.25$ are approximately $0.00971916$, $0.00581187$, and $0.00222841$, in squared-gap units. Evaluating the spectral residue in the real invariant block of the full generator reproduces this expression; for the 241 phases in Fig.~\ref{fig:davies}(a) the absolute discrepancy is below $3\times10^{-17}$. For the three phases in panel (b), full moment propagation agrees with the exact variance expression to within $5\times10^{-16}$ over 241 times from $0$ to $12$ in the chosen units.

For a nondegenerate thermal qubit under fully secular dynamics, the situation is different. Emission and absorption jump gains annihilate energy off-diagonal operators, while the Hamiltonian and loss terms preserve their span. Tilting the jump gains does not change this property. Consequently $\tr[\ee^{\Ls t}X]=0$ for every purely off-diagonal initial deviation $X$, even when such a deviation has nontrivial state relaxation. The restriction concerns heat counting, not strong Mpemba relaxation of the qubit state \cite{CaldasPires2026Davies,ZhanEtAl2026Accepted}. Within the degenerate qutrit doublet, a change of basis may transform coherence into population differences, but it also transforms the reservoir coupling vectors. The phase response in Fig.~\ref{fig:davies} is thus a property of the preparation relative to the fixed physical couplings.

\section{Dressed quantum Rabi parity as a counting control}\label{app:qrm}

The Kerr example in Sec.~\ref{sec:kerr} changes the energy spectrum to control the slow contribution to heat fluctuations. Here we keep the Hamiltonian fixed and use its parity symmetry to vary the relative strengths of the reservoir-induced transitions. The quantum Rabi Hamiltonian is
\[
 H=\omega a^\dagger a+\frac{\omega_q}{2}\sigma_z
 +g(a+a^\dagger)\sigma_x,
\]
where $\omega$ and $\omega_q$ are the oscillator and qubit frequencies, $g$ is their coupling, and $\hbar=1$. It commutes with $\Pi=(-1)^{a^\dagger a}\sigma_z$. The dressed energy eigenstates $|E_i\rangle$ can therefore be chosen to satisfy $\Pi|E_i\rangle=\wp_i|E_i\rangle$, with $\wp_i=\pm1$.

\subsection{Parity-dependent reservoir transitions}

The cold reservoir couples through $S_{\mathrm c}=a+a^\dagger$ and the hot reservoir through
\[
 S_{\mathrm h}(\theta)=\cos\theta\,\sigma_x+\sin\theta\,\sigma_z.
\]
Conjugation by parity changes the signs of $S_{\mathrm c}$ and $\sigma_x$ but leaves $\sigma_z$ invariant. For an operator $O$ with $\Pi O\Pi=\chi_O O$, where $\chi_O=\pm1$, its matrix element satisfies
\[
 \langle E_i|O|E_j\rangle
 =\chi_O \wp_i\wp_j\langle E_i|O|E_j\rangle.
\]
A nonzero matrix element thus requires $\wp_i\wp_j=\chi_O$. The cold reservoir connects opposite-parity states only, while the squared hot-reservoir matrix element for a transition is
\[
\begin{aligned}
 &|\langle E_i|S_{\mathrm h}(\theta)|E_j\rangle|^2\\
 &\quad=\begin{cases}
 \cos^2\theta\,|\langle E_i|\sigma_x|E_j\rangle|^2,
     &\wp_i\wp_j=-1,\\
 \sin^2\theta\,|\langle E_i|\sigma_z|E_j\rangle|^2,
     &\wp_i\wp_j=+1.
 \end{cases}
\end{aligned}
\]
Rotating the hot-reservoir coupling redistributes transition strengths between the two parity classes. The two terms in $S_{\mathrm h}$ do not interfere in a resolved transition between parity eigenstates.

Let $\Omega_{ji}=E_j-E_i>0$ denote the energy of an emission from dressed level $j$ to level $i$. For the Ohmic spectral factor $\zeta j_b\Omega_{ji}$, the fully secular emission rate is
\begin{equation}
\begin{aligned}
 W_{i\leftarrow j}^{(b)}={}&\zeta j_b\Omega_{ji}
 |\langle E_i|S_b|E_j\rangle|^2\\
 &\times[1+n_B(\beta_b\Omega_{ji})],
\end{aligned}
\end{equation}
where $j_b$ is the spectral prefactor, $\zeta$ is a common weak-coupling scale and $n_B(x)=(\ee^x-1)^{-1}$. The reverse rate is $W_{j\leftarrow i}^{(b)}=\ee^{-\beta_b\Omega_{ji}}W_{i\leftarrow j}^{(b)}$. As in Appendix~\ref{app:kerr}, the off-diagonal entries of the population generator $L$ are sums of these rates over the two reservoirs; its diagonal entries are minus the total outgoing rates. We count heat into the cold reservoir, with increments $+\Omega_{ji}$ for emission and $-\Omega_{ji}$ for absorption. The first counting matrix $M_1$ has entries $\Omega_{ji}W_{i\leftarrow j}^{(\mathrm c)}$ and $-\Omega_{ji}W_{j\leftarrow i}^{(\mathrm c)}$ for these two transitions, respectively, and zero diagonal. Changing $\theta$ changes $L$ but not the cold transition operators or their energy increments.

\subsection{Preparation and selection of the slow contribution}

We set $\omega_q/\omega=4/5$, $g/\omega=1/10$, $\beta_{\mathrm c}\omega=\ln4$, $\beta_{\mathrm h}\omega=\ln2$, $j_{\mathrm c}=3/4$ and $j_{\mathrm h}=2/5$. Energies are measured in units of $\omega$ and the rates reported below are in units of $\omega$ with the common factor $\zeta$ removed. For each coupling angle, we prepare the mixture
\[
 \rho_0=(1-q)|E_0\rangle\langle E_0|+q|E_3\rangle\langle E_3|.
\]
Let $\pi(\theta)$ be the stationary population vector, $e_i$ the unit vector associated with dressed level $i$, and $\ell_1(\theta)$ the left eigenvector of the slow population mode. To eliminate the slow component, we require
\[
 \ell_1^{\mathsf T}[(1-q)e_0+qe_3-\pi]=0.
\]
Solving for the weight gives
\[
 q(\theta)=\frac{\ell_1^{\mathsf T}(\pi-e_0)}
 {\ell_1^{\mathsf T}(e_3-e_0)}.
\]
The mixture is physical for $0\le q\le1$. Its actual deviation $X=\rho_0-\rho_{\rm ss}$ has population representation $\delta\boldsymbol p=(1-q)e_0+qe_3-\pi$. The variance coefficient $A_2$ is obtained from the resolvent in Appendix~\ref{app:resolvent} for this deviation. In particular, changing the hot coupling changes the stationary distribution, spectral projectors and decay rates in that expression, even though the cold counting matrix is fixed. The weight $q$ is adjusted at each angle to maintain zero slow-state projection.

With 30 retained dressed levels and a 50-level oscillator basis, $A_2/\omega^2$ is approximately $0.10923$ at $\theta=0.55$ and $-0.07601$ at $\theta=0.70$ (angles in radians). The numerical zero is at $\theta_\star=0.64201749$, where $q=0.36060430$. The stationary populations are strictly positive. To determine whether the canceled contribution is associated with the global gap, we must also examine the coherence spectrum. For resolved nonzero Bohr frequencies, the transition gain terms vanish on $|E_i\rangle\langle E_j|$ with $i\ne j$. Writing $\Gamma_i=-L_{ii}$ for the total population loss rate, the coherence decay rate is
\[
\begin{aligned}
 \gamma_{ij}^{\rm coh}={}&\frac{\Gamma_i+\Gamma_j}{2}\\
 &+\frac{\zeta}{2}\sum_{b=\mathrm c,\mathrm h}\frac{j_b}{\beta_b}
 |s_{bi}-s_{bj}|^2,
\end{aligned}
\]
where $s_{bi}=\langle E_i|S_b|E_i\rangle$. The second term follows from the diagonal, zero-frequency jump operator of each bath: the Ohmic rate tends to $\zeta j_b/\beta_b$ at zero frequency. The Hamiltonian commutator adds an imaginary part to the coherence eigenvalue without changing its decay rate. At $\theta_\star$, $\lambda_1/(\zeta\omega)=0.75620062$, the next population decay rate divided by $\zeta\omega$ is $1.03141888$, and the minimum coherence decay rate in the same units is $1.07673704$. Thus the selected mode is the simple, isolated, globally slowest mode of the retained secular generator.

The third cumulant at the variance zero must be calculated from the logarithm of the generating function, rather than identified with the third raw moment. Using the spectral weights entering Eq.~\eqref{eq:FX}, write $u_3=u_X^{(3)}(0)$, $a_1=a_X'(0)$ and $v_2=v''(0)$. Under the slow-state and variance cancellations, the third-order numerator reduces to
\[
 A_3=F_X^{(3)}(0)=u_3-3a_1v_2.
\]
Here $a_1=B_1$ is the first-cumulant offset of the specified preparation and $v_2$ is the stationary second raw-moment coefficient at $\lambda_1$. At $\theta_\star$, the evaluated coefficients are $a_1/\omega\simeq0.00475528$, $v_2/\omega^2\simeq-0.766825$ and $u_3/\omega^3\simeq1.13662210$. The third-cumulant amplitude is therefore $A_3/\omega^3\simeq1.14756150$. The nonzero value confirms selection at third order for the physical mixture, with $S_3(t)=A_3\ee^{-\lambda_1t}$ in the rate convention of the generator.

\subsection{Truncations and frequency resolution}

There are two distinct truncations. The oscillator Fock basis determines the accuracy of the dressed eigenenergies and matrix elements, whereas the retained dressed levels determine the state space of the dissipative dynamics. At a fixed oscillator basis of 50 levels, retaining 8, 16, 24 and 30 dressed levels gives cancellation angles $0.47875024$, $0.63755060$, $0.64196290$ and $0.64201749$, respectively. The change upon increasing the dressed space from 24 to 30 levels is about $5.5\times10^{-5}$ rad. With 30 dressed levels held fixed, oscillator bases of 42 and 50 levels give angles agreeing to the displayed precision. These comparisons establish numerical convergence over the truncations examined, not an infinite-dimensional result.

The frequency-resolved description also requires the dissipative broadening to be small compared with the separation of distinct transition frequencies. Let $\delta\Omega$ be the minimum spacing of the positive Bohr frequencies of all pairs of retained dressed levels, and $\gamma_{\max}^{\rm coh}$ the maximum of the coherence decay rates defined above. For 30 dressed levels at the cancellation point, $\delta\Omega/\omega\simeq9.6801\times10^{-5}$ and $\gamma_{\max}^{\rm coh}/(\zeta\omega)\simeq17.117$. Hence at $\zeta=10^{-8}$,
\[
 \frac{\gamma_{\max}^{\rm coh}}{\delta\Omega}
 \simeq1.77\times10^{-3}.
\]
This scale comparison supports the secular resolution of the retained lines. As in Appendix~\ref{app:kerr}, a common rescaling of all bath rates changes the population relaxation times but not the variance-zero angle or the preparation weight.

The cancellation depends on the relative reservoir strengths as well as the preparation. For example, reducing $j_{\mathrm h}$ to $0.08$ while keeping all other parameters fixed gives negative $A_2$ at each of 41 equally spaced angles between $0$ and $\pi/2$, with the mixture weight adjusted at each angle. This finite sampling does not establish the absence of a zero between the sampled angles. Parity provides a means of redistributing transition strengths at fixed Hamiltonian, rather than a symmetry requirement that the variance coefficient vanish.

\section{Inference of the slow variance coefficient}\label{app:stats}

The cancellation of a slow variance contribution does not necessarily imply the absence of initial coherence. In the qutrit of Appendix~\ref{app:davies}, a fast population deviation and a real excited-state coherence can generate slow variance contributions of opposite signs. We examine whether finite samples of the cold heat can distinguish a preparation with such a cancellation from one with a nonzero slow coefficient, assuming that the generator is known.

\subsection{Preparation and observation model}
In the real coordinates $\boldsymbol x=(p_0,p_1,p_2,\operatorname{Re}\rho_{12})^{\mathsf T}$, the stationary vector is $\boldsymbol x_\beta=(5/9,2/9,2/9,0)^{\mathsf T}$. We restrict the physical deviation $X=\rho_0-\rho_\beta$ to the two-dimensional space represented by
\begin{equation}\label{eq:stats_family}
\begin{aligned}
 \delta\boldsymbol x&=\alpha\boldsymbol v_{\rm f}+c\boldsymbol e_{\rm coh},\\
 A_2&=\alpha A_{\rm f}+cA_{\rm coh}.
\end{aligned}
\end{equation}
The fast population direction and the real-coherence direction are
\[
\begin{aligned}
 \boldsymbol v_{\rm f}&=(0.01,-0.0023438568,-0.0076561432,0)^{\mathsf T},\\
 \boldsymbol e_{\rm coh}&=(0,0,0,1)^{\mathsf T}.
\end{aligned}
\]
Both have zero trace and zero slow projection, up to rounding of the printed population components. The second line follows from the operator-space residue derived in Appendix~\ref{app:resolvent}, which is linear in $X$, with $A_{\rm f}\simeq-0.000301180747$ and $A_{\rm coh}\simeq0.388766574898$ in squared excitation-gap units. The quantity of interest is their combined response, rather than either preparation parameter alone.

The raw heat moments, unlike the cumulants, depend linearly on the initial density operator. Write $\boldsymbol h_j(t)$ for the two raw-moment responses to direction $j={\rm f},{\rm coh}$, obtained by propagating that direction with the moment equations of Appendix~\ref{app:resolvent}. At time $t_i$ the vector of expected moment differences is
\[
 \begin{aligned}
 \begin{pmatrix}\Delta m_1(t_i)\\\Delta m_2(t_i)\end{pmatrix}
 &=H_i\boldsymbol b,\qquad \boldsymbol b=\begin{pmatrix}\alpha\\c\end{pmatrix},\\
 H_i&=(\boldsymbol h_{\rm f}(t_i),\boldsymbol h_{\rm coh}(t_i)).
 \end{aligned}
\]
The entries of $H_i$ are thus fixed by the calibrated dynamics. In each trial the observed vector $\boldsymbol y_i$ consists of the differences of the empirical first and second raw moments between independent samples from the prepared and stationary initializations. It obeys $\boldsymbol y_i=H_i\boldsymbol b+\boldsymbol\xi_i$, where $\boldsymbol\xi_i$ is the sampling error with zero expectation.

The two moments estimated from the same heat records are correlated. For $N$ independent observations of the signed cold heat, denote the empirical moments by $\widehat m_r=N^{-1}\sum_{k=1}^N Q_{{\rm c},k}^r$. The covariance of $(\widehat m_1,\widehat m_2)^{\mathsf T}$ is estimated by
\[
 \widehat\Sigma=\frac1N
 \begin{pmatrix}
 \widehat m_2-\widehat m_1^2 &\widehat m_3-\widehat m_1\widehat m_2\\
 \widehat m_3-\widehat m_1\widehat m_2&\widehat m_4-\widehat m_2^2
 \end{pmatrix}.
\]
This is a plug-in estimate of the sampling covariance. Since the two initializations are sampled independently, the covariance of $\boldsymbol y_i$ is estimated by the sum of their covariance matrices. Independent samples are also used at distinct times.

An initial population measurement provides an additional constraint on the preparation. The difference of the ground-state probabilities is $0.01\alpha$, independent of $c$. The difference of their observed frequencies therefore contributes a further observation with response row $(0.01,0)$. For $N_p$ independent binary measurements per initialization, its estimated variance is
\[
 \frac{\widehat p_{0,\rm prep}(1-\widehat p_{0,\rm prep})
 +\widehat p_{0,\beta}(1-\widehat p_{0,\beta})}{N_p},
\]
where the hats denote the measured ground-state frequencies. This observation is made independently of the heat measurements, once for each simulated trial.

\subsection{Estimation and hypothesis test}
Stack the moment observations (and, when used, the population observation) into a vector $\boldsymbol y$ and their response matrices into $H$. Denote the block-diagonal estimate of their sampling covariance by $\widehat V$. Generalized least squares gives
\[
\begin{aligned}
 \widehat{\boldsymbol b}&=C_b H^{\mathsf T}\widehat V^{-1}\boldsymbol y,\\
 C_b&=(H^{\mathsf T}\widehat V^{-1}H)^{-1}.
\end{aligned}
\]
Here $C_b$ estimates the covariance of the fitted parameters in the large-sample approximation. The coefficient in Eq.~\eqref{eq:stats_family} is obtained by taking the corresponding linear combination of the fitted parameters:
\[
\begin{aligned}
 \widehat A_2&=\boldsymbol a^{\mathsf T}\widehat{\boldsymbol b},\\
 \widehat\sigma_{A_2}^2&=\boldsymbol a^{\mathsf T}C_b\boldsymbol a,
 \qquad \boldsymbol a=(A_{\rm f},A_{\rm coh})^{\mathsf T}.
\end{aligned}
\]
The second expression estimates the squared standard error of the coefficient, including the covariance of the fitted population and coherence amplitudes. We test $A_2=0$ against $A_2\ne0$ using a two-sided Wald statistic, rejecting zero when $|\widehat A_2|/\widehat\sigma_{A_2}>1.96$. This gives a nominal significance level of 5\% under the large-sample normal approximation. The fit does not impose positivity on its parameter estimates; the states used to generate the observations are physical.

We compare two physical preparations. For the null hypothesis we take $(\alpha,c)=(1,0.00077470844)$, so that the two contributions in Eq.~\eqref{eq:stats_family} cancel to the precision of the input parameters. For the alternative we take $(0,0.025)$, which has $A_2\simeq0.00971916$. Both density operators are positive (their smallest eigenvalues are approximately $0.21446$ and $0.19722$, respectively). In particular, the null state has nonzero coherence: the hypothesis concerns the slow variance coefficient, not the absence of coherence.

\subsection{Sampling results and calibration}
The signed heat probabilities are calculated by discrete Fourier inversion of the finite-time characteristic function at 128 equally spaced counting phases. For the reference and the two physical preparations at all eight observation times, the first two moments calculated from the distributions agree with independent integration of the moment equations to within $2.3\times10^{-12}$ in gap units. The reduced real-coordinate characteristic functions also agree with those from the full nine-dimensional operator-space generator at the three checked times and four counting phases for each of the three states, with maximum absolute discrepancy $1.5\times10^{-15}$.

The observation times are $0.1089$, $0.2019$, $0.3207$, $1.5$, $1.6$, $1.8471$, $7.5294$, and $7.7765$ in inverse downward-rate units. Each simulated trial uses $10^6$ independent heat records per initialization and observation time, or $1.6\times10^7$ records in total. Heat histograms are drawn from the calculated multinomial distributions. In the trials including initial population measurements, we additionally draw $10^5$ independent binary ground-state observations per initialization.

For 600 independent trials per hypothesis (PCG64 seed 20261010), the test with population measurements gives 31 rejections under the null and 600 under the alternative. With heat measurements alone the corresponding counts are 23 and 600. In squared excitation-gap units, the mean estimated standard error for the alternative is $4.22\times10^{-4}$ with heat alone and $3.13\times10^{-4}$ when population measurements are included; the empirical standard deviations of the inferred coefficients are $4.05\times10^{-4}$ and $3.15\times10^{-4}$, respectively. The reduction in uncertainty arises because the population observations constrain the fast population amplitude independently of the heat record. Across five seeds the test with population measurements rejects 28--37 of the 600 null trials, consistent with the expected sampling variation of a nominal 5\% rejection probability.

These results demonstrate discrimination of the two specified hypotheses at the stated sampling budget. They do not establish the minimum number of records required, or the accuracy of inference for arbitrary preparations. In particular, the fit assumes the correct generator and the two-dimensional preparation family. Excited-doublet dephasing changes the coherence response and hence the ratio of the preparation amplitudes required for cancellation. An error in the assumed rate can therefore lead to a nonzero inferred coefficient even when the physical coefficient vanishes. The present simulations do not quantify that systematic error. A preparation with residual slow state projection would require additional response directions and a corresponding modification of the coefficient being inferred. Estimating an unknown relaxation rate would require treating the generator parameters themselves as unknowns.

\section{General tilted-generator selection and coherence geometry}\label{app:general-theorem}

\subsection{Spectral separation and the selection law}

The derivation of Sec.~\ref{sec:selection-law} uses two isolated spectral branches of the tilted generator. Here we establish the validity of the expansion near zero counting field and derive the projector identities that make the first two cancellation conditions automatic. We retain the notation of Sec.~\ref{sec:hierarchy}: $\rho_0=\rho_{\rm ss}+X$ is a physical initial state, $X$ is its actual traceless Hermitian deviation, and $\mathcal P_1(0)X=0$. The finite-dimensional generator $\mathcal L=\mathcal L_0$ relaxes to a unique full-rank stationary state, and its slowest nonstationary eigenvalue $-\lambda_1$ is real and algebraically simple, with a strictly smaller decay rate than every other nonstationary eigenvalue.

Since $\mathcal L_s$ is analytic near $s=0$, the stationary and slow eigenvalues $\vartheta_j(s)$ and their projectors $\mathcal P_j(s)$ ($j=0,1$) are analytic there. The projectors can be defined by fixed contours $\mathcal C_j$ enclosing only the corresponding isolated eigenvalue,
\[
 \mathcal P_j(s)=\frac{1}{2\pi i}\oint_{\mathcal C_j}
 (z\mathcal I-\mathcal L_s)^{-1}\,dz,
\]
where $\mathcal I$ is the identity superoperator. No diagonalizability assumption is needed for the faster spectral subspace. With the weights of Eq.~\eqref{eq:branch_ab} and $\Delta\vartheta(s)=\vartheta_1(s)-\vartheta_0(s)$, the generating function is
\begin{equation}\label{eq:app_general_spectral}
\begin{aligned}
 Z_{\rho_0}(s,t)&=\ee^{\vartheta_0(s)t}\bigl[b(s)+a_X(s)\\
 &\quad+[v(s)+u_X(s)]\ee^{\Delta\vartheta(s)t}\\
 &\quad+\mathcal R_>(s,t)\bigr].
\end{aligned}
\end{equation}
The remainder contains the propagation on the complementary spectral subspace, after extracting the stationary exponential. At $s=0$, every decay rate in this subspace exceeds $\lambda_1$.

To justify taking counting-field derivatives of the long-time expansion, choose a positive $\delta$ small enough that $\lambda_1+\delta$ is below both the faster decay rates and $2\lambda_1$. By continuity of the spectrum, one can choose a sufficiently small complex neighborhood of $s=0$ in which the faster contributions, relative to the stationary branch, remain separated in real part from $-\lambda_1-\delta$. A fixed contour enclosing this shifted faster spectrum gives a uniform bound on $\mathcal R_>(s,t)$ of order $\ee^{-(\lambda_1+\delta)t}$, with $\delta$ decreased if necessary. This contour argument also covers defective faster eigenvalues; polynomial time factors do not destroy the separation. The square of the slow exponential is bounded by the same faster scale in a sufficiently small neighborhood.

Trace preservation implies $\mathcal P_0(0)O=\rho_{\rm ss}\tr O$ for any operator $O$, since the stationary eigenvalue is simple. Hence
\[
 b(0)=1,\quad a_X(0)=0,\quad v(0)=u_X(0)=0.
\]
In particular, $b(s)$ and $b(s)+a_X(s)$ are nonzero near zero. For sufficiently long times the logarithms can therefore be expanded analytically around their stationary-branch weights, with the branch chosen to agree with the physical cumulant-generating functions at zero field. Subtracting the two logarithms gives the constant term $\ln[(b+a_X)/b]$ and the term $D_X(s)\ee^{\Delta\vartheta(s)t}$, where
\begin{align}\label{eq:app_D_proof}
 D_X(s)&=\frac{v(s)+u_X(s)}{b(s)+a_X(s)}-\frac{v(s)}{b(s)}\notag\\
 &=\frac{F_X(s)}{b(s)[b(s)+a_X(s)]}.
\end{align}
All omitted terms are of order $\ee^{-(\lambda_1+\delta)t}$ uniformly on a smaller complex neighborhood. Cauchy's derivative estimate on a circle within that neighborhood gives the same exponential bound for every fixed derivative order at zero, up to an order-dependent constant. Thus neither the faster spectral sectors nor the products of decaying terms in the logarithmic expansion can contribute at the fundamental rate $\lambda_1$ in any fixed cumulant.

\emph{Projector identities.---} To establish the cancellations at orders zero and one, denote the trace functional by $\langle\!\langle I|$. For any analytic projector $\mathcal P(s)$, differentiating $\mathcal P(s)^2=\mathcal P(s)$ at $s=0$ gives
\[
 \mathcal P'\mathcal P+\mathcal P\mathcal P'=\mathcal P',
\]
where an omitted argument in this identity means $s=0$. Trace preservation gives $\langle\!\langle I|\mathcal P_1=0$. Multiplication of the differentiated identity by the trace functional therefore yields
\[
 \langle\!\langle I|\mathcal P_1'
 =\langle\!\langle I|\mathcal P_1'\mathcal P_1.
\]
Applying this row first to $X$ and then to $\rho_{\rm ss}$, both of which lie in $\ker\mathcal P_1$, establishes $u_X'(0)=v'(0)=0$. Likewise, using $\langle\!\langle I|\mathcal P_0=\langle\!\langle I|$ gives $\langle\!\langle I|\mathcal P_0'\mathcal P_0=0$. Applying this row to $\rho_{\rm ss}=\mathcal P_0\rho_{\rm ss}$ establishes $b'(0)=0$. These identities do not require the tilted generator itself to preserve trace at nonzero $s$.

The numerator $F_X=b u_X-v a_X$ is linear in $X$, and the identities give $F_X(0)=F_X'(0)=0$. Its analytic denominator in Eq.~\eqref{eq:app_D_proof} is equal to one at zero. If the first nonzero derivative of $F_X$ has order $n\geq2$, the first nonzero derivative of $D_X$ has the same order and value. Multiplication by the analytic slow exponential preserves this order; at order $n$ it supplies only the factor $\ee^{-\lambda_1t}$. This proves Eq.~\eqref{eq:filter}, including the absence of that decay at every lower order. If all derivatives vanish, analyticity implies that the coefficient of the fundamental slow branch in the logarithmic expansion is identically zero near $s=0$. This does not require the constant term or faster contributions to vanish.

\subsection{Raw-moment and cumulant contributions}

The linear numerator determines the first surviving order, but the amplitude at an arbitrary order also depends on the denominator in Eq.~\eqref{eq:app_D_proof}. To see the distinction, use the derivative notation $a_k=a_X^{(k)}(0)$, $u_k=u_X^{(k)}(0)$, $v_k=v^{(k)}(0)$ and $b_k=b^{(k)}(0)$. All responses involving $X$ include the physical preparation amplitude. The quantities $v_k$ and $b_k$ refer only to stationary initialization.

The identities above give $b(s)=1+O(s^2)$, $a_X(s)=a_1s+O(s^2)$, and
\begin{align*}
 u_X(s)&=\tfrac12 u_2s^2+\tfrac16 u_3s^3+O(s^4),\\
 v(s)&=\tfrac12 v_2s^2+\tfrac16 v_3s^3+O(s^4).
\end{align*}
In particular, $u_2$ and $u_3$ are derivatives of the slow tilted-projector weight, not automatically the corresponding cumulant amplitudes. Substitution in Eq.~\eqref{eq:app_D_proof} gives
\[
 D_X(s)=\tfrac12 u_2s^2
 +\tfrac16[u_3-3a_1(u_2+v_2)]s^3+O(s^4).
\]
Here the term proportional to $a_1u_2$ comes from division by the stationary-branch weight of the prepared state, while the term proportional to $a_1v_2$ also involves the slow weight of stationary initialization. The coefficient $a_1$ equals the long-time mean-heat difference $B_1$ by Eq.~\eqref{eq:general-boundary-offset}.

Using Eq.~\eqref{eq:Sr} to differentiate the product with the slow exponential now gives
\begin{align}\label{eq:app_C23}
 \ee^{\lambda_1t}S_2(t)&=u_2,\notag\\
 \ee^{\lambda_1t}S_3(t)&=u_3-3a_1(u_2+v_2)\notag\\
 &\quad+3\Delta\vartheta'(0)t\,u_2.
\end{align}
The term proportional to $t$ comes from differentiation of the tilted eigenvalue separation. It is present in general even when the unconditioned generator is diagonalizable. When $u_2=0$, the third-order slow contribution is a pure exponential with constant coefficient
\[
 A_3=F_X'''(0)=u_3-3a_1v_2.
\]
This coefficient is linear in $X$, whereas the unrestricted third-order contribution need not be. Its difference from the raw-moment amplitude has a direct interpretation. With $u_2=0$, the slow term in the third raw-moment difference has coefficient $u_3$, while the second raw moment for stationary initialization has slow coefficient $v_2$. The product of the latter with the mean-heat offset $B_1=a_1$ contributes $-3a_1v_2$ through the third-cumulant subtraction of three times the product of the first and second raw moments. The correction can thus survive even when $A_2=0$.

At fourth order, the product rule applied to $F_X=b u_X-v a_X$ yields
\[
 F_X^{(4)}(0)=u_4+6b_2u_2-4a_1v_3-6a_2v_2.
\]
When both the second- and third-order slow contributions vanish, $u_2=0$ and $F_X'''(0)=0$. The denominator and the exponential then contribute only their values at zero at fourth order, so
\[
 S_4(t)=A_4\ee^{-\lambda_1t},\qquad
 A_4=u_4-4a_1v_3-6a_2v_2.
\]
The unrestricted fourth-order time dependence is given in Appendix~\ref{app:hierarchy}. The cancellations remove the nonlinear preparation terms at the first surviving order, rather than making all heat cumulants linear in the preparation.

\subsection{Preparation space, positivity, and counting darkness}\label{app:coherence-geometry}

The rank criterion of Sec.~\ref{sec:preparation-construction} can be proved directly in the space $V$ of available real traceless Hermitian directions $Y$ (or real zero-sum population directions). Write $\ell(Y)$ for the amplitude of the rank-one slow projector and $f_k(Y)=F_Y^{(k)}(0)$. For a target order $n\geq2$, the allowed directions form the subspace
\[
 W_n=\ker\ell\cap\bigcap_{k=2}^{n-1}\ker f_k,
\]
where the intersection over $k$ is omitted for $n=2$. The row matrix $\mathsf A_{<n}$ of Eq.~\eqref{eq:selection-construction} represents these constraints in a basis of $V$. Its row space consists of linear functionals that vanish on $W_n$. Conversely, every functional vanishing on $W_n$ belongs to that row space: the row space is contained in the annihilator of the kernel, and their dimensions agree by rank--nullity. Denoting the annihilator in the real dual space $V^*$ by $W_n^\perp$, we have
\begin{equation}\label{eq:app_rankproof}
 W_n^\perp=\operatorname{span}_{\mathbb R}
 \{\ell,f_2,\ldots,f_{n-1}\}.
\end{equation}
Consequently $f_n$ is nonzero on some direction in $W_n$ precisely when it is outside the span in Eq.~\eqref{eq:coherence-rank}. The lower-order rows may themselves be linearly dependent; the condition is that the new row increases their rank.

For such a direction, the physical deviation is $X=\varepsilon Y$. Let $\|Y\|_{\rm op}$ be the operator norm, the largest absolute eigenvalue of the Hermitian direction. For every normalized vector $|\psi\rangle$,
\[
 \langle\psi|\rho_{\rm ss}+X|\psi\rangle
 \geq\lambda_{\min}(\rho_{\rm ss})-\|X\|_{\rm op}.
\]
The sufficient positivity condition is therefore
\begin{equation}\label{eq:app_positive}
 \|X\|_{\rm op}=|\varepsilon|\,\|Y\|_{\rm op}
 <\lambda_{\min}(\rho_{\rm ss}).
\end{equation}
Since the stationary state is full rank, a nonzero amplitude satisfying this bound always exists. Unit trace follows from $\tr Y=0$, and linearity ensures that the required cancellations and the nonzero response at order $n$ are preserved. The bound is sufficient, not necessary, and the rank criterion does not determine the largest attainable physical amplitude.

\emph{Counting darkness.---} The cancellation of a selected slow branch is weaker than equality of the complete accumulated-heat distributions. For the latter, Eq.~\eqref{eq:countdark} requires $\tr(\ee^{\mathcal L_st}X)=0$ for all counting fields near zero and all $t\geq0$. At fixed $s$, the time Taylor coefficients of this trace are $\tr[(\mathcal L_s)^k X]$. Necessity follows by differentiation at $t=0$. Conversely, the Cayley--Hamilton identity expresses every power of $\mathcal L_s$ of degree at least $d^2$ in terms of lower powers for a Hilbert space of dimension $d$. Thus the finite conditions
\begin{equation}\label{eq:app_dark}
 \tr[(\mathcal L_s)^k X]=0,
 \qquad k=0,\ldots,d^2-1,
\end{equation}
are sufficient as well, at each fixed $s$. For real $s$, the tilted generator of heat exchange preserves Hermiticity. In the Hilbert--Schmidt inner product, the same conditions state that $X$ is orthogonal to the span of $(\mathcal L_s^\dagger)^k I$ for the listed powers, where $I$ is the system identity operator. Accumulated-heat darkness requires membership in the intersection of these orthogonal complements over all counting fields near zero. This condition concerns the preparation dependence of the record, not the absence of exchanges or of heat fluctuations themselves.

For a time-partitioned record, the response is instead the trace of a product of tilted propagators, with an independently chosen field for each time interval. The fixed-field conditions in Eq.~\eqref{eq:app_dark} do not in general imply that these products have zero trace on $X$. A sufficient stronger condition is that $X$ belongs to a traceless subspace invariant under every relevant tilted generator. Each propagator then leaves the state deviation in that subspace, and taking the trace after any number of intervals gives zero. The imaginary doublet coherence of Appendix~\ref{app:davies} provides an explicit example.

\emph{Energy and symmetry sectors.---} For a fully secular Davies generator whose heat counting deformation is covariant under $\mathcal U_\phi(O)=\ee^{-iH\phi}O\ee^{iH\phi}$ for every $s$, $\mathcal L_s$ preserves the operator spaces of fixed energy difference. In fact, $|E_i\rangle\langle E_j|$ is an eigenoperator of $\mathcal U_\phi$ with eigenvalue $\ee^{-i(E_i-E_j)\phi}$. For $E_i\ne E_j$ the corresponding sector consists entirely of traceless operators. Any deviation restricted to such sectors therefore satisfies the invariant-subspace condition above. In contrast, coherences inside a degenerate energy manifold belong to the same zero-frequency sector as populations. The reservoir coupling operators can connect these coherences with populations, so the counting response need not vanish. The distinction is between different energy eigenspaces and the orientation of the preparation within a degenerate eigenspace relative to the reservoir couplings.

For fixed-$j$ Dicke dynamics with $H=f(J_z)$ and thermal collective $J_\pm$ gains, the tilted generator also preserves the difference of magnetic quantum numbers of a density-matrix element: each jump changes the two magnetic indices by the same amount and the loss terms are diagonal in those indices. All off-diagonal perturbations in the magnetic basis remain in traceless sectors under these counting channels. This additional symmetry restriction does not exclude the population-based cumulant selection described in Appendix~\ref{app:hierarchy}.

\section{Four-level coherence-only cumulant selection}\label{app:fourlevel}

\subsection{Complete model and counted heat}

The model of Sec.~\ref{sec:quantum-flagship} consists of a ground state and three degenerate excited states, with $H=\operatorname{diag}(0,1,1,1)$ in units of the excitation gap $\Delta E$. Each reservoir couples the ground state to an excited superposition through $J_b=|0\rangle\langle v_b|$, with $\langle v_b|v_b\rangle=1$. The two reservoirs have the same thermal ratio $r$. In units of the common downward rate $\gamma_0$, the coefficients of the downward and upward dissipators are $1$ and $r$, respectively. The ground-state and excited-state dephasing strengths $\gamma_g$ and $\gamma_e$ are also expressed in these rate units. As in Appendix~\ref{app:davies}, the dimensionless generator is
\begin{equation}\label{eq:q4generator}
\begin{aligned}
 \mathcal L\rho&=-i\nu[H,\rho]\\
 &\quad+\sum_{b=\mathrm c,\mathrm h}
 \left[\mathcal D[J_b]+r\mathcal D[J_b^\dagger]\right]\rho\\
 &\quad+\gamma_g\mathcal D[|0\rangle\langle0|]\rho\\
 &\quad+\gamma_e\sum_{a=1}^{3}\mathcal D[|a\rangle\langle a|]\rho,
\end{aligned}
\end{equation}
where $\nu=\Delta E/(\hbar\gamma_0)$. The Hamiltonian term vanishes on the zero-energy-difference sector, which contains all populations and excited-manifold coherences. On each of the two nonzero-energy-difference sectors it shifts the eigenvalues only in their imaginary parts. Consequently, the decay rates and the heat statistics of the preparations studied here do not depend on $\nu$.

For Fig.~\ref{fig:coherence}, $r=2/5$, $\gamma_g=9/5$, and $\gamma_e=1.4766309333584806$. The excited-basis bra components of the two normalized, nonparallel coupling vectors are given in Table~\ref{tab:q4_bright}.
\begin{table}[t]
\caption{\label{tab:q4_bright}\textbf{Bath coupling amplitudes for the four-level quantum example.} Real and imaginary parts of $\langle v_b|a\rangle$ in the fixed excited-state basis, using the numerical parameters of Fig.~\ref{fig:coherence}.}
\begin{ruledtabular}
\begin{tabular}{ccrr}
$b$ & $a$ & $\operatorname{Re}\langle v_b|a\rangle$ & $\operatorname{Im}\langle v_b|a\rangle$\\
$c$ & 1 & $0.18932238128723133$ & $-0.16755010150220456$\\
$c$ & 2 & $0.41397174622008431$ & $-0.59110787939310172$\\
$c$ & 3 & $0.6298105317044228$ & $0.13653410502658211$\\
$h$ & 1 & $0.040690029805475758$ & $-0.29791186839110384$\\
$h$ & 2 & $-0.074602006984244573$ & $-0.5879994937374371$\\
$h$ & 3 & $0.40456642278440069$ & $0.62817989908944494$\\
\end{tabular}
\end{ruledtabular}
\end{table}

For each reservoir, the downward gain acting on $\rho_\beta$ is $r|0\rangle\langle0|/(1+3r)$ and the upward gain, including its thermal prefactor, is $r|v_b\rangle\langle v_b|/(1+3r)$. These cancel the corresponding loss terms in Eq.~\eqref{eq:q4generator}. The dephasing terms also vanish on $\rho_\beta$. Thus Eq.~\eqref{eq:q4rho} is stationary, with minimum eigenvalue $r/(1+3r)$. Diagonalization of the full 16-dimensional generator for the specified parameters gives a single stationary eigenvalue, a simple real slow eigenvalue with $\lambda_1/\gamma_0\simeq0.12843424$ and next decay rate $0.83171064$ in the same units.

Heat is positive for an emission into the cold reservoir and negative for absorption from it. In gap units the increments are $+1$ and $-1$. The dephasing terms exchange no energy. The tilted generator is therefore
\begin{equation}\label{eq:q4tilt}
 \mathcal L_s=\mathcal L
 +(\ee^{s}-1)\mathcal J_{\rm c}^{\downarrow}
 +r(\ee^{-s}-1)\mathcal J_{\rm c}^{\uparrow},
\end{equation}
where $\mathcal J_{\rm c}^{\downarrow}(\rho)=J_{\rm c}\rho J_{\rm c}^\dagger$ and $\mathcal J_{\rm c}^{\uparrow}(\rho)=J_{\rm c}^\dagger\rho J_{\rm c}$. The thermal prefactor multiplies the upward gain in both the physical and tilted generators. The counting derivatives at $s=0$ are $\mathcal M_k=\mathcal J_{\rm c}^{\downarrow}+(-1)^kr\mathcal J_{\rm c}^{\uparrow}$ for $k\geq1$.

\subsection{Construction of the physical preparation}

The six real directions of $V_{\rm coh}$ correspond to the ordered Hermitian basis $B_1,\ldots,B_6$,
\begin{equation}
 \begin{split}
 &( |1\rangle\langle2|+|2\rangle\langle1|),\quad
 i(|1\rangle\langle2|-|2\rangle\langle1|),\\
 &( |1\rangle\langle3|+|3\rangle\langle1|),\quad
 i(|1\rangle\langle3|-|3\rangle\langle1|),\\
 &( |2\rangle\langle3|+|3\rangle\langle2|),\quad
 i(|2\rangle\langle3|-|3\rangle\langle2|).
 \end{split}
\end{equation}
They are traceless, orthogonal in the Hilbert--Schmidt inner product, and have norm $\sqrt{2}$. In the notation of Sec.~\ref{sec:preparation-construction}, write $Y=\sum_j c_jB_j$ with $\|\boldsymbol c\|_2=1$, $X=\varepsilon Y$, and $\rho_0=\rho_\beta+X$. The conditions on the direction are
\begin{equation}\label{eq:q4coeffs}
 \ell(Y)=0,\qquad f_2^{(\mathrm c)}(Y)=0,
 \qquad f_3^{(\mathrm c)}(Y)\ne0.
\end{equation}
The rows representing $\ell$ and $f_2^{(\mathrm c)}$ impose the first two conditions. To test whether the third response is independent, we evaluate it on the same basis using the derivatives of the tilted projectors (Appendix~\ref{app:general-theorem}). On the kernel of $\ell$, the third response can be evaluated as $u_3-3a_1v_2$ on each direction; using this expression on the entire basis gives an equivalent row modulo the slow-projection constraint. 

After normalizing each row to unit Euclidean norm, the singular values of the first two rows are approximately $1.413$ and $0.0635$. With this representative of the third row included, they are $1.547$, $0.779$, and $0.00558$. Thus the numerical ranks are two and three, respectively, both with the absolute singular-value tolerance $10^{-9}$ used here and with the relative tolerance $10^{-8}$ used in Appendix~\ref{app:info}. The additional third-order constraint reduces the common kernel from dimension four to three. Thus there are directions in the four-dimensional kernel of the first two rows with a nonzero third response.

The particular direction used in Fig.~\ref{fig:coherence} is specified by the coefficient vector
\begin{equation}\label{eq:q4_seed}
 \boldsymbol c_0=\begin{pmatrix}0.11736949669934524\\-0.044597089892868924\\-0.017328471168449544\\0.017136382354518753\\-0.3138381167923015\\0.94082262183296572\end{pmatrix}.
\end{equation}
Let $A$ be the real $2\times6$ matrix with rows $\ell(B_j)$ and $f_2^{(\mathrm c)}(B_j)$. Since its rows are independent, the orthogonal projector onto its kernel and the normalized direction are
\begin{align}\label{eq:q4_projection_recipe}
 P_{\ker A}&=I_6-A^{\mathsf T}(AA^{\mathsf T})^{-1}A,\notag\\
 \boldsymbol c&=\frac{P_{\ker A}\boldsymbol c_0}
 {\|P_{\ker A}\boldsymbol c_0\|_2}.
\end{align}
The projection specifies how to remove rounding residuals from the listed vector; the change in the coefficients is at the level of numerical precision (Euclidean norm about $3\times10^{-15}$ for the printed values). The direction satisfies Eq.~\eqref{eq:q4coeffs}. Choosing $\varepsilon=1/50$ gives the actual deviation $X$. Because $\|Y\|_{\rm op}\leq\|Y\|_{\rm HS}=\sqrt{2}$, Eq.~\eqref{eq:app_positive} guarantees positivity: $\|X\|_{\rm op}\leq\sqrt{2}/50<r/(1+3r)$. The calculated minimum eigenvalue of $\rho_0$ is $0.161859$.

The nearer reference in Fig.~\ref{fig:coherence}(b) is $\rho_{\rm near}=\rho_\beta+\alpha R_1$, where $R_1$ is a Hermitian right eigenoperator of the global slow eigenvalue, normalized to unit Hilbert--Schmidt norm, with $\langle0|R_1|0\rangle<0$. Choose $\alpha=D(\rho_0,\rho_\beta)/(4D_R)$ with $D_R=\|R_1\|_1/2$. Its trace distance then obeys $D(\rho_{\rm near}(t),\rho_\beta)=D(\rho_0,\rho_\beta)\ee^{-\lambda_1t}/4$. The minimum eigenvalue of the reference is $0.180601$, and the initial distances are $0.02004074$ and $0.00501019$. Propagation of the full density operators gives a trace-distance crossing at $\gamma_0t=1.10709$. The relative entropies $D(\rho\Vert\rho_\beta)=\tr[\rho(\ln\rho-\ln\rho_\beta)]$ cross at $\gamma_0t=1.14312$ for the same pair of preparations. Initially the coherence preparation has the Gibbs mean energy but lower entropy, so its excess free energy originates entirely from the entropy difference at preparation.

\paragraph{Third-cumulant amplitude and boundary offsets.}

For the actual deviation $X$, the cancellation conditions in Eq.~\eqref{eq:q4central} allow Eq.~\eqref{eq:app_C23} to be written as
\begin{equation}\label{eq:q4cum3fix}
 A_3=F_X^{(3)}(0)=u_3-3a_1v_2\ne0,
\end{equation}
where $a_1=a_X'(0)$ and $u_3=u_X^{(3)}(0)$ include the physical amplitude $\varepsilon$, whereas $v_2=v''(0)$ refers to stationary initialization. These derivatives give $a_1\simeq1.96496\times10^{-4}$, $u_3\simeq2.61769\times10^{-4}$, and $v_2\simeq-1.16571\times10^{-2}$ in the corresponding powers of the gap. The correction from the stationary second raw moment and the mean offset changes the coefficient to $A_3\simeq2.6864068\times10^{-4}$ in cubed gap units. This is the amplitude of $S_3(t)$ in Eq.~\eqref{eq:q4third}, not the amplitude of the third raw moment alone.

The offsets in Fig.~\ref{fig:coherence}(c) follow from Eq.~\eqref{eq:general-boundary-offset}. For clarity, their first three expressions are obtained by differentiating the logarithm of the stationary spectral weight. With $a_k=a_X^{(k)}(0)$, $b_k=b^{(k)}(0)$ and $b_1=0$ (Appendix~\ref{app:general-theorem}),
\begin{equation}
 \begin{aligned}
 B_1&=a_1,\\
 B_2&=a_2-a_1^2,\\
 B_3&=a_3-3a_1(a_2+b_2)+2a_1^3.
 \end{aligned}
\end{equation}
Numerical contour differentiation of the stationary and slow projectors gives $(B_1,B_2,B_3)\simeq(1.9650\times10^{-4},2.77688\times10^{-3},2.05063\times10^{-3})$. Independent propagation of the moment hierarchy through third order, followed by conversion to cumulants, gives the same transients plotted in Fig.~\ref{fig:coherence}(c). Fitting a constant plus the slow exponential over $28\leq\gamma_0t\leq53$ gives the third amplitude $2.6864065\times10^{-4}$, agreeing with the projector derivative to relative accuracy better than $10^{-6}$. The first and second fitted amplitudes have magnitudes below $2\times10^{-12}$. The fit checks the spectral calculation in the late-time regime; the vanishing lower-order contributions follow from the preparation constraints, not from fitting.

\subsection{Preparation errors and resolved heat detection}\label{app:selection-robustness}

Let $X_\star$ denote the actual ideal deviation satisfying Eq.~\eqref{eq:q4central}. A perturbed physical preparation is $\rho_0=\rho_\beta+X_\star+\delta Y_{\rm err}$, with $Y_{\rm err}$ Hermitian and traceless and $\delta$ chosen to preserve positivity. The slow projection is
\begin{equation}
 \mathcal P_1(X_\star+\delta Y_{\rm err})=\delta\mathcal P_1Y_{\rm err}.
\end{equation}
An error outside the kernel of $\mathcal P_1$ restores slow relaxation of the state itself. The full tilted evolution must then be used instead of the selection expressions restricted to preparations with zero slow projection. An error within the kernel preserves the absence of the slow state contribution, but can restore the slow variance contribution: by linearity of Eq.~\eqref{eq:filter}, its coefficient is $\delta f_2^{(\rm c)}(Y_{\rm err})$.

Suppose each individual cold-bath emission or absorption is recorded independently with probability $\eta_\downarrow$ or $\eta_\uparrow$, respectively. A missed exchange still occurs physically but contributes zero to the observed heat. Thus the gain for each emission is multiplied by $1-\eta_\downarrow+\eta_\downarrow\ee^s$, and that for absorption by $1-\eta_\uparrow+\eta_\uparrow\ee^{-s}$. The observed counting generator is
\begin{equation}\label{eq:instrument-thinning}
 \mathcal L_s^{\rm obs}=\mathcal L
 +\eta_\downarrow(\ee^s-1)\mathcal J_{\rm c}^{\downarrow}
 +r\eta_\uparrow(\ee^{-s}-1)\mathcal J_{\rm c}^{\uparrow}.
\end{equation}
At $s=0$ it reduces to the same physical generator. Its first derivative is $\mathcal M_1^{\rm obs}=\eta_\downarrow\mathcal J_{\rm c}^{\downarrow}-r\eta_\uparrow\mathcal J_{\rm c}^{\uparrow}$. For equal efficiencies $\eta_\downarrow=\eta_\uparrow=\eta$, this is $\eta\mathcal M_1$. The slow variance residue of Appendix~\ref{app:resolvent} contains two first counting derivatives, so $A_2^{\rm obs}=\eta^2 A_2$ for a preparation with zero slow projection. A uniform efficiency therefore preserves the variance cancellation. Unequal efficiencies instead change the relative weights of the two signed gains. For the preparation of Fig.~\ref{fig:coherence}, the coefficient is zero to numerical precision at uniform efficiency $1/2$, but $A_2^{\rm obs}\simeq-1.30266\times10^{-4}$ in squared gap units for $(\eta_\downarrow,\eta_\uparrow)=(0.8,0.5)$. The state remains unchanged in both cases. This is a statement about the variance; higher cumulants involve other counting derivatives as well.

If the observed heat also includes an independent additive background with the same statistics for both initializations, its moment-generating function multiplies both generating functions by the same factor. Its logarithm cancels from their difference, even though the additional fluctuations can increase the uncertainty of the estimated cumulants.

Finally, splitting the excited manifold changes the frequency resolution required in the dissipative description. In a grouped-transition GKSL model retaining the common jumps and thermal factors at the reference gap, a small splitting can change the isolated slow projector, so the original preparation need not remain in its kernel. When the distinct transition frequencies are resolved, the fully secular generator instead uses separate frequency components, and coherence between distinct energies is counting-dark under energy-covariant counting (Appendix~\ref{app:general-theorem}). The choice of description requires comparing the splitting with the dissipative linewidths and the frequency resolution of the coarse graining.

\section{Time-resolved correlations and the variance residue}\label{app:temporal}

Section~\ref{sec:temporal} obtains the slow variance coefficient by integrating the signed two-time current moments over the observation interval. Here we establish its equivalence to the resolvent result of Appendix~\ref{app:resolvent} and examine the cancellation in the four-level model quantitatively.

\subsection{Integration on the faster spectral subspace}

Let $X=\rho_0-\rho_{\rm ss}$ be the physical initial deviation, with $\tr X=0$ and $\mathcal P_1X=0$. For $\tau>0$, the contribution at the slow rate to Eq.~\eqref{eq:temporal-full} is
\begin{align}\label{eq:app_2time}
 \Delta C(u,\tau)\big|_{\lambda_1}
 &=\ee^{-\lambda_1\tau}g_X(u),\notag\\
 g_X(u)&=\tr\left[\mathcal M_1\mathcal P_1
 \mathcal M_1\ee^{\mathcal Lu}X\right].
\end{align}
The first counting derivative weights the exchanges at time $u$ by their signed heat increments. The second acts after the intervening propagation. In particular, $g_X(u)$ can have either sign: it is a contribution to a difference of current moments, not a joint probability for two specified jumps. The full propagator between the exchanges includes any intervening jumps.

Define $\mathcal P_>=\mathcal I-\mathcal P_0-\mathcal P_1$ and $\mathcal L_>=\mathcal L|_{\operatorname{ran}\mathcal P_>}$, where $\mathcal P_0$ is the stationary projector and $\mathcal I$ the identity superoperator. Normalization and the slow-projection condition give $\mathcal P_>X=X$. On this invariant subspace all eigenvalues of $\mathcal L_>+\lambda_1\mathcal I_>$ have strictly negative real parts; $\mathcal I_>$ denotes the identity on the subspace. Consequently, integrating the semigroup on this subspace gives
\begin{align*}
 \int_0^U\ee^{\lambda_1u}\ee^{\mathcal Lu}X\,du
 &=\int_0^U\ee^{(\mathcal L_>+\lambda_1\mathcal I_>)u}X\,du\\
 &=(-\lambda_1\mathcal I_>-\mathcal L_>)^{-1}\\
 &\quad\times\big[\mathcal I_>-\ee^{(\mathcal L_>+\lambda_1\mathcal I_>)U}\big]X.
\end{align*}
The last equality follows by differentiating the exponential. Its second term tends to zero as $U\to\infty$, including when the faster subspace contains Jordan blocks. On $X$, the limiting inverse coincides with the regular part $\mathcal G_{\rm reg}(-\lambda_1)$ of the full resolvent in Appendix~\ref{app:resolvent}, because the stationary and slow projectors both annihilate $X$. Applying the two counting derivatives and the intermediate slow projector therefore yields
\begin{align}\label{eq:app_gres}
 &\int_0^\infty\ee^{\lambda_1u}g_X(u)\,du\notag\\
 &\quad=\tr\left[\mathcal M_1\mathcal P_1\mathcal M_1
 \mathcal G_{\rm reg}(-\lambda_1)X\right].
\end{align}
Multiplication by $-2/\lambda_1$ reproduces the variance residue of Eq.~\eqref{eq:A2_thm}, as required by Eq.~\eqref{eq:temporal-integral}.

The other parts of the intervening propagator cannot supply an additional term at $\lambda_1$. Its stationary part produces integrals of the form $\int_0^t(t-u)h_0(u)\,du$, where $h_0(u)=\tr[\mathcal M_1\mathcal P_0\mathcal M_1\ee^{\mathcal Lu}X]$ decays faster than $\ee^{-\lambda_1u}$. Such integrals have linear and constant asymptotic terms and faster transients. For the faster part of the intervening propagator, both the propagation before the first exchange and that between exchanges contain only faster decays; their convolution, including any polynomial time factors, cannot generate $\ee^{-\lambda_1t}$. The single-jump contact term and the squared-mean subtraction likewise lack this decay, as shown in Appendix~\ref{app:resolvent}. Thus Eq.~\eqref{eq:app_gres} accounts for the entire fundamental slow contribution to the variance difference.

\subsection{Signed cancellation in the four-level model}

We use the physical deviation $X=\varepsilon Y$ of Appendix~\ref{app:fourlevel}, with $\varepsilon=1/50$, and count cold-reservoir heat. With physical decay rates restored using $\gamma_0$, the slow rate is $\lambda_1/\gamma_0\simeq0.12843424$ and the next decay rate is $0.83171064\gamma_0$. The two earlier exchange times in Fig.~\ref{fig:temporal}(a) have opposite signed responses:
\begin{align*}
 \frac{g_X(0)}{(\Delta E)^2\gamma_0^2}&\simeq-6.62146\times10^{-5},\\
 \frac{g_X(1/\gamma_0)}{(\Delta E)^2\gamma_0^2}&\simeq+5.84629\times10^{-6}.
\end{align*}
At $\tau=0$ the full current moment is evaluated as a right-hand limit, omitting the single-jump contact term. At $\gamma_0\tau=24$ the relative deviations of the full signed moments from Eq.~\eqref{eq:app_2time}, measured relative to the magnitude of the slow term, are $2.67\times10^{-7}$ and $2.98\times10^{-7}$, respectively. Thus the late-delay behavior is resolved at both earlier exchange times despite cancellation in the accumulated-heat variance.

The weighted amplitude $K(u)=\ee^{\lambda_1u}g_X(u)$ changes sign at $\gamma_0u_\star\simeq0.574614$. Its negative and positive contributions over the interval ending at $\gamma_0U=27$ are
\begin{align*}
 \frac{1}{(\Delta E)^2\gamma_0}\int_0^{u_\star} K(u)\,du
 &\simeq-1.31189831\times10^{-5},\\
 \frac{1}{(\Delta E)^2\gamma_0}\int_{u_\star}^{27/\gamma_0} K(u)\,du
 &\simeq+1.31189831\times10^{-5}.
\end{align*}
Their sum at this finite upper limit is approximately $-3.76\times10^{-14}$ in the same units; the finite-interval integral need not vanish exactly. For the infinite interval, Eq.~\eqref{eq:app_gres} gives a residual of order $10^{-19}$ in numerical arithmetic. Direct quadrature of the original kernel up to $\gamma_0U=65$ gives approximately $-4.04\times10^{-18}$, with a quadrature error estimate of $4.92\times10^{-16}$. These residuals are negligible relative to either signed contribution and are consistent with the selection constraint $F_X''(0)=0$. The quadrature error estimate refers to numerical integration, not to uncertainty in the physical model.

For the diagonalizable generator of the four-level example, write $K(u)=\sum_{j\geq2}k_j\ee^{(\vartheta_j(0)+\lambda_1)u}$, where $k_j=\tr[\mathcal M_1\mathcal P_1\mathcal M_1\mathcal P_jX]$ and $\vartheta_j(0)$ are the faster eigenvalues. The cumulative integral plotted in Fig.~\ref{fig:temporal}(c) is obtained directly from
\begin{equation*}
 I(U)=\sum_{j\geq2}k_j
 \frac{\ee^{(\vartheta_j(0)+\lambda_1)U}-1}
 {\vartheta_j(0)+\lambda_1}.
\end{equation*}
No fit to a time-dependent cumulant is required. The slow rate is present in the resolved correlations; it is their signed combination over the earlier exchange time that eliminates its contribution to the variance.

\section{Reservoir-accessible coherence and temporal information}\label{app:info}

\subsection{Physical hypotheses and signed reservoir instrument}

How much information about the initial coherence can be obtained from heat measurements when the slow contribution to the state and variance is absent? We use the four-level model of Appendix~\ref{app:fourlevel}, specified in Eqs.~\eqref{eq:q4H}--\eqref{eq:q4tilt}. Let $Y=\sum_{j=1}^6c_jB_j$ be the normalized Hermitian coherence direction of Eqs.~\eqref{eq:q4_seed} and \eqref{eq:q4_projection_recipe}. We set $X=\varepsilon Y$ and compare two equally probable preparations with opposite physical deviations:
\begin{equation}\label{eq:info-hypotheses}
 \rho_{\pm}=\rho_\beta\pm X,
 \qquad \operatorname{diag}(\rho_+)=\operatorname{diag}(\rho_-).
\end{equation}
For $\varepsilon=0.02$, both density matrices are positive by the bound in Appendix~\ref{app:fourlevel}. Their initial trace distance is $D(\rho_+,\rho_-)=\tfrac12\|\rho_+-\rho_-\|_1>0$, despite identical energy probabilities. Linearity of the conditions in Eq.~\eqref{eq:q4central} ensures that both deviations have zero slow projection and zero slow cold-heat variance coefficient. Their nonzero third-cumulant amplitudes have opposite signs.

Cold-bath emission raises signed heat by one unit and absorption lowers it by one unit. Writing $\mathcal J_{\rm c}^{\downarrow}(\rho)=J_{\rm c}\rho J_{\rm c}^\dagger$ and $\mathcal J_{\rm c}^{\uparrow}(\rho)=J_{\rm c}^\dagger\rho J_{\rm c}$, the characteristic-function generator is the continuation of Eq.~\eqref{eq:q4tilt} to the imaginary field $s=i\chi$:
\begin{equation}\label{eq:info-tilt}
 \begin{aligned}
 \mathcal L_{i\chi}&=\mathcal L+(e^{i\chi}-1)\mathcal J_{\rm c}^{\downarrow}\\
 &\quad+r(e^{-i\chi}-1)\mathcal J_{\rm c}^{\uparrow},
 \qquad r=2/5.
 \end{aligned}
\end{equation}
Let $q=Q_{\rm c}/\Delta E$ denote the integer net heat count. Its probability after an observation of duration $t$ is the Fourier coefficient
\begin{equation}\label{eq:info-dist}
 P_{\pm}(q,t)=\int_{-\pi}^{\pi}\!\frac{d\chi}{2\pi}
 e^{-i\chi q}\,\tr\!\left[e^{\mathcal L_{i\chi}t}\rho_{\pm}\right].
\end{equation}
Only cold-reservoir exchanges are recorded, with ideal detection; hot-reservoir jumps and dephasing remain part of the dynamics. The continuation uses the gap-normalized heat, as in Eq.~\eqref{eq:quantum_Z}.

\subsection{Coherence discrimination from the complete heat distribution}

For equal prior probabilities, the total-variation distance and minimum single-record classical decision error are
\begin{equation}\label{eq:info-TV}
 D_{\rm TV}(t)=\frac12\sum_q|P_+(q,t)-P_-(q,t)|,
 \quad P_{\rm err}^{\rm heat}=\frac{1-D_{\rm TV}}2.
\end{equation}
The minimum error follows by assigning each observed count to the hypothesis with the larger probability: it is $\tfrac12\sum_q\min[P_+(q,t),P_-(q,t)]$. Thus $D_{\rm TV}(t)>0$ permits discrimination better than random guessing. An initial energy measurement cannot do so because the energy probabilities coincide. By contrast, the optimal measurement on the initial density operators gives the Helstrom error $P_{\rm err}^{\rm Hel}=[1-D(\rho_+,\rho_-)]/2$. The heat record defines an effective measurement on the initial state through the subsequent fixed dynamics and cannot improve on this unrestricted optimum.

The initial trace distance is $0.04008148$. At $\gamma_0t=1$, the heat-distribution total-variation distance is $0.00666918$. The corresponding equal-prior errors are $0.47995926$ for the optimal initial-state measurement, $0.49666541$ for the cold-heat measurement, and $0.5$ for the initial energy measurement. Thus the heat-only advantage over guessing is small for a single record, despite its sensitivity to coherence.

The distinction between an accumulated record and a final-state measurement becomes particularly clear at longer times. At $\gamma_0t=8$, direct propagation gives $D(\rho_+(t),\rho_-(t))\simeq1.30\times10^{-5}$, whereas Fourier inversion on 64 points gives a total-variation distance of $1.04\times10^{-3}$ for the cold-heat distributions. The record retains information about earlier exchanges, including faster transients and preparation-dependent boundary terms, not only the selected slow contribution. The visibility of a particular decay rate is therefore distinct from the distinguishability of the complete distributions.

We evaluate Eq.~\eqref{eq:info-dist} on a uniform Fourier grid. The same probabilities follow from the evolution of the unnormalized density operator $\rho_q$ for each net heat count $q$,
\begin{equation}\label{eq:info-count-resolved}
\begin{aligned}
 \dot\rho_q&=(\mathcal L-\mathcal J_{\rm c}^{\downarrow}-r\mathcal J_{\rm c}^{\uparrow})\rho_q\\
 &\quad+\mathcal J_{\rm c}^{\downarrow}\rho_{q-1}
 +r\mathcal J_{\rm c}^{\uparrow}\rho_{q+1},
\end{aligned}
\end{equation}
with $\rho_q(0)=\delta_{q,0}\rho_\pm$ and $P_\pm(q,t)=\tr\rho_q(t)$. At $\gamma_0t=1$, the calculation with $|q|\leq28$ agrees with Fourier inversion on 256 points. The first three moments also agree with derivatives of the tilted propagator. The detection-efficiency extension of Appendix~\ref{app:selection-robustness} is not included in these probability comparisons.

\subsection{Cumulant-order response and reservoir choice}

The choice of counted reservoir changes the linear responses to the preparation. On the six-dimensional real coherence space $V_{\rm coh}$ of Appendix~\ref{app:fourlevel}, we evaluate the slow projection $\ell$ and the linear response functionals $f_n^{(b)}$ of Sec.~\ref{sec:hierarchy} for bath $b$. The matrices formed from the successive rows $\ell,f_2^{(b)},f_3^{(b)},f_4^{(b)}$ have numerical ranks $1,2,3,4$ for either bath after row normalization (relative singular-value tolerance $10^{-8}$). The corresponding kernel dimensions are $5,4,3,2$. The preparation criterion therefore allows positive states with first slow contributions at orders two, three, or four.

The first visible order can differ between baths for the \emph{same} preparation. One coherence direction that preserves the populations and admits a positive prepared state obeys
\begin{equation}\label{eq:info-channel-order}
 \begin{aligned}
 \ell(Y)&=f_2^{(\rm c)}(Y)=f_3^{(\rm c)}(Y)
 =f_2^{(\rm h)}(Y)=0,\\
 f_4^{(\rm c)}(Y)&\ne0,\qquad f_3^{(\rm h)}(Y)\ne0.
 \end{aligned}
\end{equation}
Thus the cold record first contains the slow rate at fourth order and the hot record at third order. A second preparation interchanges the two orders. Both use coherence directions distinct from the one in Eq.~\eqref{eq:info-hypotheses}. In the ordered basis $(\operatorname{Re}12,\operatorname{Im}12,\operatorname{Re}13,\operatorname{Im}13,\operatorname{Re}23,\operatorname{Im}23)$ of Appendix~\ref{app:fourlevel}, their coefficient vectors are
\[
\begin{pmatrix}
 -0.5482969162 & 0.5515001722\\
  0.1160373403 & -0.1172650837\\
 -0.1834532790 & 0.1829499937\\
  0.8046771145 & -0.8041078535\\
  0.0068247295 & -0.0155575567\\
  0.0685484232 & -0.0423589707
\end{pmatrix},
\]
with the first and second directions in the left and right columns, respectively.
To construct either direction, let $P_{\ker A}$ project onto the kernel of the three rows representing $\ell$, $f_2^{(b)}$ and $f_3^{(b)}$ for the bath $b$ in which the fourth order is selected. Project the transpose of the other bath's third-order response row onto that kernel and normalize the resulting vector, as in Eq.~\eqref{eq:q4_projection_recipe}. The listed coefficients are rounded; the physical deviation is $X=\varepsilon Y$, with $\|Y\|_{\rm HS}=\sqrt{2}$. With $\varepsilon=0.02$, the first direction gives $A_{4,\rm c}=-3.3020\times10^{-5}$ and $A_{3,\rm h}=1.1931\times10^{-5}$, and the second gives $A_{3,\rm c}=7.4758\times10^{-6}$ and $A_{4,\rm h}=-6.3703\times10^{-5}$ in the respective gap units. Numerically, the hot variance row lies in the span of the global slow-projection and cold variance rows with relative residual $5.9\times10^{-15}$ for this generator. Within numerical precision, this relation explains why imposing the slow-state and cold-variance constraints also cancels the hot variance coefficient in this model. Propagation of the third and fourth raw moments and conversion to cumulants reproduce the selected spectral coefficients.

Canceling selected slow cumulant coefficients need not make a coherence direction counting-dark. To examine the complete accumulated-heat distribution, define a response matrix $T_b(t)$ with entries
\[
 [T_b(t)]_{qj}=\int_{-\pi}^{\pi}\frac{d\chi}{2\pi}
 e^{-i\chi q}\tr[e^{\mathcal L^{(b)}_{i\chi} t}B_j].
\]
Here $\mathcal L^{(b)}_{i\chi}$ tilts only bath $b$. The probability difference from stationary initialization for $X=\varepsilon\sum_j c_jB_j$ is the vector $\varepsilon T_b(t)\boldsymbol c$. Unlike the cumulant constraints, this matrix describes the entire distribution at the specified time. Fourier inversion with 64 points at $\gamma_0t=3$ gives numerical rank six for either bath on $V_{\rm coh}$, using a singular-value threshold of $10^{-8}$ times the largest singular value. In the unnormalized Hermitian off-diagonal basis (Hilbert--Schmidt norm $\sqrt{2}$ per basis element), the cold-distribution response singular values are approximately $0.1922$, $0.1002$, $8.630\times10^{-3}$, $3.225\times10^{-4}$, $6.449\times10^{-6}$, and $1.802\times10^{-8}$. The ratio of largest to smallest is about $1.07\times10^7$. Thus the probability distributions respond to the six coherence directions at very different strengths. The numerical full rank suggests that different preparation directions give different heat distributions on this restricted space, but neither proves exact injectivity nor ensures stable reconstruction from noisy data. In a fully secular generator, nonzero-Bohr-frequency coherence sectors instead remain exactly counting-dark under energy-covariant counting, as discussed in Sec.~\ref{sec:davies}.

\subsection{Information retained by time partitioning}

For the same cold-bath instrument, dividing the observation interval into two equal halves yields the joint characteristic function
\begin{equation}\label{eq:info-joint}
 Z_{\pm}(\chi_1,\chi_2;t)
 =\tr\!\left[e^{\mathcal L_{i\chi_2}t/2}
 e^{\mathcal L_{i\chi_1}t/2}\rho_{\pm}\right].
\end{equation}
The two-variable Fourier coefficients give the joint probabilities $P_\pm(q_1,q_2;t)$. Summing over pairs with $q=q_1+q_2$ gives the total-heat distribution. The counting instrument operates continuously across both windows; keeping the counts separately changes only the time resolution of the record. Summing the two counts cannot increase distinguishability.

Returning to the deviation $X$ in Eq.~\eqref{eq:info-hypotheses}, consider the calibrated family $\rho_\theta=\rho_\beta+\theta X$ with $-1\le\theta\le1$. For this family, the joint distribution takes the linear form $p_\theta(z)=p_0(z)+\theta d(z)$, where $z=(q_1,q_2)$. Here $d(z)=\partial_\theta p_\theta(z)|_{\theta=0}$. The classical Fisher information about $\theta$ at zero is
\begin{equation}\label{eq:info-FI}
 \begin{aligned}
 I_Z&=\sum_z\frac{d(z)^2}{p_0(z)},\\
 I_Q&=\sum_q\frac{[\sum_{z:q_1+q_2=q}d(z)]^2}
 {\sum_{z:q_1+q_2=q}p_0(z)}.
 \end{aligned}
\end{equation}
For outcomes with positive probability, define the joint-record score $w(z)=d(z)/p_0(z)$ at $\theta=0$. The total-count probability is $p_0^Q(q)=\sum_{z:q_1+q_2=q}p_0(z)$. Its score is the conditional average
\[
 \frac{\sum_{z:q_1+q_2=q}d(z)}{p_0^Q(q)}
 =\mathbb E_{p_0}[w(z)\mid q].
\]
Both scores have zero mean by normalization. Applying the law of total variance yields
\begin{equation}\label{eq:info-score}
 I_Z-I_Q=\sum_q p_0^Q(q)\operatorname{Var}_{p_0(z\mid q)}[w(z)]\ge0.
\end{equation}
The inequality is strict if the score has nonzero conditional variance for a total count of positive probability. For $\varepsilon=0.02$ at $\gamma_0t=3$, the calculated Fisher informations per ideal record are $I_Q=1.2582\times10^{-5}$ and $I_Z=5.1940\times10^{-5}$. The numerical sums omit probabilities $p_0\leq10^{-15}$; Fourier inversion uses 64 points per window. Independent count-resolved propagation with count cutoffs of 12 and 20 per window agrees with the Fourier probabilities to approximately $1.1\times10^{-16}$ in maximum absolute difference.

Keeping the two counts separately increases the calculated Fisher information about the calibrated initial coherence amplitude by a factor of about 4.13. This gain concerns the complete finite-time distributions, including faster transients and boundary contributions; it is not an isolated measure of the slow correlation whose weighted time integral vanishes in Sec.~\ref{sec:temporal}. Estimating an unknown relaxation rate would require a different parameter-dependent probability model.

\bibliographystyle{apsrev4-2}
\bibliography{references}
\end{document}